\ifdefined\COMMENTS\else\def\COMMENTS{0}\fi   

\newif\ifFullVersion
\newif\ifShortVersion
\newif\ifAllProofs
\newif\ifAnonymous
\FullVersiontrue
\Anonymousfalse
\newif\ifExtended
\Extendedtrue   

\documentclass[runningheads,envcountsame]{llncs}
\usepackage{fullpage}   

\usepackage[T1]{fontenc}
\usepackage[english]{babel}
\usepackage[utf8x]{inputenc}

\usepackage[section]{placeins}
\usepackage{epsfig,epstopdf,url,array}
\usepackage{mathtools}
\usepackage{color}
\usepackage{url}
\usepackage{cite}   \usepackage{hyperref}
\usepackage{tabularx,booktabs,multirow}
\usepackage{pgf}
\usepackage{tikz}
\usetikzlibrary{arrows,automata,cd, graphs, positioning, fit, calc, decorations.pathreplacing}  \usepackage{enumitem}
\usepackage{epigraph}
\usepackage{bm} \usepackage{bbm} \usepackage{float}
\usepackage{xspace}
\usepackage{xcolor,colortbl}
\usepackage{stmaryrd}
\usepackage{comment}
\usepackage[caption=false,font=footnotesize]{subfig}
\usepackage[ruled]{algorithm2e}
\usepackage{algpseudocode}
\usepackage{orcidlink}
\usepackage{pdflscape} \usepackage{array}     \usepackage{adjustbox}
\usepackage{fontawesome5}   

\usepackage[colorinlistoftodos]{todonotes}

\usepackage{amsmath}
\usepackage{amsfonts,amssymb}
\usepackage{mathtools, nccmath}
\usepackage[advantage,
adversary,
asymptotics,
complexity,
events,
keys,
lambda,
landau,
mm,
operators,
primitives,
probability,
notions,
sets]{cryptocode}

\usepackage{wasysym}
\usepackage{epsfig,pgfplots}
\pgfplotsset{}
\usetikzlibrary{calc,backgrounds}                            

\createprocedureblock{procb}{center ,boxed}{}{}{}

\newcommand{\headingb}[1]{\medskip\noindent{\bf #1}}

\renewcommand{\paragraph}[1]{\medskip\noindent {\em #1}}

\newcommand{\BI}{\begin{itemize}[topsep=\globaltopsep]}
	\newcommand{\EI}{\end{itemize}}

\newcommand{\BE}{\begin{enumerate}[topsep=\globaltopsep]}
	\newcommand{\EE}{\end{enumerate}}

\newcommand{\ignore}[1]{}
\newcommand{\lncs}[1]{#1}                                   \newcommand{\full}[1]{}                                     

\newcommand{\figlab}[1]{\label{fig:#1}}

\newenvironment{Boxfig}[4][]{
		\begin{figure}[tbp!]
			
			\newcommand{\FigCaption}{#2}
			\newcommand{\FigLabel}{#3}
			\vspace{-0.25cm}
			\begin{center}
				\begin{small}
					\begin{tabular}{@{}|@{~~}l@{~~}|@{}}
						\hline
						\rule[-1.5ex]{0pt}{1ex}\begin{minipage}[b]{.96\linewidth}
							\vspace{1ex}
							\smallskip
							\begin{center}
								\textbf{#4}
								\vspace{-0.1cm}
							\end{center}
						}
						{\end{minipage}\\
						\hline
					\end{tabular}
				\end{small}
				\vspace{-0.25cm}
				\caption{\FigCaption}
				\label{fig:\FigLabel}
			\end{center}
			\vspace{-.4cm}
		\end{figure}
	}

\newcommand{\pprotocol}[5]{
	{\begin{figure}[#4]
			\lncs{
			}
			\begin{center}
				\fbox{
					\small
					\hbox{\quad
						\full{\begin{minipage}{6.5in}}
							\lncs{\begin{minipage}{6.3in}}
								#5
								\lncs{
									\vspace{-.45cm}
								}
								\caption{\label{#3} #2}
							\end{minipage}
							\quad
						}
					}
				\end{center}
				\lncs{
				}
			\end{figure}
	} }

\ifdefined\COMMENTS\else\def\COMMENTS{1}\fi
\definecolor{darkpink}{HTML}{AA336A}

\renewcommand{\todo}[1]{}
\newcommand{\edu}[2][]{}
\newcommand{\enote}[1]{}
\newcommand{\ana}[2][]{}
\newcommand{\dario}[2][]{}
\newcommand{\antonio}[2][]{}
\newcommand{\anote}[1]{}
\newcommand{\antnote}[1]{}
\newcommand{\ignacionote}[1]{}
\newcommand{\daninote}[1]{}
\newcommand{\daniele}[1]{}
\newcommand{\darionote}[1]{}
\newcommand{\adnote}[1]{}
\newcommand{\ainote}[1]{}

\def\ZZ{\mathbb{Z}}

\def\Zq{\ZZ_q}

\def\H{{\cal H}}

\def\S{{\cal S}}

\renewcommand{\vec}[1]{\boldsymbol{#1}}                    

\newcommand{\mC}{\mathbf{C}}
\newcommand{\mK}{\mathbf{K}}

\newcommand{\vM}{\mathbf{M}}

                            \newcommand{\vV}{\mathbf{V}}

\newcommand{\vc}{\mathbf{c}}

\newcommand{\vd}{\mathbf{d}}
\newcommand{\ve}{\mathbf{e}}

\newcommand{\vm}{\mathbf{m}}

\newcommand{\vq}{\mathbf{q}}
\newcommand{\vr}{\mathbf{r}}

\newcommand{\vvv}{\mathbf{v}}                               \newcommand{\vw}{\mathbf{w}}
\newcommand{\vx}{\mathbf{x}}

\newcommand{\0}{\mathbf{0}}

\newcommand{\defeq}{\coloneqq}

\newcommand{\testeq}{\overset{?}{=}}

\newcommand{\normty}[1]{\norm{#1}_\infty}

\newcommand{\hadam}{\odot}

\mathchardef\mhyphen="2D

\def\Ring{{R}}

\def\Rq{\Ring_q}
\def\Rqml{\Rq^{(\leq 1)}}
\def\Zqml{\ZZ_{q}^{(\leq 1)}}

\def\Hq{H_q}

\def\Hqml{\Hq^{(\leq 1)}}

\def\ExceptionalSet{\hat{S}}
\def\Esetz{\ExceptionalSet_0}

\def\Esetd{\ExceptionalSet_{d}}

\def\circuit{\ensuremath{\Gamma}}                             \def\rel{\mathcal{R}}
 \def\lang{\mathcal{L}}
\def\ind{\mathbbm{i}}                                       \def\stm{\mathbbm{x}}                                       \def\wit{\mathbbm{w}}

\def\r1cswitgen{\ensuremath{\mathsf{WitGen}}}

\def\relrange{\rel_{range}}

\newcommand{\iopP}{\mathcal{P}}
\newcommand{\iopV}{\mathcal{V}}
\newcommand{\iopPi}{\Pi}
\newcommand{\ora}[2][]{\llbracket{#2}\rrbracket_{#1}}       
\newcommand{\piopsum}{\iopPi_{sum}}

\newcommand{\pioprange}{\iopPi_{range}}

\def\secpar{\lambda}

\newcommand{\setup}{\ensuremath{\mathsf{Setup}}}
\newcommand{\preproc}{\ensuremath{\mathsf{Index}}}

\newcommand{\prove}{\ensuremath{\mathsf{Prove}}}
\newcommand{\vrfy}{\ensuremath{\mathsf{Verify}}}

\providecommand{\crs}{\ensuremath{\mathsf{crs}}}

\def\cm{\ensuremath{\mathsf{cm}}}

\def\he{{\sf HE}}

\def\pk{{\sf pk}}                                           \def\sk{{\sf sk}}                                           \def\evk{{\sf evk}}

\newcommand{\ctsp}{\mathcal{C}}                                                           

\def\Eval{{\sf Eval}}

\newcommand{\fhecirc}{\ensuremath{\mathsf{C}}}

\renewcommand{\adv}{\ensuremath{\mathsf{Adv}}}

\newcommand{\ksgen}{\ensuremath{\mathsf{KeySwitchGen}}}
\newcommand{\keyswitch}{\ensuremath{\mathsf{KeySwitch}}}

\newcommand{\premult}{\ensuremath{\mathsf{PreMult}}}

\newcommand{\hescale}{\ensuremath{\mathsf{Rescale}}}

\newcommand{\idem}[1]{\ensuremath{e_{#1}}}            \newcommand{\lvl}[1]{\ensuremath{z_{#1}}}              \newcommand{\Rlev}[1]{\ensuremath{\Rq^{(#1)}}}         \newcommand{\ctl}[1]{\ensuremath{\ctsp^{(#1)}}}        \newcommand{\rsc}[1]{\ensuremath{\mathsf{rs}_{#1}}}       \newcommand{\relx}[1]{\ensuremath{#1^{\star}}}           \newcommand{\veks}[1][]{\ensuremath{\mathbf{e}^{*}_{\ks\if\relax\detokenize{#1}\relax\else,#1\fi}}}             \newcommand{\tveks}[1][]{\ensuremath{\tilde e^{*}_{\ks\if\relax\detokenize{#1}\relax\else,#1\fi}}}      \newcommand{\vers}{\ensuremath{\mathbf{e}^{*}_{\rs}}}                                                       \newcommand{\tvers}{\ensuremath{\tilde e^{*}_{\rs}}}
\newcommand{\vevk}[1][]{\ensuremath{\bm{\evk}^{*}\if\relax\detokenize{#1}\relax\else_{#1}\fi}}             \newcommand{\tvevk}[1][]{\ensuremath{\smash[t]{\widetilde{{\sf ev}\smash{{\sf k}}\vphantom{{\sf t}}}}^{*}\if\relax\detokenize{#1}\relax\else_{#1}\fi}} \newcommand{\vrsc}{\ensuremath{\bm{\mathsf{rs}}^{*}}}                                                  \newcommand{\tvrsc}{\ensuremath{\smash[t]{\widetilde{\mathsf{rs}}}^{*}}}
\newcommand{\vzl}{\ensuremath{\mathbf{z}^{*}}}                                                             \newcommand{\tvzl}{\ensuremath{\tilde z^{*}}}
          \newcommand{\lingate}{\ensuremath{\mathsf{Lin}}}                      \newcommand{\linct}{\ensuremath{\mathsf{Lin}_2^{\mathsf{ct}}}}        \newcommand{\linthree}{\ensuremath{\mathsf{Lin}_3}}                   \newcommand{\links}{\ensuremath{\mathsf{Lin}_2^{\mathsf{ks}}}}        \newcommand{\lintypes}{\ensuremath{\{\linct, \linthree, \links\}}}   \newcommand{\nin}{\ensuremath{n'}}                                                        \newcommand{\nmax}{\ensuremath{n_{\max}}}                           \newcommand{\Gsz}{\ensuremath{D}}                                  

\newcommand{\gtypes}{\ensuremath{\mathsf{Gates}}}        \newcommand{\sfT}{\ensuremath{\mathsf{T}}}                 \newcommand{\ks}{\ensuremath{\mathsf{ks}}}                \newcommand{\rs}{\ensuremath{\mathsf{rs}}}                  

\newcommand{\wires}{\ensuremath{\mathcal{W}}}            \newcommand{\sfpt}{\ensuremath{\mathsf{pt}}}               \newcommand{\sfct}{\ensuremath{\mathsf{ct}}}               \newcommand{\pool}{\ensuremath{\mathcal{P}}}                 \newcommand{\sel}{\ensuremath{\sigma}}                     \newcommand{\wiring}{\ensuremath{\mathsf{wp}}}      \newcommand{\lwiring}{\ensuremath{\wiring^{\mathsf{loc}}}}   \newcommand{\wdec}{\wiring}                          \newcommand{\coord}{\ensuremath{\mathsf{coord}}}             \newcommand{\padpos}{\ensuremath{\mathsf{pad}}}              \newcommand{\vmpt}{\ensuremath{\vm_{\mathsf{ptxt}}}}           \newcommand{\vcin}{\ensuremath{\vc_{\mathsf{in}}}}             \newcommand{\vcout}{\ensuremath{\vc_{\mathsf{out}}}}           \newcommand{\tvmpt}{\ensuremath{\tilde{m}_{\mathsf{ptxt}}}}    \newcommand{\tvcin}{\ensuremath{\tilde{c}_{\mathsf{in}}}}      \newcommand{\tvcout}{\ensuremath{\tilde{c}_{\mathsf{out}}}}    \newcommand{\vin}{\vec{\mathsf{in}}}
\newcommand{\vout}{\vec{\mathsf{out}}}
              \newcommand{\inof}{\ensuremath{\mathsf{in}}}                \newcommand{\outof}{\ensuremath{\mathsf{out}}}                                 

\newcommand{\relarith}[2][]{\ensuremath{\rel^{\mathsf{arith}\if\relax\detokenize{#1}\relax\else,\,#1\fi}_{#2}}}   \newcommand{\relrng}[2][]{\ensuremath{\rel^{\mathsf{range}\if\relax\detokenize{#1}\relax\else,\,#1\fi}_{#2}}}     \newcommand{\relckt}{\ensuremath{\rel_{\mathsf{vCKKS}}}}      \newcommand{\relF}[1]{\ensuremath{\rel^{F}_{#1}}}                 \newcommand{\relH}[1]{\ensuremath{\rel^{H}_{#1}}}                 \newcommand{\cscirc}{\ensuremath{\Gamma}}
\newcommand{\piopF}[1]{\ensuremath{\iopPi^{F}_{#1}}}            \newcommand{\piopH}[1]{\ensuremath{\iopPi^{H}_{#1}}}            \newcommand{\piopout}{\ensuremath{\iopPi_{out}}}

\def\eq{\tilde{\mathsf{eq}}}

\def\pack{\ensuremath{\mathsf{pack}}}
\def\unpack{\ensuremath{\mathsf{unpack}}}

\newcommand{\piopspeval}{\iopPi_{speval}}

\def\tr{{\mathsf{tr}}}

\newcommand{\toint}{\ensuremath{\mathsf{to\mbox{-}int}}}
\newcommand{\tobin}{\ensuremath{\mathsf{bin}}}

\def\hY{\hat Y}
\def\hh{\mathsf{h}}
   \newcommand{\relhash}{\ensuremath{\rel^{\Hq}}}                                 \newcommand{\Rqp}{\ensuremath{\Rq'}}                           \newcommand{\upk}[1]{\ensuremath{\hat{#1}}}                        \newcommand{\hsh}[1]{\ensuremath{{#1}^{\hh}}}                       \newcommand{\hhmle}{\hh^{\mathsf{MLE}}}
\newcommand{\upkmpt}{\ensuremath{\upk{m}_{\mathsf{ptxt}}}}           \newcommand{\upkcin}{\ensuremath{\upk{c}_{\mathsf{in}}}}             \newcommand{\upkcout}{\ensuremath{\upk{c}_{\mathsf{out}}}}           \newcommand{\hrelhash}{\ensuremath{\rel^{\Hq}_{\cscirc}}}           \newcommand{\hpiopckks}{\ensuremath{\iopPi^{\Hq}_{\cscirc}}}            \newcommand{\piophash}{\ensuremath{\iopPi^{\Hq}_{\mathsf{vCKKS}}}}

\newcommand{\nprimes}{\ensuremath{U}}                \newcommand{\nW}{\ensuremath{n_{\mathcal W}}}                 \newcommand{\qdrop}[1]{\ensuremath{q_{#1}/g_{#1}}}           \newcommand{\Pmul}[1]{\ensuremath{P_{#1}}}                    \newcommand{\zdrop}[1]{\ensuremath{z'_{#1}}}                  \newcommand{\urs}[1]{\ensuremath{u^{\rs}_{#1}}}              \newcommand{\vPmul}{\ensuremath{\mathbf{P}^{*}}}                             \newcommand{\tvrscP}{\ensuremath{\smash[t]{\widetilde{\mathsf{rs}P}}^{*}}}   \newcommand{\tversP}{\ensuremath{\tilde e^{*}_{\rs,P}}}                       

\newcommand{\wrad}{\ensuremath{\omega}}                                  \newcommand{\ndig}[1]{\ensuremath{K_{#1}}}                               \newcommand{\udig}[1]{\ensuremath{u'_{#1}}}                              \newcommand{\gad}[1]{\ensuremath{\mathsf{g}_{#1}}}                       \newcommand{\gdec}[2]{\ensuremath{\mathsf{g}_{#1}^{-1}(#2)}}             \newcommand{\rdig}[3]{\ensuremath{[#1]_{p_{#2},#3}}}                                                                          \newcommand{\onepoly}{\ensuremath{\mathbf{1}_{Y}}}                                           \newcommand{\vfhelib}{\texttt{vfhe} library\xspace}
\newcommand{\extref}[2]{Appendix~\ref{#1}}

\usepackage{amsthm}

\usepackage[innerleftmargin=5pt,innerrightmargin=5pt]{mdframed}

\begin{document}

\title{Verifiable CryptoNets: Proving Neural-Network Inference on Encrypted Data}
\titlerunning{Verifiable CryptoNets}
\author{
	Ignacio Cascudo \inst{1}
	\and
	Anamaria Costache \inst{2}
	\and
	Daniele Cozzo \inst{3}
	\and
	Adrien Dubois \inst{2}
	\and
	Dario Fiore \inst{1}
	\and
	Antonio Guimar\~aes \inst{1}
	\and
	Eduardo Soria-Vazquez \inst{4}
}
\authorrunning{I. Cascudo et al.}
\institute{
	IMDEA Software Institute, Madrid, Spain. \\
	\email{firstname.lastname@imdea.org}
	\and
	\'Ecole Polytechnique, Palaiseau, France.\\
	\email{lastname@lix.polytechnique.fr}
	\and
	Universitat Pompeu Fabra, Barcelona, Spain.\\
	\email{daniele.cozzo@upf.edu}
	\and
	Technology Innovation Institute, Abu Dhabi, UAE.\\
	\email{firstname.lastname@tii.ae}
}
\maketitle

\begin{abstract}
Machine Learning as a Service (MLaaS) is increasingly used in sensitive domains such as medical diagnosis and financial decisions. In such settings, a client needs two guarantees from an untrusted provider: confidentiality of its inputs and integrity of the outputs, i.e., assurance that each prediction is the correct output of the agreed-upon model.
Fully homomorphic encryption (FHE) provides the former by letting the provider evaluate the model on encrypted inputs, as first demonstrated on the MNIST and CIFAR-10 benchmarks by CryptoNets (ICML~2016) and LoLa (ICML~2019).
FHE alone does not provide integrity, and the consequences go beyond a wrong answer: a client who decrypts maliciously crafted ciphertexts and acts on the result becomes a reaction oracle, which leaks information on its data or even its secret key.
This issue is addressed by publicly verifiable FHE (vFHE), where the provider sends a succinct proof that the encrypted prediction was computed correctly, so that the client decrypts only ciphertexts that passed verification. Yet this class of vFHE solutions is still in its infancy: no existing system scales to the neural-network benchmarks that FHE could already evaluate a decade ago.

We present Verifiable CryptoNets, a system for verifiable encrypted inference built on the CKKS scheme, where the provider evaluates the network on the client's encrypted inputs and proves that the encrypted predictions are the correct output of a committed model. Verifiable CryptoNets is the first end-to-end implemented system to scale to the MNIST and CIFAR-10 benchmarks: at 128-bit security and on a single thread, a batch of 2048 MNIST images is classified with 99\% accuracy, proven in 8.3 seconds and verified in 0.26 seconds; a batch of 2048 CIFAR-10 images is classified with 73\% accuracy, proven in 55.6 seconds and verified in 0.72 seconds.
\end{abstract}

\section{Introduction}\label{sec:intro}

In Machine Learning as a Service (MLaaS), a client wants a prediction for its data based on a model held by a service provider.
For example, a hospital submits a patient's medical images to a specialized diagnostic classifier.
In sensitive domains, such as medical diagnosis and financial decisions, the client cannot blindly trust the provider with its data or for its predictions, and needs two guarantees: \emph{confidentiality} of its inputs, and \emph{integrity} of the outputs, i.e., assurance that each prediction is the correct output of the agreed-upon model.

Fully homomorphic encryption (FHE)~\cite{STOC:Gentry09} provides the former: the client encrypts its inputs, the provider evaluates the model on the ciphertexts and returns an encrypted prediction that only the client can decrypt.
Neural-network inference is a popular use case of FHE.
Its feasibility was first demonstrated in 2016 by CryptoNets~\cite{cryptonets}, which evaluated a convolutional network on encrypted MNIST digits; LoLa~\cite{lola} later reduced its latency and extended it to CIFAR-10.
Ten years later, these classification tasks remain standard benchmarks for FHE~\cite{fhe-benchmarking-ml}, while progress in FHE has brought more complex models, such as transformers and LLMs, within reach~\cite{sok-llm,Park2026CKKSLlama2,Fan2026Odin}.

FHE alone, however, does not provide integrity.
Nothing forces the provider to apply the agreed-upon model:
a malicious or faulty provider may run a different evaluation, for instance a cheaper model or a 
deliberately manipulated prediction, whose result the client cannot distinguish from a correct 
one.
The consequences go beyond a wrong answer: a client who decrypts maliciously crafted 
ciphertexts and acts on the result becomes a reaction oracle, which can leak information on its 
data or even its secret key~\cite{EC:LiMic21,USENIX:GNSJ24,CCS:CCPSS24,SP:BCKL27}. 

This issue is addressed by \emph{publicly verifiable FHE} (vFHE) where, along with the encrypted prediction, the provider returns a short proof that the output ciphertexts are the correct homomorphic evaluation of the model on the input ciphertexts. Anyone can verify the proof efficiently, without the secret key, so that the client decrypts only ciphertexts that passed verification.
A popular approach to vFHE generates this proof with a \emph{succinct non-interactive argument of knowledge} (SNARK) for the homomorphic evaluation~\cite{CCS:FioGenPas14}.
Despite steady progress~\cite{PKC:FioNitPoi20,PKC:BCFK21,JC:GanNitSor23,vfhe-vkh,C:CCCFGS25,CCS:ThiWal25,AC:CCCFGS26}, this approach remains far from practical: the most recent work~\cite{AC:CCCFGS26} needs about $8$ minutes and a proof of about $160$\,MiB for the inference of a binary classifier with $30$ inputs (Section~\ref{sec:comparison}).
By comparison, an MNIST image alone has $784$ pixels, each a separate input ciphertext, so the neural-network benchmarks that FHE could evaluate a decade ago remain out of reach of existing publicly verifiable FHE systems.

\headingb{Our Results.}
We present \textbf{Verifiable CryptoNets}, a vFHE system based on the CKKS scheme~\cite{AC:CKKS17} and specialized for neural-network inference, which is the first to scale to the MNIST and CIFAR-10 FHE benchmarks.
In our system, a \emph{client} holds a CKKS keypair, and a \emph{provider} holds a trained 
network, whose architecture is public and whose weights are public or \emph{committed}; in 
this case, the client holds a short commitment to them, possibly certified by a third party (an 
auditor) who has examined the model.
The client encrypts its inputs and sends the ciphertexts; the provider evaluates the network homomorphically and returns the encrypted predictions along with a proof; the client verifies the proof and decrypts only if it is accepted.
Verifiable CryptoNets protects the client against a malicious provider: the inputs remain confidential by the security of CKKS, and the proof guarantees that the output ciphertexts are the honest homomorphic evaluation of the neural network, using the committed weights, on the client's ciphertexts.
The proof is succinct: its size and the verification time are polylogarithmic in the size of the network, besides reading the input and output ciphertexts.

Beyond these asymptotic guarantees, Verifiable CryptoNets is efficient in practice: we implement it end to end in the \vfhelib~\cite{The_vFHE_Library} and evaluate it on neural networks for the MNIST and CIFAR-10 image classification benchmarks at $128$-bit security (Section~\ref{sec:evaluation}).
On a single thread, a batch of $2048$ MNIST images is classified with $99\%$ accuracy, proved in $8.3$ seconds 
and verified in $0.26$ seconds; a batch of $2048$ CIFAR-10 images is classified with $73\%$ 
accuracy, proved in $55.6$ seconds and verified in $0.72$ seconds.
In both cases, verifying the proof is faster than the FHE evaluation alone, which takes $0.76$ and $19.3$ seconds.

\subsection{Our Techniques}\label{sec:approach}
\begin{figure}[t]
\centering
\begin{adjustbox}{max width=\columnwidth}
\usetikzlibrary{backgrounds}\begin{tikzpicture}[
	>=stealth',
	font=\footnotesize,
	stage/.style={draw=black!55, line width=0.6pt, rounded corners=3pt, minimum height=9mm, align=center, inner sep=2pt, fill=black!4},
	pill/.style={draw=black!45, line width=0.4pt, rounded corners=4pt, fill=white, font=\scriptsize, inner xsep=3pt, inner ysep=2pt},
	sec/.style={font=\scriptsize, inner sep=0pt},
	arr/.style={->, line width=1pt, draw=black!70},
	thinarr/.style={->, line width=0.6pt, draw=black!70}
]
	\node[stage, text width=12mm] (nn) at (0,0) {neural\\ network};
	\node[stage, text width=17mm, right=8mm of nn] (circ) {leveled CKKS\\ circuit};
	\node[stage, text width=16mm, right=6mm of circ] (cs) {vCKKS\\ constraints};
	\node[pill, align=center, right=3.5mm of cs] (hash) {hom.\\ hash};
	\node[pill, anchor=west] (piop) at ($(hash.east)+(6.3mm,1.75mm)$) {hashed PIOPs};
	\node[pill, anchor=west] (pcs) at ($(piop.east)+(0.8mm,0)$) {PC};
	\node[inner sep=0pt] (lbl) at ($(piop.west)!0.5!(pcs.east)+(0,-4.2mm)$) {vCKKS SNARK};
	\begin{scope}[on background layer]
		\node[stage, minimum height=0pt, fit=(piop)(pcs)(lbl), inner sep=1.8pt] (snark) {};
	\end{scope}
	\draw[arr] (nn) -- node[sec, above=2pt] {\S\ref{sec:gen-pfckks},\,\ref{sec:cryptonets}} (circ);
	\draw[arr] (circ) -- node[sec, above=2pt] {\S\ref{sec:constraint-system}} (cs);
	\draw[thinarr] (cs) -- (hash);
	\draw[thinarr] (hash.east) -- node[sec, above=2pt] {\S\ref{sec:homhash}} (snark.west |- hash.east);
\end{tikzpicture}
\end{adjustbox}
\caption{The toolchain of Verifiable CryptoNets.}
\label{fig:pipeline}
\end{figure}
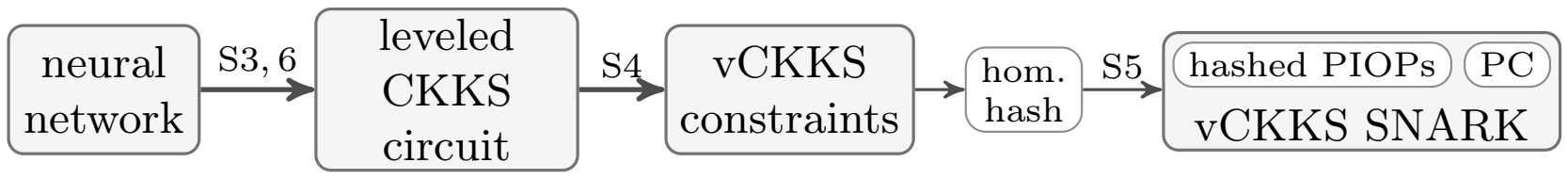

Verifiable CryptoNets builds on the line of work on proof-friendly 
CKKS~\cite{C:CCCFGS25,AC:CCCFGS26}, which we extend with a proof-aware design of the 
inference circuits, a modular constraint system and new proof techniques, to an implemented 
end-to-end toolchain that turns a neural network into a SNARK for its encrypted evaluation 
(Figure~\ref{fig:pipeline}).
We describe the toolchain's stages and our contributions to each.

\headingb{From neural networks to leveled CKKS circuits.}
Proof-friendly CKKS~\cite{C:CCCFGS25} is a variant of CKKS in which most homomorphic operations are arithmetic operations in a single polynomial ring $\Rq = \ZZ_q[Y]/(Y^N+1)$, and hence cheap to prove.
The exceptions are the noise-management operations that follow the tensoring step of a multiplication -- \emph{key switching} and \emph{rescaling} -- which dominate the cost of a proof.
We improve on this starting point in three ways.

First, while~\cite{C:CCCFGS25,AC:CCCFGS26} prove circuits consisting of inner products and  
multiplications bundled with their key switching and rescaling, we give a finer-grained model
of homomorphic computations. 
We define \emph{leveled CKKS circuits}, whose gates are the individual subroutines of the 
scheme, wired in any order allowed by the scheme (Section~\ref{sec:gen-pfckks}).
This model is the first intermediate representation of our toolchain. It is more flexible, thus
allowing us to capture practical optimisations, such as delaying key switchings,
which previous models ruled out. 
It also provides a cost model: each type of gate has its own proving cost, so that the cost of a 
proof can be read off the circuit.

Second, we generalize proof-friendly CKKS to support \emph{rational 
rescalings}~\cite{ASPLOS:SamSan24,CCS:CCKKKM25}, a recent technique that decouples the 
precision of the computation from the size of the ciphertext modulus 
(Section~\ref{sec:gen-pfckks}).
So far it has been used with word-sized (e.g. $64$ bits for arithmetic efficiency) prime factors 
of the modulus $q$, alongside smaller, finer-grained primes to achieve the required precision.
Our new approach is to use it to keep all primes large enough for soundness, while still 
achieving flexible precision.

Third, we use our leveled CKKS circuits to redesign the CryptoNets-style 
inference algorithms with the proof cost as the metric (Section~\ref{sec:cryptonets}).
Overall, compared to  prior work~\cite{AC:CCCFGS26}, our circuits need $3$ to $100\times$ 
fewer key switchings and rescalings and achieve $128$-bit security in a ring of
dimension $N = 2^{12}$, half the dimension required by prior work.
In particular, for circuits like those of~\cite{AC:CCCFGS26}, this improvement
follows from rational rescaling.

\headingb{From circuits to the vCKKS constraint system.}
We introduce the \emph{vCKKS constraint system} (Section~\ref{sec:constraint-system}), the second intermediate representation of our toolchain: an NP relation satisfied exactly by the correct executions of a leveled CKKS circuit.
Like~\cite{C:CCCFGS25,AC:CCCFGS26}, it combines arithmetic constraints with range checks, but it is both more efficient and more modular.
\emph{More efficient}: range proofs and commitments dominate the cost of a proof, and vCKKS needs fewer of both.
We give a new arithmetization of rescaling that requires roughly $3\times$ fewer range proofs per rescaling than \cite{AC:CCCFGS26}.
Moreover, we design vCKKS so that the outputs of the linear operations are not part of the 
relation's witness, which saves on their commitments.
\emph{More modular}: where~\cite{C:CCCFGS25,AC:CCCFGS26} have one monolithic 
arithmetic circuit proved by one monolithic protocol, we design vCKKS as the composition of 
polynomial maps, one per gate type, each with its own proof protocol.
Gate types can thus be added or removed to fit the circuit at hand, and each can be tested on its own.

\headingb{From vCKKS constraints to the vCKKS SNARK.}
We follow the standard recipe to build SNARKs~\cite{EC:BunFisSze20,EC:CHMMVW20}: a \emph{polynomial interactive oracle proof} (PIOP) -- where the verifier sends random challenges and the prover responds with polynomials that the verifier queries at a few points -- is compiled with a polynomial commitment scheme (PC) and made non-interactive with Fiat-Shamir.
A PIOP for vCKKS constraints has to handle two kinds of polynomials, those that encode the prover's vectors and those that encode the  circuit's wiring and constants, and each is an efficiency bottleneck in~\cite{C:CCCFGS25,AC:CCCFGS26}.
In our work we propose theoretical refinements that remove both.

The vCKKS constraints are on vectors over the ciphertext ring $\Rq$ of dimension $N$. 
Consequently, the prover messages of a PIOP for such vectors $N \log q$ bits, contributing
substantially to both proof size and the prover's memory. 
We introduce a \emph{homomorphic hashing} technique for PIOPs (Section~\ref{sec:homhash}): the verifier samples a hash $h$ from $\Rq$ to a ``proof ring'' $\Hq = \Zq[\hY]/\varphi(\hY)$ of constant dimension $d = 4$ and, since $h$ is compatible with the arithmetic of $\Rq$, it suffices to prove the vCKKS constraints on the hashed vectors.
Our key result is that the hashed vectors come for free.
In a PIOP, the prover sends each vector as a multilinear polynomial (an oracle), which the verifier only evaluates at a few points.
We show how to make the polynomial of a hashed vector a \emph{virtual oracle}: each of its evaluations is obtained from an evaluation of the oracle of the original vector.
Hence the prover never sends the hashed vectors nor proves that they are correctly hashed, and the compiled SNARK contains no commitment to them.
In contrast, prior uses of homomorphic hashing~\cite{CCS:FioGenPas14,PKC:FioNitPoi20,PKC:BCFK21} require the verifier to compute the hashes, or the prover to commit to the hashed values and prove them correct.
With this technique, we build the PIOPs and, after compilation, the polynomial commitments 
work over $\Hq$, shrinking communication by a factor $N/d$: on CIFAR-10 and compared 
to proving over $\Rq$, the proof is $6.5\times$ smaller, and the prover uses $6.9\times$ less 
memory and $2.8\times$ less time.

The wiring polynomials must in general be committed and proved with sparse polynomial 
commitments, one of the most expensive components in \cite{AC:CCCFGS26}.
We design vCKKS constraints and our networks so that the wiring, including convolutions, is regular and requires no sparse polynomials.

\subsection{Related Work}\label{sec:related}
The problem of outsourcing computation with confidentiality and integrity guarantees was first addressed in~\cite{C:GenGenPar10}.
Since then, the literature follows two main approaches.

The first one, formalized in~\cite{CCS:FioGenPas14}, proves the homomorphic evaluation on ciphertexts. It is pursued in a series of works~\cite{PKC:FioNitPoi20,PKC:BCFK21,JC:GanNitSor23,vfhe-vkh,C:CCCFGS25,CCS:ThiWal25,AC:CCCFGS26}, that differ in what they can prove and at what cost.
Early works~\cite{CCS:FioGenPas14,PKC:FioNitPoi20,PKC:BCFK21} trade efficiency for generality and only support variants of HE schemes of limited applicability.
Full-fledged FHE schemes can be proved with general-purpose 
SNARKs~\cite{JC:GanNitSor23,vfhe-vkh,CCS:ThiWal25}, at the price of emulating the ring 
arithmetic, the noise-management operations, or both inside the proof system. 
\cite{CCS:ThiWal25,EPRINT:DeoThi26} address the challenging bootstrapping operation of the TFHE scheme \cite{JC:CGGI20}, reporting about $20$ minutes of proving time for a single bootstrapping. Our techniques do not cover bootstrapping (for CKKS); on the other hand, a TFHE evaluation of our networks needs \emph{at least} one bootstrapping per activation, i.e., thousands of them in total, and would not scale.
The closest to our work is proof-friendly CKKS~\cite{C:CCCFGS25,AC:CCCFGS26}, which avoids the emulation of ring arithmetic; we build on it and improve it as detailed in Section~\ref{sec:approach}.
A very recent work, PRISM~\cite{prism}, addresses RNS-based FHE evaluations; on the networks of our comparison (Section~\ref{sec:comparison}), our prover is one to three orders of magnitude faster and our proofs up to three orders of magnitude smaller.
Finally, other solutions~\cite{CiC:ABPS24a,SP:ZLWYZH25} achieve efficient provers by giving up succinctness: their proofs and verification times grow linearly with the size of the homomorphic computation.

The second approach uses encryption of the inputs to compute, \emph{under FHE}, a proof for the computation on the \emph{plaintexts}: informally, in the sense of computing $\pi' = \mathsf{Enc}(\pi) = \mathsf{Enc}(\mathsf{Prove}(F, x))$ from $\mathsf{Enc}(x)$.
This approach, pursued in~\cite{AC:ACGS24,C:GarGoeWan24,CCS:CKPTH24,CIC:GBKSV25,laminate}, 
is faster than verifiable computation on ciphertexts and can easily cover bootstrapping without 
emulation overheads.
However, verification requires decrypting a potentially malformed $\pi'$ to get $\pi$, which entails two limitations: It enables reaction oracle attacks, and public verifiability\footnote{Generating a zero-knowledge proof of valid decryption \cite{CIC:GBKSV25} requires the decryption key, which must remain hidden from the prover.} cannot be achieved.
Further, most of these works are efficient when the FHE plaintext space can efficiently emulate 
a large finite field, which is not compatible with approximate schemes such as CKKS.
In contrast, in our approach the proof is about the ciphertexts, anyone can verify it, and nothing is decrypted before verification.

\section{Background}\label{sec:background}\label{sec:preliminaries}

\noindent\textbf{Notation.}
For a positive integer $n$, $[n]$ denotes the set $\{0, \ldots, n-1\}$.
We denote vectors $\vvv$ in bold, indexed starting from $0$, and denote the $i$-th entry by $\vvv[i]$.
Let $\toint: \bin^{*} \to \ZZ$ be the function that maps $\vec j \in \bin^{n}$ to $\sum_{k \in [n]} j_k 2^k$, and $\tobin$ its inverse.
Given a finite set $S$, $a \sample S$ denotes sampling $a$ uniformly at random from $S$.
For a ring $\Ring$, $\Ring[X_1, \ldots, X_\ell]$ denotes the polynomials in $\ell$ variables with coefficients in $\Ring$, and $\Ring^{(\leq d)}[X_1, \ldots, X_\ell]$ those of individual degree $\leq d$.
For a univariate $a \in \Ring[Y]$, $a[j]$ (resp.\ $a[\vec j]$) denotes its $j$-th (resp.\ $\toint(\vec j)$-th) coefficient.
For a vector $\vvv$ of polynomials with coefficients in $\ZZ_q$, $\normty{\vvv} < B$ means that all the coefficients of all its entries, represented in $[0, q)$, are in $[0, B)$.

\subsection{The CKKS scheme}\label{sec:fhe-background}
CKKS~\cite{AC:CKKS17} is a leveled FHE scheme for approximate arithmetic on vectors of complex numbers.
We recall the RNS-CKKS variant that works in the ring $\Rq = \ZZ_q[Y]/(Y^N + 1)$, where $N = 2^{\nu}$ and $q = \prod_{i \in [\nprimes]} p_i$ is the product of $\nprimes$ distinct primes, of $u_i \defeq \lceil \log_2 p_i \rceil$ bits each.
A plaintext $m \in \Rq$ encodes up to $N/2$ complex numbers, scaled by a factor $\Delta$.
A ciphertext at {\em level} $l$ is a pair $(c_0, c_1) \in R_{q_l}^2$ with $c_0 + c_1 s \approx m$, for the secret key $s$ and the modulus $q_l = \prod_{i \in [\nprimes - l]} p_i$.
Additions and multiplications by plaintexts act component-wise on the pairs and preserve the level.
A multiplication of two ciphertexts takes three subroutines: {\em tensoring} outputs a triple $(d_0, d_1, d_2)$ with $d_0 + d_1 s + d_2 s^2 \approx m m'$; {\em key switching} (relinearization) turns the triple back into a pair, using a public {\em evaluation key} $\evk$ and a decomposition of $d_2$ into small {\em digits}; standard {\em rescaling} divides by the prime $p_{\nprimes-l-1}$, with rounding, and moves the ciphertext to level $l+1$.

Each multiplication consumes one level, so a modulus of $\nprimes$ primes supports computations of multiplicative depth $\leq \nprimes - 1$.
The security of the scheme relies on the RingLWE assumption, whose hardness is governed by $N$ 
and the size of $q$. For a target security level, a larger modulus requires a larger ring 
dimension~\cite{lattice-estimator,CiC:BCCCDG24}.

\subsection{SNARKs and Verifiable FHE}\label{sec:vfhe-background}
An {\em indexed relation} $\rel$ is a set of tuples $(\ind; \stm; \wit)$ of an index, a statement and a witness; its language $\lang(\rel)$ is the set of pairs $(\ind, \stm)$ for which $\exists\wit:(\ind; \stm; \wit) \in \rel$.

A {\em succinct non-interactive argument of knowledge} (SNARK) for an indexed relation $\rel$ is a tuple of algorithms $(\setup, \preproc, \prove, \vrfy)$ where: $\setup(1^{\secpar})$ outputs a common reference string $\crs$; $\preproc(\crs, \ind)$ outputs a proving key $\pk_{\ind}$ and a verification key $\vk_{\ind}$ for the index $\ind$; $\prove(\pk_{\ind}, \stm, \wit)$ outputs a proof $\pi$ that $\vrfy(\vk_{\ind}, \stm, \pi)$ accepts or rejects.
Informally, the properties of a SNARK are: {\em completeness} (honestly generated proofs are accepted), {\em knowledge soundness} (any efficient prover that outputs a valid proof must know the corresponding witness, except with negligible probability), and {\em succinctness} (proof size and verification time are polylogarithmic in the size of $\wit$, besides reading the statement).

\headingb{vFHE from SNARKs.}
We briefly recall how to construct publicly verifiable FHE from SNARKs.
Let us write $\vcout = \Eval(f, \vmpt, \vcin)$ for the FHE evaluation of a public function $f$ on plaintext inputs $\vmpt$ and ciphertext inputs $\vcin$, e.g., the evaluation of a network with weights $\vmpt$ on the encrypted inputs $\vcin$.
For CKKS, $\Eval(f, \cdot, \cdot)$ unfolds into a sequence of the leveled operations outlined in 
Section~\ref{sec:fhe-background}.
A publicly verifiable FHE scheme is obtained as follows.
Let $\cm$ be a short, binding commitment to the plaintexts $\vmpt$ (when these are public we can assume $\cm = \vmpt$).
A vFHE proof is then a SNARK proof for the relation with index $f$, statement $(\cm, \vcin, \vcout)$ and witness $\vmpt$, which holds if $\cm$ is a commitment to $\vmpt$ and $\vcout = \Eval(f, \vmpt, \vcin)$.

This is the conceptual approach to build vFHE.
The goal of this work is to construct a SNARK that is efficient at proving such relations for $\Eval$, specifically for the CKKS scheme.
Like most efficient SNARKs, we build ours by compiling a polynomial interactive oracle proof (PIOP) with a polynomial commitment scheme (PC); the next section recalls these tools over the rings of proof-friendly CKKS.

\subsection{Proof Systems over Proof-Friendly Rings}\label{sec:rings}\label{sec:piopdef}

\subsubsection{Polynomial interactive oracle proofs}

\begin{definition}[Oracle relations]
An {\em indexed oracle relation} over a ring $\Ring$ is an indexed relation $\rel$ whose index and statement include oracles $\ora{p}$ to polynomials $p \in \Ring[\vec X]$ of specified number of variables and individual degree; the polynomials of the statement's oracles are part of the witness.
When the witness consists only of these polynomials, we write $(\ind, \stm) \in \rel$ for $(\ind; \stm; \wit) \in \rel$.
\end{definition}

\begin{definition}[Polynomial IOPs]
A PIOP $\iopPi$ for an indexed oracle relation $\rel$ over $\Ring$ is an interactive protocol between a prover $\iopP(\ind, \stm, \wit)$ and a verifier $\iopV(\ind, \stm)$.
In each round, $\iopP$ sends oracles and/or ring elements and $\iopV$ sends random challenges; $\iopV$ can query all the oracles (those in $\ind$, $\stm$ and those sent by $\iopP$) at arbitrary points, and at the end accepts or rejects.
$\iopPi$ has {\em perfect completeness} if $\iopV$ accepts in every honest execution on $(\ind; \stm; \wit) \in \rel$, and it is {\em $\delta$-sound} if for every $(\ind, \stm) \notin \lang(\rel)$ and every (unbounded) prover $\adv$, $\Pr[\langle \adv(\ind, \stm), \iopV(\ind, \stm) \rangle = 1] \leq \delta$.
\end{definition}

The definition above states plain soundness; in our work we use the stronger notion of {\em round-by-round (RBR) knowledge}~\cite{STOC:CCHLRR19,TCC:ChiManSpo19}, which gives tight security bounds when multi-round protocols are composed and the Fiat-Shamir transform is applied.
Informally, it bounds by $\delta$, in every round, the probability that a prover turns the protocol from a rejecting to an accepting state (see App.~\ref{app:rbr} for more formal definitions).

A useful tool in PIOPs is the {\em virtual oracle}: its polynomial is defined from the polynomials of other oracles, and each query to it is answered with a few queries to those.
For example, $\ora{p_1 + p_2}$ is queried at $\vec x$ by querying $\ora{p_1}$ and $\ora{p_2}$ at $\vec x$ and adding the answers.
After compilation, virtual oracles cost no commitment: each query to them becomes a few evaluation proofs on the underlying commitments.

\begin{definition}[Virtual oracles~\cite{EC:CBBZ23,AC:CCCFGS26}]\label{def:virtual-oracles}
Given a function $g$ and oracles $\{\ora{p_1}, \ldots, \ora{p_k}\}$, a {\em virtual oracle} $\ora{p^*} = \ora{g(p_1, \ldots, p_k)}$ consists of the list of oracles, of a {\em query map} $\tau$, which maps a point $\vec x$ to a list $\tau(\vec x) = ((j_1, \vec x_1), \ldots, (j_t, \vec x_t))$ of queries (possibly several to the same oracle), and of a function $ev_{g}$ such that $ev_{g}( p_{j_1}(\vec x_1), \ldots, p_{j_t}(\vec x_t), \vec x ) = p^{*}(\vec x)$ for every $\vec x$.
\end{definition}

\headingb{Multilinear extensions.}
The {\em multilinear extension} (MLE) of a function $f: \bin^{\ell} \to \Ring$ is the unique multilinear polynomial $\tilde f \in \Ring[X_1, \ldots, X_\ell]$ that agrees with $f$ on $\bin^{\ell}$, namely $\tilde f(\vec X) = \sum_{\vec b \in \bin^{\ell}} f(\vec b) \, \eq(\vec b, \vec X)$, where
$\eq(\vec X, \vec Y) = \prod_{j} (X_j Y_j + (1 - X_j)(1 - Y_j))$ is the MLE of the equality predicate.
We identify a vector $\vvv \in \Ring^{2^{\ell}}$ with the function $\vec b \mapsto \vvv[\toint(\vec b)]$ and denote its MLE by $\tilde v$.

\headingb{From PIOPs to SNARKs.}
Following~\cite{EC:CHMMVW20,EC:BunFisSze20}, a PIOP over $\Ring$ is compiled with a polynomial commitment (PC) scheme for polynomials over $\Ring$: every oracle sent by the prover is replaced by a commitment to its polynomial, and every query by an evaluation proof.
The oracles of the index are committed once by the SNARK's indexer, and these commitments form its verification key.
The oracles of the statement are commitments as well, like the commitment $\cm$ of Section~\ref{sec:vfhe-background}, unless they are public and the verifier evaluates them itself.
The Fiat-Shamir transform then removes the interaction.
We use an extension of this paradigm in which the PC proves batches of evaluations, of several polynomials at several points, with a single proof~\cite{AC:CCCFGS26}.
In the rest of the paper we focus on the PIOPs, and invoke these results to obtain the SNARK. See~\cite{EC:CHMMVW20,EC:BunFisSze20,AC:CCCFGS26} for formal details.

\subsubsection{Proof-Friendly Rings}
An {\em exceptional set} is a subset $\ExceptionalSet \subset \Ring$ such that $a - b$ is a unit of $\Ring$ for all distinct $a, b \in \ExceptionalSet$.

\begin{lemma}[Generalized Schwartz-Zippel]\label{lemma:generalizedSZ}
Let $\ExceptionalSet \subset \Ring$ be an exceptional set and $f \in \Ring[X_1, \dots, X_\ell]$ a nonzero polynomial of total degree $n$. Then, $\Pr_{\vec r \sample \ExceptionalSet^{\ell}} [ f(\vec r) = 0 ] \leq n / |\ExceptionalSet|$.
\end{lemma}

\headingb{A proof-friendly ciphertext ring $\Rq$.}
We build upon the proof-friendly CKKS of~\cite{C:CCCFGS25}, which works over the ring $\Rq$, 
where $q$ is the product of $\nprimes$ primes of the form $p_i = 2 a_i N/d + 1$, for odd integers 
$a_i$ and a power of two $d$; $p_{\min}$ denotes the smallest one.
The polynomial $(Y^N + 1)$ factors into $N/d$ irreducible polynomials of degree 
$d$ over $\ZZ_{p_i}$, so $\Rq$ is isomorphic to a product of copies of the fields 
$\mathbb{F}_{p_i^{d}}$.

\headingb{The proof ring.}
Let $\varphi \in \ZZ_q[\hY]$ be a monic polynomial of degree $d$ such that, for every $i \in [\nprimes]$, $\varphi_i \defeq \varphi \bmod p_i$ is irreducible over $\ZZ_{p_i}$ (such a $\varphi$ is obtained by the CRT from irreducible polynomials $\varphi_i$ of degree $d$), and let $\Hq \defeq \ZZ_q[\hY]/\varphi(\hY) \cong \prod_{i \in [\nprimes]} \ZZ_{p_i}[\hY]/\varphi_i(\hY) \cong \prod_{i \in [\nprimes]} \mathbb{F}_{p_i^{d}}$.
$\Hq$ has $q^{d}$ elements and contains $\ZZ_q$.
We use a distinct variable $\hY$ for $\Hq$, to keep it apart from the variable $Y$ of $\Rq$.

\headingb{Our exceptional sets.}
We use the exceptional sets of~\cite{AC:CCCFGS26}: $\Esetz \defeq [0, p_{\min}) \subset \ZZ_q$, of size $p_{\min}$, and $\Esetd \subset \Hq$, of size $p_{\min}^{d}$, the set of polynomials of degree $< d$ in $\hY$ with coefficients in $[0, p_{\min})$.
For example, with $p_{\min} = 2^{40}$ we can choose $d = 4$ so that $|\Esetd| = 2^{160}$, which makes the bound of Lemma \ref{lemma:generalizedSZ} negligible.

\headingb{Sumcheck.}
The sumcheck protocol~\cite{FOCS:LFKN90} is a PIOP $\piopsum$ for the relation of the tuples $(y, \ora{p})$ such that $y = \sum_{\vec b \in \bin^{\ell}} p(\vec b)$, for an $\ell$-variate polynomial $p$ over $\Ring$ of individual degree $\leq D$, in which the verifier queries $p$ once, at a random point.
Over a ring, its challenges are sampled from an exceptional set $\ExceptionalSet$ and its soundness error is $\ell D / |\ExceptionalSet|$~\cite{EPRINT:CCKP19}.

\section{Generalizing Proof-Friendly CKKS}\label{sec:gen-pfckks}
The proof-friendly CKKS (pf-CKKS) scheme of~\cite{C:CCCFGS25} is essentially RNS-CKKS with two tweaks:
(i) it uses primes $p_i$ of the form explained in Section~\ref{sec:rings}, so that $\Rq$ has large exceptional sets while enjoying fast arithmetic via incomplete NTTs;
(ii) it emulates the rings $R_{q_l}$ of all the levels as ideals inside $\Rq$, so that relations and proofs can be defined over a single ring.

In this section, we present our generalizations of pf-CKKS that, as argued in 
Section~\ref{sec:approach}, enable cheaper proofs.
First, we replace rescaling by \emph{rational 
rescaling}~\cite{ASPLOS:SamSan24,CCS:CCKKKM25}, and key switching by a radix-gadget 
one; indeed, the operations of~\cite{C:CCCFGS25} are special cases of ours.
Second, we define a formal model for leveled CKKS circuits, whose gates are the individual 
subroutines of the scheme and can be interleaved, making it more expressive than the circuits 
of~\cite{C:CCCFGS25,AC:CCCFGS26}.

\subsection{Proof-Friendly CKKS with Rational Rescaling and Radix-Gadget Key Switching}\label{sec:pfckks-recap}
\subsubsection{Levels as ideals of $\Rq$}
A computation uses $L \ge 1$ levels, numbered from $0$ (inputs) to $L-1$ (outputs), with $L-1$ rescalings between them.
It can support multiplicative depth $L$ if it outputs tensored ciphertexts from the last level, i.e., triples over $\Rlev{L-1}$, that are not key-switched or rescaled.
Given a set of primes $\{p_i\}_{i \in [\nprimes]}$, each level $l \in [L]$ is associated to a set $S_l 
\subseteq [\nprimes]$ of indices and the modulus $q_l \defeq \prod_{i \in S_l} p_i$. In classic 
leveled CKKS, $S_l = [\nprimes - l]$, whereas rational rescaling allows arbitrary sets, e.g., 
disjoint ones, decoupling the scaling factors from the primes' sizes.

For $i \in [\nprimes]$, let $\idem{i} \in \ZZ_q$ be the CRT idempotent of $p_i$, i.e., $\idem{i} \equiv 1 \pmod{p_i}$ and $\idem{i} \equiv 0 \pmod{p_j}$ for $j \ne i$, so that $\sum_i \idem{i} = 1$ and $\idem{i} \idem{j} = \idem{i}$ if $i=j$ and $0$ otherwise.

The {\em level idempotent} and the {\em level ideal} of $l$ are
\[
	\lvl{l} \defeq \sum_{i \in S_l} \idem{i} , \qquad
	\Rlev{l} \defeq \lvl{l} \Rq = \{ a \in \Rq : p_i \mid a,\ \forall i \notin S_l \} ,
\]
an ideal of $\Rq$ isomorphic to $R_{q_l} = \ZZ_{q_l}[Y]/(Y^N+1)$ via reduction modulo $q_l$, with $a \in \Rlev{l}$ if and only if $\lvl{l} a = a$.

For $a \in \Rq$ and a divisor $m = \prod_{i \in S} p_i$ of $q$, $[a]_{m} \in \Rq$ is the unique element with coefficients in $[0, m-1]$ such that $[a]_{m} \equiv a \pmod{p_i}$ for $i \in S$.
For odd $m$, $[a]^{\pm}_{m} \in \Rq$ is the {\em centered} one, with coefficients in $[-\tfrac{m-1}{2}, \tfrac{m-1}{2}]$ (represented modulo $q$).

\subsubsection{Leveled Homomorphic Operations}
A level-$l$ ciphertext is a pair in $\ctl{l} \defeq (\Rlev{l})^2$. The leveled homomorphic operations are defined as follows.

\headingb{Rescaling.}
For $l \in [L-1]$, rescaling moves a ciphertext from level $l$ to level $l+1$: it keeps the primes of $S_l \cap S_{l+1}$, drops those of $S_l \setminus S_{l+1}$ and adds those of $S_{l+1} \setminus S_l$.
Let
\[
	g_l \defeq \gcd(q_l, q_{l+1}) , \quad
	\Pmul{l} \defeq q_{l+1} / g_l , \quad
	\zdrop{l} \defeq \lvl{l} (1 - \lvl{l+1}) ,
\]
so that $\qdrop{l}$ is the product of the dropped primes, $\Pmul{l}$ that of the added ones, and $\zdrop{l}$ the idempotent of the dropped primes.
We assume that every rescaling drops a prime, i.e., $\qdrop{l} > 1$.
The {\em rescaling constant} $\rsc{l} \in \Rlev{l+1}$ is the inverse of $\qdrop{l}$ modulo the primes of $S_{l+1}$, and zero elsewhere:
\begin{equation}\label{eq:pinv}
\qdrop{l} \cdot \rsc{l} = \lvl{l+1} , \qquad \rsc{l} \cdot \zdrop{l} = 0 .
\end{equation}

\noindent
\textbullet~\underline{$\hescale_l(\vc)$}: output $\vc_{\rs} = (c_{\rs,0}, c_{\rs,1})$, where:
	\begin{equation}\label{eq:rescale-def}
		c_{\rs,b} \defeq \rsc{l} \cdot \big( \Pmul{l} \, c_b - [\Pmul{l} \, c_b]^{\pm}_{\qdrop{l}} \big) , \quad b \in \bin .
	\end{equation}
This is the rational rescaling of~\cite{ASPLOS:SamSan24,CCS:CCKKKM25}: multiplying by $\Pmul{l}$ embeds the ciphertext in the modulus $\Pmul{l} q_l = (\qdrop{l}) q_{l+1}$, and the rounded division by $\qdrop{l}$ brings it to $q_{l+1}$, changing the scale by $q_{l+1}/q_l$.
With $S_l = [\nprimes - l]$ it is the rescaling of~\cite{C:CCCFGS25}.
While \cite{ASPLOS:SamSan24,CCS:CCKKKM25} use rational rescaling with primes of $\approx 20$ bits, our definition shows it applies unchanged to the primes of $40$ bits or more that proof-friendly rings need.

\headingb{Tensoring.}
On input two ciphertexts $\vc = (c_0, c_1)$ and $\vc' = (c'_0, c'_1)$, $\premult(\vc, \vc')$ outputs the \emph{tensored ciphertext} $\vd = (d_0, d_1, d_2) \defeq (c_0 c'_0,\ c_0 c'_1 + c_1 c'_0,\ c_1 c'_1) \in \Rq^3$.

\headingb{KeySwitch.}
Fix a {\em radix base} $2^{\wrad}$, $\wrad \ge 1$, and let $\udig{i} \defeq \lceil u_i / \wrad \rceil$: the (balanced) {\em digits} of $a \in \Rq$ at $p_i$ are the $\udig{i}$ elements $\rdig{a}{i}{h} \in \Rq$ with coefficients in $[-2^{\wrad-1}, 2^{\wrad-1})$ (represented modulo $q$) whose recomposition $\sum_{h} 2^{\wrad h} \rdig{a}{i}{h}$, computed over the integers, is congruent to $a$ modulo $p_i$ and has, among all such recompositions, coefficients of smallest absolute value; it is $[a]^{\pm}_{p_i}$ whenever $[a]^{\pm}_{p_i}$ is such a recomposition, e.g., when $\udig{i} = 1$ (\extref{app:proofs-sec3}{App.~B.1}).
For a level $l$, with $\ndig{l} \defeq \sum_{i \in S_l} \udig{i}$ digits, the {\em gadget vector} $\gad{l} \in \ZZ_q^{\ndig{l}}$ holds the entries $2^{\wrad h} \idem{i}$ ($i \in S_l$, $h \in [\udig{i}]$) and the {\em gadget decomposition} $\gdec{l}{a} \in \Rq^{\ndig{l}}$ lists the digits in the same order, so that $\langle \gad{l}, \gdec{l}{a} \rangle = \lvl{l} \, a$ (\extref{app:proofs-sec3}{App.~B.1}).

\noindent
\textbullet~\underline{$\keyswitch_l(\evk_l, \vd)$}: on input a tensored ciphertext $\vd$ and a key switching key $\evk_l = (\evk_{l,0}, \evk_{l,1})$, two vectors over $\Rlev{l}$ of length $\ndig{l}$ (generated as in App.~\ref{app:relaxed}), output $\vc_{\ks} = (c_{\ks,0}, c_{\ks,1})$, with
	\begin{equation}\label{eq:ks-def}
		c_{\ks,b} \defeq d_b + \langle \evk_{l,b}, \gdec{l}{d_2} \rangle , \quad b \in \bin .
	\end{equation}

	This is the radix gadget of~\cite{FOCS:BraVai11,SAC:BEHZ16}. With $\wrad \ge \max_i u_i$ 
	(one digit per 
	prime, the 
	centered residue $[a]^{\pm}_{p_i}$) it is the RNS-gadget key switching 
	of~\cite{C:CCCFGS25} with centered residues. With a smaller $\wrad$ it reduces the noise at 
	the price of more digits per level.
	\ifExtended
	The same gadget also covers key switching with special primes~\cite{C:GenHalSma12}. Let $S_P \subseteq [\nprimes]$ be a set of special primes, disjoint from $S_l$ and $S_{l+1}$, with product $P$. The key encrypts $P \, \gad{l}[h] \, s^2$ over the level extended with the special primes, i.e., modulo $P q_l$, and Eq.~\eqref{eq:ks-def} becomes
	\[
		c_{\ks,b} \defeq P \, d_b + \langle \evk_{l,b}, \gdec{l}{d_2} \rangle , \quad b \in \bin ,
	\]
	computed over the extended level. The products $\langle \evk_{l,b}, \gdec{l}{d_2} \rangle$ decrypt to $P \, d_2 s^2$, since the key encrypts $P \, \gad{l}[h] \, s^2$: thus we multiply $d_0$ and $d_1$ by $P$ to bring them to the same scale. The output decrypts, modulo $P q_l$, to $P \, (d_0 + d_1 s + d_2 s^2)$ plus the key switching error, and the division by $P$ is left to the rescaling that follows every key switching in our circuits. A single rescaling, from the primes of $S_l \cup S_P$ to those of $S_{l+1}$, divides by $P$ and changes the level: it is $\hescale_l$ of Eq.~\eqref{eq:rescale-def} with $P \cdot \qdrop{l}$ in place of $\qdrop{l}$, dropping the special primes together with those of $S_l \setminus S_{l+1}$ (a ciphertext that reaches it without being key-switched is first multiplied by $P$). Hence, special primes add no witness and no check: the relation of key switching keeps its digits, with their recomposition and range checks, and only its gate check changes, to $P \, d_b$ in place of $d_b$; that of rescaling keeps its two remainders, whose range grows by $\log_2 P$ bits.
	\fi

\headingb{Linear Operations.}
For $\kappa \in \{2,3\}$, $\lingate_{\kappa,l}$ subsumes the additions and scalar multiplications of CKKS at level $l$, on standard ($\kappa = 2$) or tensored ($\kappa = 3$) ciphertexts.

\noindent
\textbullet~\underline{$\lingate_{\kappa,l}(M, b, \vx)$}: on input a matrix $M \in \Rq^{n \times \nin}$ and a vector $b \in \Rq^{n}$ of plaintexts, and $\nin$ tuples given component-wise, $\vx = (\vx_0, \dots, \vx_{\kappa-1}) \in (\Rq^{\nin})^{\kappa}$, output the $n$ tuples
	\begin{equation}\label{eq:lin-def}
		\big( M \vx_0 + \lvl{l} \, b,\ M \vx_1,\ \dots,\ M \vx_{\kappa-1} \big),
	\end{equation}
where $\lvl{l}$ embeds $b$ at level $l$.

All operations respect levels (\extref{app:proofs-sec3}{App.~B.1}): on inputs at level $l$, $\lingate_{\kappa,l}$, $\premult$ and $\keyswitch_l$ output tuples over $\Rlev{l}$, and $\hescale_l$ outputs a level-$(l+1)$ ciphertext, which modulo $q_{l+1}$ is the rounded division of standard CKKS.

A full-fledged CKKS multiplication of two level-$l$ ciphertexts is the composition $\hescale_l \circ \keyswitch_l(\evk_l, \cdot) \circ \premult$.
Keeping the three steps separate allows linear operations to be interleaved, enabling {\em 
lazy relinearization}: tensored ciphertexts are linearly combined {\em before} a single key 
switching, saving on key switchings and rescalings.

As in~\cite{C:CCCFGS25}, we use {\em relaxed} versions $\relx{\hescale}_l(\vc; \vr)$ and $\relx{\keyswitch}_l(\evk_l, \vd; \vw)$ of rescaling and key switching, where digits and remainders are replaced by {\em some} small representatives of the right residue classes, supplied as an {\em admissible witness} $\vr$, resp.\ $\vw$ (App.~\ref{app:relaxed}).
These relaxed operations are useful as they allow more efficient range checks with power-of-two bounds.

\subsection{Leveled CKKS Circuits}\label{sec:leveled-circuits}

We model a pf-CKKS computation as a circuit whose gates are labeled by the types
\[
	\gtypes \defeq \{ \linct, \premult, \linthree, \keyswitch, \links, \hescale \} ,
\]
where $\linct$ and $\links$ compute $\lingate_2$ and differ only by their position in the dataflow (on the ciphertexts entering a level, resp.\ on the outputs of $\keyswitch$), and the others compute the operation of their name.
We call $\linct$, $\linthree$ and $\links$ the $\lingate$ gates: each computes {\em one} output 
of a linear operation of Eq.~\eqref{eq:lin-def}, acting on all the tuples of its level.

\begin{definition}[Leveled pf-CKKS circuit]\label{def:leveled-circuit}
A leveled pf-CKKS circuit $\fhecirc$ with $n_p$ plaintext inputs, $n_c$ ciphertext inputs and $n_o$ outputs is described as follows:
\begin{itemize}[leftmargin=*]
	\item {\em Levels and blocks.} A number $L$ of levels with their sets of indices $S_l \subseteq [U]$. For every $\sfT \in \gtypes$ and $l \in [L]$, the pair $(\sfT,l)$ identifies a {\em block} of $n_{\sfT,l}$ gates of type $\sfT$ at level $l$, with $n_{\ks,l} = n_{\linthree,l}$ for $l < L-1$, and $n_{\sfT,L-1} = 0$ for $\sfT \in \{\keyswitch, \links, \hescale\}$ (the last level has no key switching or rescaling).
	\item {\em Wires.} One wire per input and per gate: $\wires \defeq \wires_{\sfpt} \sqcup \wires_{\sfct} \sqcup \bigsqcup_\sfT \wires_\sfT$ with the sets $\wires_{\sfpt} = \{(\sfpt,j)\}_{j \in [n_p]}$, $\wires_{\sfct} = \{(\sfct,j)\}_{j \in [n_c]}$ and $\wires_\sfT = \{(\sfT,l,i)\}_{l, i \in [n_{\sfT,l}]}$ that carry one element, a pair and a $\beta_\sfT$-tuple of $\Rq$, respectively. Here $\beta_\sfT = 3$ for $\premult$ and $\linthree$ (tensored ciphertexts) and $2$ otherwise; $(w, c)$ denotes the $c$-th coordinate of the wire $w$ and for a set $\mathcal U$, $\coord(\mathcal U)$ are the coordinates of the wires in $\mathcal U$. Every non-plaintext wire is indexed by a level ($0$ for $\wires_{\sfct}$, $l$ for wires $(\sfT,l,i)$, or $l+1$ if $\sfT = \hescale$).
	\item {\em Wiring.} The topology is given by {\em selectors}: for a block $(\sfT,l)$ with $\sfT \in \{\premult, \hescale\}$, $\sel_{\sfT,l}$ gives the wires that feed the inputs of the gate $(\sfT,l,i)$: 
	$\sel_{\premult,l} : [n_{\premult,l}] \times [2] \to \wires$ and $\sel_{\rs,l} : [n_{\rs,l}] \to \wires \cup \{0\}$.
	For a block with $\sfT \in \lintypes$ the {\em plaintext selector} $\sel_{\sfT,l} : [n_{\sfT,l}] \times [\nin_{\sfT,l}+1] \to \coord(\wires_{\sfpt}) \cup \{0\}$ identifies which wires of the plaintext inputs define the entries of the matrix $(M_{\sfT,l} \mid b_{\sfT,l})$, one row per gate (the last column being $b_{\sfT,l}$), with $\nin_{\sfT,l}$ defined below.
	The {\em output selector} $\sel_{out} : [n_o] \to \wires$ gives the wire of the $j$-th circuit's output.
\end{itemize}
The wiring must respect the following {\em dataflow rules}, which fix the {\em pool} $\pool_\sfT$ of wires that a gate of type $\sfT$ may read, among those of its own level:
(a) the $\linct$ gates read all of $\pool_{\linct} \defeq \wires_{\sfct} \sqcup \wires_{\rs}$, the ciphertexts entering the level; (b) the two inputs of a $\premult$ gate are wires from $\pool_{\premult} \defeq \wires_{\linct}$ (possibly the same); (c) the $\linthree$ gates read all of $\pool_{\linthree} \defeq \wires_{\premult}$; (d) the $i$-th $\keyswitch$ gate reads the $i$-th gate of $\pool_{\ks} \defeq \wires_{\linthree}$; (e) the $\links$ gates read all of $\pool_{\links} \defeq \wires_{\ks}$; (f) the input of a $\hescale$ gate is a wire from $\pool_{\rs} \defeq \wires_{\linct} \sqcup \wires_{\links}$, or $0$; (g) every circuit output is a wire from $\pool_{out} \defeq \wires_{\linct} \sqcup \wires_{\rs} \sqcup \wires_{\linthree}$ of any level, a ciphertext or a tensored ciphertext.
We denote by $\pool_{\sfT,l}$ the wires of level $l$ in $\pool_\sfT$.
For $\sfT \in \lintypes$, $\nin_{\sfT,l} \defeq |\pool_{\sfT,l}|$ and the block $(\sfT,l)$ computes $\lingate_{\beta_\sfT,l}(M_{\sfT,l}, b_{\sfT,l}, \vx)$ on the $\nin_{\sfT,l}$ tuples $\vx$ carried by $\pool_{\sfT,l}$.
\end{definition}

\headingb{Execution trace of leveled circuits.}
Fix inputs $\vmpt \in \Rq^{n_p}$ and $\vcin \in (\ctl{0})^{n_c}$.
A {\em wire assignment} is a vector $\vV \in \Rq^{\nW}$, with $\nW \defeq |\coord(\wires)|$, that gives every wire $w$ a value $\vV[w]$ of its shape; $\vV[\mathcal U]$ denotes its subvector on the wires in $\mathcal U$, and $\vV[0]$ is a zero tuple.
For a gate $g = (\sfT,l,i)$, the {\em input values} $\inof_g(\vV)$ are: the subvector selected by $\sel_{\sfT,l}(i,\cdot)$, the triple $\vV[(\linthree,l,i)]$ for a key switching gate (rule (d)) or, for a $\lingate$ gate, its row of selected plaintexts with all the tuples $\vV[\pool_{\sfT,l}]$ of level $l$ from $\pool_{\sfT,l}$. The {\em output values} are $\outof(\vV) \defeq (\vV[\sel_{out}(j)])_{j \in [n_o]} \in (\Rq^3)^{n_o}$ (if an output is a pair $(c_0, c_1)$, we assume it written as the triple $(c_0, c_1, 0)$).
A {\em witness assignment} $\vw = (\vw_g)_g$ gives every key switching gate its digit vector $\vw_g \in \Rq^{\ndig{l}}$ and every rescaling gate its remainders $(r_0, r_1)$.
\begin{definition}[Execution Trace]\label{def:execution}
An {\em execution trace} of a circuit $\fhecirc$ on $(\vmpt, \vcin)$ is a pair $(\vV, \vw)$ of a wire assignment and a witness assignment such that: $\vV[(\sfpt,j)] = \vmpt[j]$, $\vV[(\sfct,j)] = \vcin[j]$, and for every gate $g$, $\vV[g]$ is computed correctly from its inputs (possibly using a witness), i.e.,
\begin{equation}\label{eq:execution-rel}
	\vV[g] = \relx{\sfT}_l\big( \inof_g(\vV);\ \vw_g \big) \quad \forall g = (\sfT,l,i).
\end{equation}
Above, $\relx{\sfT}_l$ is $\relx{\keyswitch}_l(\evk_l, \cdot; \cdot)$ or $\relx{\hescale}_l$, and $\relx{\sfT}_l(\inof_g(\vV); \vw_g) \defeq \sfT_l(\inof_g(\vV))$ for the $\lingate$ and $\premult$ gates, which have no witness.
We define the {\em evaluation} $\fhecirc^{\relx{\he}}(\vmpt, \vcin)$ as the set of output values $\outof(\vV)$ of all the execution traces of $\fhecirc$ on $(\vmpt, \vcin)$.
\end{definition}
Since we allow execution traces with relaxed operations, $\fhecirc^{\relx{\he}}(\vmpt, \vcin)$ is a set, which contains the {\em exact} evaluation, i.e., the output of the trace with the exact digits and remainders, denoted $\fhecirc^{\he}(\vmpt, \vcin)$.

\section{The Modular vCKKS Constraint System}\label{sec:constraint-system}
We now define the \emph{vCKKS constraint system}, the second intermediate representation of our toolchain: an indexed oracle relation $\relckt$ that, for an index describing a leveled pf-CKKS circuit, is satisfied exactly by the correct evaluations of the circuit (Theorem~\ref{thm:constraint-system}).
We build it in three steps: a relation for each gate (Section~\ref{sec:relations-procedures}), the batching of these relations over all the gates of a type (Section~\ref{sec:wired}) and their composition along the dataflow (Section~\ref{sec:checks}).

\subsection{Verifying Homomorphic Operations}\label{sec:relations-procedures}
The first step to define our modular constraint system is showing that the computation of every gate of type $\sfT$ at level $l$ can be reduced to checking that a tuple $(\vin, \vout, \vw)$---the gate's input, output and potential witness (e.g., the digits for key switching)---is in a relation $\rel_{\sfT,l}$.
We define each $\rel_{\sfT,l}$ as the conjunction of two arithmetic checks---the {\em gate check} $\vout = F_{\sfT,l}(\vin, \vw)$ and the {\em side check} $H_{\sfT,l}(\vin, \vout, \vw)=\0$---and of a range check on every entry $w_k$ of the witness. We model the latter via the indexed relation $\relrange \defeq \{ (u; w) : \normty{w + 2^{u-1} \onepoly} < 2^{u} \}$, with $\onepoly \defeq \sum_{j \in [N]} Y^j$ the all-ones polynomial; this ensures that the coefficients of $w$ are in $[-2^{u-1}, 2^{u-1})$ modulo $q$, i.e., in $[0, 2^u)$ after a public shift. That is,
\begin{eqnarray}
	\rel_{\sfT,l} = \big\{  ((\vin, \vout); \vw) :&& {}  \vout = F_{\sfT,l}(\vin, \vw) \label{eq:gate-check} \\
	&&  \wedge \; H_{\sfT,l}(\vin, \vout, \vw) = \0 \nonumber \\
	&&  \wedge \; (u_k; w_k) \in \relrange \ \forall k \big\}, \nonumber
\end{eqnarray}
where $u_k$ defines the range of $w_k$.

We summarize the checks of all gates in Table~\ref{tab:gates} (App.~\ref{app:gate-table}) and prove in \extref{app:proofs-sec4}{App.~B.2} that they capture the correctness of the operations of Section~\ref{sec:gen-pfckks}.
The checks of $\lingate_\kappa$ and $\premult$ are straightforward, while those of key switching generalize~\cite{C:CCCFGS25} to the radix gadget: the side check $d_2 - \langle \gad{l}, \vw \rangle = 0$ recomposes $d_2$ from the digits, which are all range-checked with $u = \wrad$, at every level.

\headingb{Arithmetization of rescaling.}
Our arithmetization of rescaling is new.
The witness is the pair of remainders $\vr = (r_0, r_1)$ of $\relx{\hescale}_l(\vc; \vr)$, and the three checks are, for $b \in \bin$,
\begin{equation}\label{eq:rs-checks}
\begin{gathered}
	c_{\rs,b} = \rsc{l} \cdot (\Pmul{l} \cdot c_b - r_b) , \qquad \zdrop{l} \cdot (\Pmul{l} \cdot c_b - r_b) = 0 , \\
	(\urs{l}; r_b) \in \relrange ,
\end{gathered}
\end{equation}
with $\urs{l} \defeq \lceil \log_2 (\qdrop{l}) \rceil$.
The first one, the gate check, is the equation defining $\relx{\hescale}_l(\vc; \vr)$.
The second, the side check, encodes the congruences $p_i \mid r_b - \Pmul{l} c_b$ of the dropped primes, as $\zdrop{l} = \sum_{i \in S_l \setminus S_{l+1}} \idem{i}$.
The range check ensures that $r_b$ is a small centered representative, with coefficients in $[-2^{\urs{l}-1}, 2^{\urs{l}-1})$.

This arithmetization differs from~\cite{C:CCCFGS25} in two aspects.
First, it captures rational rescaling; standard rescaling is the case $S_{l+1} \subset S_l$, where $\Pmul{l} = 1$.
Second, and more crucially, it needs no range check on the outputs $\vc_{\rs}$: since $\rsc{l} \in \Rlev{l+1}$, the gate check places $\vc_{\rs}$ in the ideal of level $l+1$, where it is uniquely determined by $\vc$ and $\vr$.
In~\cite{C:CCCFGS25,AC:CCCFGS26} the two outputs are range-checked with a bound of the size of the modulus of the next level, which is not a power of two and thus costs two power-of-two range proofs each; with the two remainders, this is six range proofs per rescaling against our two, i.e., $3\times$ fewer.

\subsection{Batching the checks of all gates}\label{sec:layout}\label{sec:wired}
Section~\ref{sec:relations-procedures} gives one relation per gate, but a circuit has many gates of each type, at several levels.
In this section, we define a syntax to check all the gates of a type at once, across all levels. Intuitively, assuming the vector storing an execution trace, we define one {\em wired check} per type that applies the gate check to all of them, reading the inputs of each gate according to the circuit wiring.
This allows us to later modularly define the constraint system as the composition of these wired checks, one per type.

We give here the notions that the constraint system uses; the full definitions follow~\cite{AC:CCCFGS26} and are in App.~\ref{app:predicates}.

\headingb{Layout.}
Let $\nmax \defeq \max_{\sfT,l} n_{\sfT,l}$, $\delta \defeq \ceil{\log_2 L}$, $\mu \defeq \ceil{\log_2 \nmax}$ and $\Gsz \defeq 2^{\delta + \mu}$.
We lay out an execution trace $(\vV,\vw)$ by gate type, level and position: $\vV_\sfT \in (\Rq^{\Gsz})^{\beta_\sfT}$ and $\vw_\sfT$ hold $\vV[g]$ and $\vw_g$ at the entry $(l,s) \in [2^{\delta}] \times [2^{\mu}]$ of the gate $g = (\sfT,l,s)$, with digit vectors zero-padded to $\ndig{\max} \defeq \max_l \ndig{l}$ entries; so $\vw = (\vw_{\ks}, \vw_{\rs})$.
The entries $(l,s)$ at which no gate exists and the padded digit entries are $\0$; we call them {\em padding positions}.
We write $\vV_{\sfpt} \defeq \vV[\wires_{\sfpt}]$, $\vV_{\sfct} \defeq \vV[\wires_{\sfct}]$, and $\tilde v$ for the MLE of $\vvv$.

\headingb{Wired checks and relations.}
The {\em wired check} $F^{\wdec}_\sfT$ and the {\em wired side check} $H^{\wdec}_\sfT$ compute the arithmetic checks of all the $\sfT$ gates. Namely, at the entry $(l,s)$ of a gate $g = (\sfT,l,s)$,
\begin{align*}
	F^{\wdec}_\sfT(\ind_\sfT, \vV[\pool_\sfT], \vw_\sfT)[(l,s)] & = F_{\sfT,l}(\inof_g(\vV), \vw_g) , \\
	H^{\wdec}_\sfT(\ind_\sfT, \vV[\pool_\sfT], \vV_\sfT, \vw_\sfT)[(l,s)] & = H_{\sfT,l}(\inof_g(\vV), \vV[g], \vw_g) ,
\end{align*}
where $\vV_{\sfpt}$ is an additional input for $\sfT \in \lintypes$, and the witness (resp. side checks) are used (resp. defined) only for key switching and rescaling.
Here $\ind_\sfT$ collects what the maps $F^{\wdec}_\sfT$ and $H^{\wdec}_\sfT$ need besides the trace:
(1) a {\em wiring predicate} $\wiring_\sfT$, a $\{0,1\}$-valued function that encodes the selectors as in GKR~\cite{STOC:GolKalRot08} and selects the inputs $\inof_g(\vV)$ of all the gates,
and (2) public {\em constant vectors}, which hold the constants of each level.
The wired checks depend on the circuit's topology and constants only through the wiring predicates and the constant vectors in $\ind_\sfT$.

The {\em wired relations} $\relF{\sfT}$ and $\relH{\sfT}$ (only for key switching and rescaling) are the indexed oracle relations that state $\vV_\sfT = F^{\wdec}_\sfT(\ind_\sfT, \ldots)$, resp.\ $H^{\wdec}_\sfT(\ind_\sfT, \ldots) = \0$, whose index includes oracles to the MLEs of $\wiring_\sfT$ and of the constant vectors, and the statement has oracles to the MLEs of the other vectors. More details are provided in App.~\ref{app:predicates}.

\headingb{Range checks.}
The range checks of the gates are batched by common bound.
Overloading notation, $\relrange$ denotes also an indexed oracle relation on MLEs: $(u, \ora{\tilde v}) \in \relrange$ means $(u; v_k) \in \relrange$ for every entry $v_k$ of $\vvv$.
All the digits in $\vw_{\ks}$ have radix base exponent $\wrad$, and the remainders $\vw_{\rs,l}$ of level $l$ the exponent $\urs{l}$. So all the range checks are:
\begin{equation}\label{eq:exec-range}
\begin{aligned}
	& \big( \wrad, \ora{\tilde w_{\ks}} \big) \in \relrange , \\
	& \big( \urs{l}, \ora{\tilde w_{\rs,l}} \big) \in \relrange \ \ \forall l \in [L-1].
\end{aligned}
\end{equation}

\subsection{The vCKKS Constraint System}\label{sec:checks}
We now present the vCKKS constraint system that is obtained through the composition of the wired relations from the previous section.
One crucial idea behind the design of this composition is that we minimize the number of 
non-deterministic values, which in turn minimizes the number of committed values, which are 
costly.
Therefore, as much as possible, we compose the wired checks {\em sequentially} following the order of the dataflow within a level,
\begin{equation}\label{eq:type-order}
	\linct \prec \premult \prec \linthree \prec \keyswitch \prec \links \prec \hescale .
\end{equation}
Across levels this order would close a cycle, since the rescalings of a level enter the next one.
We break the cycle by making $\vV_{\rs}$, the outputs of rescaling, non-deterministic.
\begin{definition}[vCKKS constraint system]\label{def:constraint-system}
The {\em vCKKS constraint system} is the indexed oracle relation
\begin{equation}\label{eq:rel-circuit}
\begin{split}
	\relckt \defeq \Big\{ \big( \ind,\ (\ora{\tvmpt}, \ora{\tvcin}, \ora{\tvcout}, \ora{\tilde V_{\rs}}, \ora{\tilde w}) \big) ~: \\
	\cscirc(\ind; \vmpt, \vcin, \vcout, \vV_{\rs}, \vw) = \0 \ \wedge\ \eqref{eq:exec-range} \Big\} ,
\end{split}
\end{equation}
where:
\begin{itemize}[leftmargin=*]
	\item the {\em index} is $\ind \defeq ((\ind_\sfT)_{\sfT \in \gtypes}, \ora{\widetilde{\wiring}_{out}}, \wrad, (\urs{l})_{l})$, where each $\ind_\sfT$ is the index of the wired relations (see Section~\ref{sec:wired}), $\widetilde{\wiring}_{out}$ the MLE of the output wiring predicate which encodes the output selector $\sel_{out}$, and  $\wrad$, $(\urs{l})_{l}$ are the indices of the range checks \eqref{eq:exec-range};
\item a {\em statement} consists of oracles to the MLEs of the inputs $\vmpt \in \Rq^{n_p}$ (laid out as $\vV_{\sfpt}$) and $\vcin \in (\Rq^2)^{n_c}$, of a claimed output $\vcout \in (\Rq^3)^{n_o}$ (as triples, Section~\ref{sec:leveled-circuits}), of $\vV_{\rs} \in (\Rq^{\Gsz})^2$ and of $\vw = (\vw_{\ks}, \vw_{\rs})$, laid out as in Section~\ref{sec:layout}; the {\em witness} is $(\vmpt, \vcin, \vcout, \vV_{\rs}, \vw)$;
	\item $\cscirc(\ind; \cdot)$ is the {\em sequential composition} of the wired checks, a polynomial map of the vectors of the index and of the statement computed as follows:
	
	(i) set $\bar\vV_{\sfpt} \defeq \vmpt$, $\bar\vV_{\sfct} \defeq \vcin$ and $\bar\vV_{\rs} \defeq \vV_{\rs}$;
	
	(ii) for every type $\sfT \neq \hescale$, in the order $\prec$, set $\bar\vV_\sfT \defeq F^{\wdec}_\sfT(\ind_\sfT, \bar\vV_{\sfpt}, \bar\vV[\pool_\sfT])$ for $\sfT \in \lintypes$, $\bar\vV_{\premult} \defeq F^{\wdec}_{\premult}(\ind_{\premult}, \bar\vV[\pool_{\premult}])$ and $\bar\vV_{\ks} \defeq F^{\wdec}_{\ks}(\ind_{\ks}, \bar\vV[\pool_{\ks}], \vw_{\ks})$;
	
	(iii) let $\outof(\bar\vV)[j] = \sum_x \wiring_{out}(j,x) \, \bar\vV[x]$ be the output selection, then $\cscirc(\ind; \vmpt, \vcin, \vcout, \vV_{\rs}, \vw)$ outputs
\begin{eqnarray}\label{eq:circuit-C}
	\Big( & \vV_{\rs} \! - \! F^{\wdec}_{\rs}\big( \ind_{\rs}, \bar\vV[\pool_{\rs}], \vw_{\rs} \big),
	 H^{\wdec}_{\ks}\big( \ind_{\ks}, \bar\vV[\pool_{\ks}], \bar\vV_{\ks}, \vw_{\ks} \big), \nonumber \\
	& \quad H^{\wdec}_{\rs}\big( \ind_{\rs}, \bar\vV[\pool_{\rs}], \vV_{\rs}, \vw_{\rs} \big), 
	 \outof(\bar\vV) - \vcout \Big).
\end{eqnarray}
\end{itemize}
\end{definition}
The system is modular: one can add a new gate type by specifying its relation $\rel_{\sfT,l}$ and the order of its checks in eq.~\eqref{eq:type-order}, and a gate type can be removed when not used.

In the following theorem we show that $\relckt$ captures exactly the computations of leveled pf-CKKS circuits. Intuitively, its proof follows from the composition of the wired relations and induction along $\prec$ (see \extref{app:proof-thm-cs}{App.~B.2}).
\begin{theorem}[Correctness of vCKKS]\label{thm:constraint-system}
Let $\fhecirc$ be a leveled pf-CKKS circuit and $\ind_\fhecirc$ the index formed by the oracles to the MLEs of the wiring predicates of its selectors and of the constant vectors of its $L$, $(S_l)_l$, $\wrad$ and $\evk$, and by $(\wrad, (\urs{l})_{l})$.
For all $\vmpt \in \Rq^{n_p}$, $\vcin \in (\ctl{0})^{n_c}$ and $\vcout \in (\Rq^3)^{n_o}$, there exist $\vV_{\rs}$ and $\vw$ with $(\ind_\fhecirc; \stm; \wit) \in \relckt$, where $\wit \defeq (\vmpt, \vcin, \vcout, \vV_{\rs}, \vw)$ and $\stm$ consists of the oracles to these vectors, if and only if $\vcout \in \fhecirc^{\relx{\he}}(\vmpt, \vcin)$.
\end{theorem}

\section{Proving vCKKS via Homomorphic Hashing}\label{sec:homhash}

We provide a new family of homomorphic hash functions to the proof ring $\Hq$ and their corresponding Hash\&Prove lemma (Section~\ref{sec:hash-prove}).
We show that the hash of a committed polynomial is a virtual oracle of it (Section~\ref{sec:virtual-hashed-oracle}), and prove the vCKKS constraint system over $\Hq$, on the hashed vectors (Section~\ref{sec:hq-piops}), by a PIOP composed of one PIOP per gate type (Section~\ref{sec:hq-subrelations}).
\subsection{Our PIOP-friendly Homomorphic Hash}\label{sec:hash-prove}\label{sec:our-hash}
To improve the efficiency of our proof systems, we use the homomorphic hashing approach of \cite{CCS:FioGenPas14,PKC:BCFK21}, with a new family of hash functions from $\Hq[Y]$ to the proof ring $\Hq$: the evaluation at a key,
\begin{align*}
\H & \defeq \{ \hh_\alpha: \Hq[Y] \to \Hq : \alpha \in \Esetd^{*} \} , \quad \hh_\alpha :  u(Y)  \mapsto  u(\alpha) , \\
\Esetd^{*} & \defeq \{ \alpha \in \Esetd : \forall j \in [\nu]~( 1 + \alpha^{2^j}) \text{ is a unit in } \Hq \} ,
\end{align*}
for $N = 2^{\nu}$; $\hh_\alpha$ is extended to vectors component-wise.
\begin{theorem}\label{thm:hash}
$\H$ is a family of homomorphic hash functions~\cite{PKC:BCFK21}: every $\hh_\alpha$ is a ring homomorphism that is the identity on $\Hq$, the uniform sampling $\hh_\alpha \sample \H$ is a public-coin process, and $\H$ is $\varepsilon$-universal for $\varepsilon(n) = n/|\Esetd^{*}|$, i.e., $\Pr_{\alpha \sample \Esetd^{*}}[\hh_\alpha(u) = \hh_\alpha(u')] \leq \varepsilon(n)$ for any distinct $u, u' \in \Hq[Y]$ of degree $\leq n$, where $|\Esetd^{*}| \geq |\Esetd| - \nprimes(N-1)$.
\end{theorem}
The proof is in App.~\ref{app:proof-thm-hash}.

The following lemma, which distills the core result of \cite[Section 3]{PKC:BCFK21}, says that low-degree arithmetic computations over $\Rqp \defeq \Hq[Y]/(Y^N+1)$ can be probabilistically checked over hashed inputs and outputs. For an arithmetic circuit $\circuit$ (with addition and multiplication gates) and a ring $R$, $\circuit^{R}$ denotes the polynomial map that it computes over $R$; we use the same superscript for the map $\cscirc(\ind; \cdot)$ of Definition~\ref{def:constraint-system}. A claim $\circuit^{\Rqp}(\vec x) = \vec y$ (with $\vec x, \vec y$ given by their representatives of degree $< N$ in $\Hq[Y]$) becomes $\exists \vec q$ with $\circuit^{\Hq[Y]}(\vec x) = \vec y + \vec q \cdot (Y^N + 1)$, which can be checked on the hashed inputs/outputs under a random key, over $\Hq$, where the size of the elements is independent of $N$.
\begin{lemma}[Hash\&Prove]\label{lemma:hash-prove}
Let $\circuit$ be an arithmetic circuit with $n$ inputs and $m$ outputs. Let $\vec x \in \Hq[Y]^{n}$ with entries of degree $< N$.
Then for any $\vec y^* \in \Hq[Y]^{m}$ with entries of degree $< N$ such that $\circuit^{\Rqp}(\vec x) \neq \vec y^*$, and any $\vec q^* \in \Hq[Y]^{m}$,
\[
\Pr_{\alpha \sample \Esetd^{*}}\big[ \circuit^{\Hq}(\hh_\alpha(\vec x)) = \hh_\alpha\big(\vec y^* + \vec q^*\cdot (Y^N + 1) \big) \big] \leq \frac{\Delta}{|\Esetd^{*}|} ,
\]
where $\Delta \defeq \max\{ \deg_{Y} \circuit^{\Hq[Y]}(\vec x),\ N + \deg_Y(\vec q^*),\ N-1 \}$.
\end{lemma}

The proof is in App.~\ref{app:proof-hash-prove}. We can apply the lemma to computations over $\Rq$ as follows. To hash $v \in \Rq$, we see it as a polynomial of degree $< N$ with coefficients in $\ZZ_q \subset \Hq$ and set $\hh_\alpha(v) = v(\alpha) \in \Hq$.
Since $\alpha^N \neq -1$ in general, $\hh_\alpha$ is a homomorphism of $\ZZ_q[Y]$ and not of $\Rq$: this is exactly the setting of Lemma~\ref{lemma:hash-prove}, with $\Rqp \supset \Rq$, which lets us check computations over $\Rq$ on their hashes in $\Hq$, whose elements have size $d \log q$ instead of $N \log q$.

\subsection{Using Homomorphic Hashing within PIOPs}
In this section and the next one we show how to apply the Hash\&Prove lemma to the polynomial map $\cscirc$ of the vCKKS constraint system.
By the approach of~\cite{PKC:BCFK21}, the prover would have to commit to the hashed vectors over $\Hq$ and prove that they are the hashes of committed $\Rq$-vectors.
In contrast, with our hash family neither step is needed. First, we show that if an $\Rq$-vector is committed in unpacked form over $\Hq$ (Section~\ref{sec:pack-unpack}), then its hash is a {\em virtual oracle} of the committed polynomial (Section~\ref{sec:virtual-hashed-oracle}).
Second, in Section~\ref{sec:hq-piops} we prove $\cscirc$ with a PIOP over the proof ring whose oracles are these \emph{virtual} hashed oracles.

\subsubsection{Packing\&Unpacking Multilinear Polynomials}\label{sec:pack-unpack}
Let $N = 2^{\nu}$, and denote for brevity $\vec X = (X_1, \ldots, X_\ell)$ and $\vec Z = (Z_1, \ldots, Z_\nu)$.
We recall the packing and unpacking functions of~\cite{AC:CCCFGS26}\footnote{Our functions use the same formulas of~\cite{AC:CCCFGS26}, with slightly different domains: here unpacked polynomials are over $\Hq$ instead of $\Rq$, and $\pack$ takes polynomials over $\Hq$ to polynomials over $\Rqp$.}, which allow switching between two different
representations of a multilinear polynomial in $\Rq[\vec X]$.

The function $\unpack$ takes a multilinear polynomial $\tilde v \in \Rqml[\vec X]$ and returns a multilinear polynomial $\upk{v} \in \Hqml[\vec X, \vec Z]$ with coefficients in $\ZZ_q$, defined as follows:
\begin{align}
&\unpack: \Rqml[\vec X] \to \Hqml[\vec X, \vec Z], \label{eq:unpack} \\
&\tilde v(\vec X) \mapsto \upk{v}(\vec X, \vec Z) \defeq \sum_{\substack{\vec b \in \bin^{\ell} \\ \vec k \in \bin^{\nu}}} \tilde v(\vec b)[\vec k] \cdot \eq(\vec b, \vec X) \, \eq(\vec k, \vec Z) , \nonumber
\end{align}
where $\tilde v(\vec b)[\vec k] \in \Zq$ is the coefficient of $Y^{\toint(\vec k)}$ in $\tilde v(\vec b) \in \Rq$.
$\unpack$ essentially extracts all the coefficients in the variable $Y$ of the evaluations of $\tilde v$ in the hypercube, and encodes these coefficients under the basis
$\{\eq(\vec k, \vec Z)\}_{\vec k \in \bin^{\nu}}$
instead of $\{Y^{k}\}_{k \in [N]}$.
We informally call polynomials in the image of $\unpack$ {\em unpacked polynomials}, and we use the hat consistently: when $\tilde v$ is the MLE of a vector $\vvv$ over $\Rq$, $\upk{v} \defeq \unpack(\tilde v)$ is its {\em unpacked MLE} (as for MLEs, the bold is dropped under the hat).

The function $\pack: \Hqml[\vec X, \vec Z] \to (\Rqp)^{(\leq 1)}[\vec X]$ goes in the other direction, mapping $\upk{v}(\vec X, \vec Z)$ to $\tilde{v}'(\vec X) \defeq \sum_{\vec k \in \bin^{\nu}} \upk{v}(\vec X, \vec k) \cdot Y^{\toint(\vec k)}$.
Since an input of $\pack$ may not have coefficients in $\ZZ_q$, its packing lies in general in $\Rqp \supset \Rq$.
Notice that an element of $\Rqp$ is in $\Rq$ if and only if its $Y$-coefficients are in $\ZZ_q$, and thus $\pack(\upk{v}) \in \Rqml[\vec X]$ if and only if $\upk{v}$ has coefficients in $\ZZ_q$, i.e., it is an unpacked polynomial. On these inputs, $\pack$ is the inverse of $\unpack$, i.e., $\pack(\unpack(\tilde v)) = \tilde v$ for any $\tilde v \in \Rqml[\vec X]$.

\subsubsection{Virtual Hashed Oracles}\label{sec:virtual-hashed-oracle}
We lift $\hh_{\alpha}$ to the multilinear polynomials over $\Hq$, hashing along the coefficient variables $\vec Z$ (the key $\alpha$ is left implicit in the notation $\hsh{\upk{v}}$):
\begin{align}
\hhmle_{\alpha} : {} & \Hqml[\vec X,\vec Z] \to \Hqml[\vec X],  \label{eq:hash-ml} \\
& \upk{v}(\vec X, \vec Z) \mapsto \hsh{\upk{v}}(\vec X) \defeq \sum_{\vec k \in \bin^{\nu}} \upk{v}(\vec X, \vec k) \, \alpha^{\toint(\vec k)} . \nonumber
\end{align}
It maps the unpacked MLE of a vector to the MLE of its hash: when $\upk{v} = \unpack(\tilde v)$ for a vector $\vvv$ over $\Rq$, the values of $\upk{v}(\vec b, \cdot)$ on $\bin^{\nu}$ are the coefficients of $\vvv[\vec b]$, so $\hsh{\upk{v}}$ is the MLE of the hashed vector $\hh_\alpha(\vvv)$.
An evaluation of $\hsh{\upk{v}}$ costs a single evaluation of $\upk{v}$, as we show next:

\begin{lemma}[Virtual hashed oracles]\label{lemma:virtual-hashed-oracle}
Let $\alpha \in \Esetd^{*}$. Define $\vec\alpha =(\alpha_0,\ldots,\alpha_{\nu-1}) \in \Hq^{\nu}$ with $\alpha_j \defeq \alpha^{2^j} (1 + \alpha^{2^j})^{-1}$ and $c_\alpha \defeq \prod_{j \in [\nu]} \big( 1 + \alpha^{2^j} \big) = \sum_{k=0}^{N-1} \alpha^{k}$.
Let $\upk{v} \in \Hqml[\vec X, \vec Z]$, $\tilde v' = \pack(\upk{v})$ and $\hsh{\upk{v}} = \hhmle_{\alpha}(\upk{v})$. Then, for every $\vec x \in \Hq^{\ell}$:
\begin{enumerate}[label=(\roman*)]
\item $\hsh{\upk{v}}(\vec x) = \hh_{\alpha}\big( \tilde v'(\vec x) \big)$; in particular, $\hsh{\upk{v}}$ is the MLE of the vector $\big( \hh_{\alpha}(\tilde v'(\vec b)) \big)_{\vec b \in \bin^{\ell}}$ of the hashes of the values of $\tilde v'$ on the hypercube.
\item $\hsh{\upk{v}}(\vec x) = c_\alpha \cdot \upk{v}(\vec x, \vec\alpha)$. Hence $\ora{\hsh{\upk{v}}}$ is a virtual oracle given by the single oracle $\ora{\upk{v}}$, with the query map $\tau(\vec x) \defeq (\vec x, \vec\alpha)$ and $ev_{\hhmle_{\alpha}}(y, \vec x) \defeq c_\alpha \cdot y$.
\end{enumerate}
\end{lemma}
The proof is in App.~\ref{app:proof-virtual-hashed}: (i) is the definition of $\pack$ read coefficient-wise, and (ii) holds because the multilinear polynomial with values $\alpha^{\toint(\vec k)}$ on $\bin^{\nu}$ is $\prod_j (1 + Z_j(\alpha^{2^j} - 1)) = c_\alpha \, \eq(\vec Z, \vec\alpha)$; the point $\vec\alpha$ and the scalar $c_\alpha$ are computed once, after sampling $\alpha$.

\subsection{Proving vCKKS Constraints over $\Hq$}\label{sec:hq-piops}
To prove the relation $\relckt$ over the ring $\Hq$, we first restate it over unpacked oracles, as follows.

\begin{definition}[Unpacked vCKKS]\label{def:packed-vckks}
The {\em unpacked vCKKS relation} is the indexed oracle relation over $\Hq$, where:
\begin{align}
& \relhash_{\mathsf{vCKKS}} \defeq \Big\{ \Big( \ind^{\Hq}, \big( \ora{\upkmpt}, \ora{\upkcin}, \ora{\upkcout}, \ora{\upk{V}_{\rs}}, \ora{\upk{w}} \big) \Big) \, : \nonumber \\
& \qquad \phantom{\wedge\ } \cscirc^{\Rqp}(\ind; \vmpt', \vcin', \vcout', \vV'_{\rs}, \vw') = \0 \nonumber \\
& \qquad \wedge\ (\wrad, \ora{\upk{w}_{\ks}}) \in \relrange^{\Hq} \nonumber \\
& \qquad \wedge\ (\urs{l}, \ora{\upk{w}_{\rs,l}}) \in \relrange^{\Hq} \ \ \forall l \in [L-1] \Big\} , \label{eq:unpacked-vckks}
\end{align}
\begin{itemize} \item the {\em index} $\ind^{\Hq}$ is an index $\ind$ of $\relckt$ with the MLEs of the wiring predicates and constant vectors over $\ZZ_q \subset \Hq$ instead of $\Rq$, except for the key-switching vector $\vevk$, which is given by an oracle to its unpacked MLE;
\item the {\em statement} $\stm = (\ora{\upkmpt}, \ora{\upkcin}, \ora{\upkcout}, \ora{\upk{V}_{\rs}}, \ora{\upk{w}})$ has oracles to polynomials $\upk{v} \in \Hqml[\vec X, \vec Z]$, and $\vvv'$ denotes the vector over $\Rqp$ whose MLE is $\pack(\upk{v})$;
\item $\ora{\upk{w}_{\ks}}$ (resp. $\ora{\upk{w}_{\rs,l}}$) is the partial evaluation of $\ora{\upk{w}}$ on the key switching digits (resp. level-$l$ remainders);
\item $\relrange^{\Hq} \defeq \{ ( u, \ora{\upk{v}} ) : \upk{v}(\vec b) + 2^{u-1} \in [2^{u}] \ \forall \vec b \in \bin^{n} \}$ is an indexed oracle relation over $\Hq$, where $\upk{v} \in \Hqml[X_1,\ldots,X_n]$ and $[2^u] \subset \ZZ_q \subset \Hq$.
\end{itemize}
\end{definition}

$\relrange^{\Hq}$ is $\relrange$ on unpacked oracles: hypercube evaluations of $\unpack(\tilde v)$ are the $Y$-coefficients of the entries of $\vvv$, so $(u, \ora{\tilde v}) \in \relrange \iff (u, \ora{\unpack(\tilde v)}) \in \relrange^{\Hq}$.

\begin{remark}\label{remark:unpacked-inputs}
	The relation $\relhash_{\mathsf{vCKKS}}$ does not ask the polynomials $\upk{v} \in \stm$ to lie in the image of $\unpack$, i.e., $\Zqml[\vec X, \vec Z]$, hence $\pack(\upk{v})$ may lie in $\Rqp$ rather than $\Rq$.
	In Lemma~\ref{lemma:packed-vckks} (App.~\ref{app:proof-packed-vckks}), we show that when the input polynomials $\upkmpt$ and $\upkcin$ have coefficients in $\ZZ_q$ rather than $\Hq$, then $\relhash_{\mathsf{vCKKS}}$ ensures all the other oracles are in the image of $\unpack$. Namely, under this condition, $(\ind^{\Hq}, \stm) \in \relhash_{\mathsf{vCKKS}}$ if and only if the packed vectors are in $\relckt$. 
	This allows proving $\relhash_{\mathsf{vCKKS}}$ rather than $\relckt$ and fits the trust model of Verifiable CryptoNets (see Remark~\ref{remark:checking-Zq}).
\end{remark}

\subsubsection{The PIOP for unpacked vCKKS}
We prove $\relhash_{\mathsf{vCKKS}}$ in two parts: its range conditions directly on the unpacked oracles and the evaluation of $\cscirc$ on hashed vectors.

\begin{definition}[Hashed circuit relation]\label{def:hashed-circuit}
The {\em hashed circuit relation} is the indexed oracle relation $\hrelhash$ over $\Hq$ that contains triples $\big( (\alpha, \hh_\alpha(\ind)), \stm \big)$, such that:
\begin{itemize}[leftmargin=10pt] \item the {\em index} consists of a hash key $\alpha \in \Esetd^{*}$ and $\hh_\alpha(\ind)$, which is an index $\ind$ of $\relckt$ with the key-switching vector $\vevk$ replaced by $\hh_\alpha(\vevk)$. By Lemma~\ref{lemma:virtual-hashed-oracle}, the MLE of $\hh_\alpha(\vevk)$ is a virtual oracle of $\unpack(\tvevk)$ in $\ind^{\Hq}$, and $\hh_\alpha$ is the identity on the rest of $\ind$, which is over $\ZZ_q$;
\item $\stm = (\ora{\tvmpt}, \ora{\tvcin}, \ora{\tvcout}, \ora{\tilde V_{\rs}}, \ora{\tilde w}, \ora{\tilde q})$ consists of oracles to the MLEs of vectors over $\Hq$, laid out as those of $\relckt$ and, for $\vq$, as the output of $\cscirc$;
\item let $\cscirc^{\Hq}(\hh_\alpha(\ind); \cdot)$ be $\cscirc(\ind; \cdot)$ evaluated over $\Hq$, then
\end{itemize}
\begin{align}
\cscirc^{\Hq}(\hh_\alpha(\ind); \vmpt, \vcin, \vcout, \vV_{\rs}, \vw) = (\alpha^N + 1) \cdot \vq. \label{eq:hashed-circuit}
\end{align}
\end{definition}

Let $\hpiopckks$ be a PIOP over $\Hq$ for $\hrelhash$ and $\pioprange^{\Hq}$ a PIOP for $\relrange^{\Hq}$.
Our PIOP $\piophash$ for $\relhash_{\mathsf{vCKKS}}$ follows the Hash\&Prove Lemma~\ref{lemma:hash-prove}. $\iopP$ packs the statement's polynomials into the vectors $\vmpt, \vcin, \vcout, \vV_{\rs}, \vw$ over $\Rq$, computes the quotient $\vq$ with $\cscirc^{\ZZ_q[Y]}(\ind; \vmpt, \vcin, \vcout, \vV_{\rs}, \vw) = \vq \cdot (Y^N + 1)$ and sends $\ora{\upk{q}} = \ora{\unpack(\tilde q)}$. $\iopV$ samples $\alpha \sample \Esetd^{*}$. Then the parties run: (a) $\hpiopckks$ with index $(\alpha, \hh_\alpha(\ind))$ on the virtual hashed oracles $\ora{\hsh{\upk{v}}} = \ora{\hhmle_\alpha(\upk{v})}$, for each $\ora{\upk{v}}$ in the statement and for $\ora{\upk{q}}$ (using Lemma~\ref{lemma:virtual-hashed-oracle} to handle the queries), and (b) $\pioprange^{\Hq}$ on the range conditions of~\eqref{eq:unpacked-vckks}. $\iopV$ accepts if all the sub-protocols accept.

The construction $\piophash$ and its security extend to $\upkmpt$ and $\upkcin$ in the image of $\unpack$ (Remark~\ref{remark:unpacked-inputs}).
However, below we state them for the more restrictive case when $\upkmpt$ is an unpacked MLE of a vector of plaintexts $\vmpt \in \ZZ_q^{n_p}$, which is enough in our neural networks and gives the smallest quotient $\vq$.
Every component of $\cscirc$ then has degree at most $2$ in its $\Rq$-valued inputs ($\vcin$, $\vcout$, $\vV_{\rs}$, $\vw$ and $\vevk$): the degree in $Y$ doubles only at tensoring and at key switching, and does not accumulate across levels. Hence the honest quotient $\vq$ has degree at most $N-2$, while any $\upk{q}$ sent by a cheating prover packs to a quotient of degree at most $N-1$, so that $\Delta \leq 2N-1$ in Lemma~\ref{lemma:hash-prove}.
With plaintexts in $\Rq$ the degree of $\cscirc$ would be at most $6$ (each of the three linear operations of a level adds one).

\begin{theorem}\label{thm:piop-hash}
Let $\hpiopckks$ be a PIOP for $\hrelhash$ with perfect completeness and $\hat\delta$-RBR-soundness, and let $\pioprange^{\Hq}$ be a PIOP for $\relrange^{\Hq}$ with perfect completeness and $\delta_{\mathsf{range}}$-RBR-soundness.
Then $\piophash$ is a PIOP for $\relhash_{\mathsf{vCKKS}}$, for statements whose oracles $\ora{\upkmpt}$ and $\ora{\upkcin}$ are unpacked MLEs of vectors over $\ZZ_q$ and $\Rq$ respectively, with perfect completeness and $\delta_{\mathsf{vCKKS}}$-RBR-knowledge for
\[
\delta_{\mathsf{vCKKS}} = \max\Big\{ \frac{2N}{|\Esetd^{*}|},\ \hat\delta,\ \delta_{\mathsf{range}} \Big\} .
\]
\end{theorem}
The proof is in App.~\ref{app:proof-piop-hash}.
\begin{remark}\label{remark:checking-Zq}
$\piophash$ does not check the condition of Theorem~\ref{thm:piop-hash} on $\ora{\upkmpt}$ and $\ora{\upkcin}$, which is left to the application. In our trust model, there are three cases. If the vectors are public (e.g., the input ciphertexts),  the verifier checks it directly. If they are trusted (e.g., the plaintexts of a model certified by an auditor), it holds by assumption.
Otherwise, the plaintexts are committed as their MLE $\tvmpt$ in the variables $\vec X$ alone, so that $\upkmpt = \tvmpt \cdot \eq(\vec Z, \0)$ and $\hsh{\upkmpt} = \tvmpt$, and the verifier tests that $\tvmpt$ has coefficients in $\ZZ_q$ by checking that its values at $\kappa$ random points of $\Esetz^{n}$ are in $\ZZ_q$; for $n$ variables, the error is at most $(n/p_{\min})^{\kappa}$.
\end{remark}

\subsubsection{On the Building Blocks of $\piophash$}\label{sec:hq-subrelations}\label{sec:proving-cs}
We conclude by describing how we realize the two PIOPs that $\piophash$ uses.
$\pioprange^{\Hq}$ is an optimized version of the range PIOP of~\cite{AC:CCCFGS26}, run over $\Hq$, on the oracle shifted by the constant $2^{u-1}$ and using a variant of logUp \cite{EPRINT:Habock22b,EPRINT:PapHab23} for its finite field subprotocol $\hat\Pi^{\mathbb{F}}_{range}$ \cite[App. D.4]{AC:CCCFGS26}.
We build $\hpiopckks$ by composing one PIOP per relation that $\cscirc$ combines (one per wired relation and one for the output selection), following the framework of the \vfhelib (Section~\ref{sec:evaluation}).
The PIOPs for the wired relations of pre-multiplication, key switching and rescaling gates are obtained by redesigning those of~\cite{AC:CCCFGS26} as independent modules.
For the wired relations of the $\lingate$ gates, we use the matrix-vector sumcheck of~\cite{C:Thaler13}. We refer to Section~\ref{sec:cryptonets-wiring} for a discussion on how we obtain an efficient verifier for our CryptoNets use case.
\ifExtended Full details on these PIOPs are given in \else For space limits, full details on these PIOPs are given in \fi\extref{app:equations}{App.~B.3.2}.

\section{Verifiable CryptoNets}\label{sec:cryptonets}

This section presents the leveled pf-CKKS circuits of our networks.
Our circuits are optimised for the cost metrics of {\em verifiable} FHE rather than FHE 
alone,
and we have the following considerations. 
A key switching or a rescaling requires a committed vector, a range proof and a sumcheck, and
each of these is more expensive than proving a tensor product. 
A wiring without a closed form equation costs the 
commitment 
to and the evaluation of a sparse polynomial -- the most expensive component of vFHE 
protocols.
By using rational rescalings, and carefully placing the linear layers between tensoring and
key switching, we reduce the cost of the former (Sections~\ref{sec:cryptonets-rescaling} 
and~\ref{sec:cryptonets-inference}). The regular structure of the convolutions reduces the
cost of the latter (Section~\ref{sec:cryptonets-wiring}).

\subsection{Parameters via Rational Rescaling}\label{sec:cryptonets-rescaling}
In the nested version of proof-friendly CKKS, as in~\cite{AC:CCCFGS26}, each level has its own prime and a rescaling 
divides by it, so the primes have the same bit size as the scaling factor $\Delta$.
The primes of the proof-friendly instantiation are large; $45$ bits in~\cite{AC:CCCFGS26} and 
at least $p_{\min} \approx 2^{40}$ here. This is needed since soundness needs large enough exceptional sets. 
This forces $\Delta \ge p_{\min}$ which, in turn, forces a network with two multiplicative levels to have a
total modulus of at least $120$ bits. The maximum modulus for a ring degree 
of 
$N=2^{12}$ is though $109$ bits~\cite{lattice-estimator}, hence one must either lose security 
or move to $N = 2^{13}$ and consequently double every cost.
Rational rescaling (Section~\ref{sec:pfckks-recap}) removes the constraint: for a target precision $\Delta_l$ at each level $l$, we choose the sets $S_l$ of primes such that 
$    q_l \cdot \Delta_{l+1} = q_{l+1} \cdot \Delta_l^{2}.$
This way, all the primes can have size at least $p_{\min}$ (required for soundness), 
while $\Delta_l$ and the computational precision may be smaller than $p_{\min}$, helping keep the overall 
parameters small (thus improving efficiency). In particular, the depth is no longer bounded by 
the number of primes that fit in the modulus.

\subsection{The Network and its Circuit}\label{sec:cryptonets-inference}
\begin{figure}[ht]
    \centering
    \vspace{-6pt}
    \begin{tikzpicture}[
        rect_node/.style={
            rectangle,
            rounded corners,
            minimum width=0.5cm,
            minimum height=0.7cm,
            align=center,
            draw=black,
            line width=1pt,
            font=\scriptsize\sffamily
        },
        arrow_style/.style={->,line width=1pt,thick}
    ]
    \foreach \i/\c/\t/\b in {
        1/orange!15/Conv./$\mathbf{C}^5_{5, 2}$, 
        2/gray!20/Square/, 
        3/blue!15/Dense/$\mathbf{W}_1$, 
        4/gray!20/Square/, 
        5/blue!15/Dense/$\mathbf{W}_2$} 
    {
        \node (N\i) at (\i*1.5, 0) [rect_node, fill=\c] {\t \\ \b};
    }
    \foreach \i/\j/\k in {1/2/845, 2/3/845, 3/4/100, 4/5/100} {
        \draw [arrow_style] (N\i.east) -- (N\j.west)
            node[below, midway] {\scriptsize$\k$};
    }
    \draw [arrow_style] (0.2, 0) -- (N1.west) 
        node[above, midway] {$\mathbf{x}_{\text{in}}$} 
        node[below, midway] {\scriptsize$784$};
    \draw [arrow_style] (N5.east) -- (8.6, 0) 
        node[above, midway] {$\mathbf{x}_{\text{out}}$} 
        node[below, midway] {\scriptsize$10$};
    \end{tikzpicture}
    \vspace{-15pt}
    \caption{Example CryptoNets architecture for MNIST with $k=5, f=5, s=2, p=1$, indicating the number of entries at each layer.}
    \label{fig:cryptonets-architecture}
\end{figure}
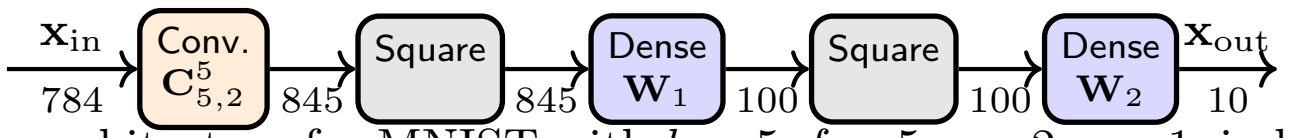

We use a network architecture derived from CryptoNets~\cite{cryptonets}, with only FHE-friendly layers: a {\em convolutional} layer applies $k$ kernels $\mK_1, \dots, \mK_k \in \ZZ^{f \times f}$ to an $n \times n$ image with stride $s$, padding $p$ (by default $0$), producing $k$ maps of $m \times m$ pixels, $m = \lfloor (n-f+2p)/s \rfloor + 1$; on the flattened image it is the sparse matrix $\mC^k_{f,s} = (\mathbf{T}_{\mK_1}; \ldots; \mathbf{T}_{\mK_k}) \in \ZZ^{k m^{2} \times n^{2}}$ whose blocks are the Toeplitz-like matrices of the kernels; the {\em activation} is the component-wise squaring $\mathbf{x} \mapsto \texttt{sq}(\mathbf{x})$; and a {\em dense} layer is $\mathbf{x} \mapsto \mathbf{W} \mathbf{x} \left(+ \mathbf{b}\right)$.
For example, on an encrypted input $\mathbf{x}_{\text{in}}$, a MNIST network computes $\mathbf{x}_{\text{out}} = \mathbf{W}_2 \cdot \texttt{sq}( \mathbf{W}_1 \cdot \texttt{sq}( \mC^5_{5, 2} \cdot \mathbf{x}_{\text{in}} ))$ (Fig.~\ref{fig:cryptonets-architecture}): the linear layers are ciphertext-plaintext operations and the activations ciphertext squarings.
The input is packed {\em feature-wise}: one ciphertext per pixel (or per channel-pixel for colour images), whose $N/2$ slots hold a batch of up to $N/2$ images, so that every layer acts on a vector of ciphertexts exactly as it acts on one image.
The circuit has one level per activation: at level $0$ the convolution ($\linct$), the squarings 
($\premult$) and the first dense layer are placed {\em before} key switching 
($\linthree$), followed 
by the key switchings, an identity $\links$ and the rescalings. At level $1$, the second 
squaring and dense layer ($\linthree$) are applied, the $10$ outputs are returned as 
tensored ciphertexts, without key switching or rescaling.
Two network layers thus fit in one FHE level, and the key switchings and rescalings are 
applied to the $100$ outputs of the dense layer, rather than on the $845$ squares: $100$ 
instead of $945$.
The network is trained to keep the intermediate values small, preserving the accuracy of the
underlying plaintext values. 
The network for CIFAR-10 has the same structure with more and larger kernels and is the most 
demanding benchmark: both run at $N = 2^{12}$ with $128$-bit security and committed 
weights, on a batch of $2048$ images in the slots, with $945$ ciphertext multiplications and 
$100$ key switchings for MNIST and $14\,155$ multiplications and $128$ key switchings for 
CIFAR-10 (Section~\ref{sec:evaluation}).

\subsection{Efficient Verification of CryptoNets Circuits}\label{sec:cryptonets-wiring}
We show that the CryptoNets circuits of the previous section do not require to commit to wiring predicates.
A committed predicate requires sparse polynomial commitments and a dedicated evaluation protocol (e.g., SparsePack~\cite{AC:CCCFGS26}), which is among the most expensive building blocks. In contrast, and thanks to the circuit's regular structure, we use predicates with closed form equations that cost the verifier a few ring operations and no commitment.

The squarings of the activation layers read the wire at their own position, i.e., $x_i \mapsto x_i^2$.
Similarly, rescalings and output selection read the gates of a level in order, so their predicates are restricted identities; key switching has no predicate. All these predicates hence admit a closed-form expression that can be evaluated by the verifier in time polylogarithmic in the size of the circuit (\extref{app:equations}{App.~B.3.2}).

The remaining wiring predicates are those of the linear layers.
For dense layers, we commit to their weights row by row into a single $\vmpt$  that stores all of them, so the MLE of each matrix is a partial evaluation of $\tvmpt$.
For convolutional layers, it would be too expensive to follow the same idea and commit to the convolution matrix $\mC$.
In the MNIST networks of Table~\ref{tab:nns} ($5$ kernels of $5 \times 5$, stride $2$), $\mC$ has $845$ rows for only $125$ kernel weights, and its MLE has $21$ variables against $9$ for that of the kernels; in the CIFAR-10 networks ($83$ kernels of $8 \times 8$ over $3$ channels, \extref{app:conv-more}{App.~B.4.1}), the two MLEs have $27$ and $15$ variables.
We instead commit only to the kernels, and show that $\tilde C$ can be expressed as a virtual oracle of the kernels' MLE.

\headingb{Convolutional layers.}
Let $s = 2^{\sigma}$, the image be stored in a $2^{\theta} \times 2^{\theta}$ layout, and $\eta \defeq \ceil{\log_2 f} \ge \sigma$.
The kernels are encoded, with zero padding to $2^{\eta} \times 2^{\eta}$ and to a power of two in $t$, into a vector $\mK$ with $\mK[t, u, v] = (\mK_t)_{u,v}$, whose MLE $\tilde K(\vec T, \vec U, \vec V)$ is a partial evaluation of $\tvmpt$.
We index $\mC$, like the gates and the input ciphertexts of the layer, by $(t, i, j) \in [2^{\ceil{\log_2 k}}] \times [2^{\theta - \sigma}]^{2}$ and $(p, q) \in [2^{\theta}]^{2}$, with $\mC[(t, i, j), (p, q)] \defeq \mK[t, p - s \cdot i, q - s \cdot j]$ if $i, j < m$ and $p - s \cdot i, q - s \cdot j \in [2^{\eta}]$, and $0$ otherwise.
The idea, in one coordinate, is that the $i$-th output $i$ reads the pixels $p = s \cdot i + u$, $u \in [f]$: since $s \cdot i$ has zero low bits, the low bits of the offset $u$ are those of $p$, and only its high bits $d$ are added to the output position, $p_{hi} = i + d$.
Accordingly, we write $\vec T, \vec I, \vec J$ for the variables of $t, i, j$ and $\vec P = (\vec P_{lo}, \vec P_{hi})$ for the $\sigma$ low and $\theta - \sigma$ high bits of $p = p_{lo} + s \cdot p_{hi}$ (likewise for $\vec Q$). Then, for $d \in [2^{\eta - \sigma}]$, we let the {\em shift predicate} $\widetilde{\mathsf{add}}_{d}(\vec I, \vec P_{hi})$ be the MLE of the predicate $[p_{hi} \testeq i + d] \cdot [i < m]$.

\begin{lemma}[Convolution]\label{lemma:conv-mle}
(i) The MLE of $\mC$ is
\begin{multline}\label{eq:conv-mle}
	\tilde{C}(\vec T, \vec I, \vec J; \vec P, \vec Q) = \\
	\sum_{d, d' \in [2^{\eta - \sigma}]} \tilde K\big( \vec T, (\vec P_{lo}, \tobin(d)), (\vec Q_{lo}, \tobin(d')) \big) \\
	\cdot \widetilde{\mathsf{add}}_{d}(\vec I, \vec P_{hi}) \cdot \widetilde{\mathsf{add}}_{d'}(\vec J, \vec Q_{hi}) ,
\end{multline}
whose terms with $s \cdot d \ge f$ or $s \cdot d' \ge f$ are zero.
(ii) Hence $\ora{\tilde C}$ is a virtual oracle of $\ora{\tilde K}$: its query map sends $\vec\rho = (\vec\rho_T, \vec\rho_I, \vec\rho_J, \vec\rho_P, \vec\rho_Q)$ to the $\ceil{f/s}^{2}$ points $(\vec\rho_T, (\vec\rho_{P,lo}, \tobin(d)), (\vec\rho_{Q,lo}, \tobin(d')))$ with $s \cdot d, s \cdot d' < f$, and its evaluation function costs $\bigO{\ceil{f/s} \, \theta^{2} + \ceil{f/s}^{2}}$ ring operations.
\end{lemma}
This lemma (proof in App.~\ref{app:conv}) allows running the matrix-vector sumcheck of the convolutional layer with the virtual oracle $\ora{\tilde{C}}$, and its verifier queries $\tilde{K}$ (i.e., $\ora{\tvmpt}$) at $\ceil{f/s}^{2}$ points ($9$ for MNIST, $16$ for CIFAR-10).

\section{Implementation and Evaluation}\label{sec:evaluation}

We implement our framework over the \vfhelib~\cite{The_vFHE_Library}, and benchmark on an AWS \texttt{r8i.metal-96xl} instance (2x Intel 6975P-C, 
$3$\,TB of RAM). We consider encrypted inference on the datasets 
MNIST~\cite{mnist}, CIFAR-10~\cite{cifar10}, and Breast Cancer Wisconsin ~\cite{breastcancer}. The first two are our main results. For those, we start 
from CryptoNets-style neural networks~\cite{cryptonets}, which we optimize for 
accuracy with quantization-aware training~\cite{qat}. Wisconsin is a much smaller dataset, which we use only for comparison with previous works, namely 
BPP~\cite{AC:CCCFGS26} and PRISM~\cite{prism}, and we follow the models 
defined by BPP. Table~\ref{tab:nns} details them.

\begin{table}[ht]
\centering
\caption{The networks. $\mathsf{C}^{k}_{f,s}$: convolution with $k$ kernels of $f 
\times f$ pixels and stride $s$; $\mathsf{D}_n$: dense layer with $n$ outputs; 
$\texttt{sq}$: squaring. Bits: precision of the integer weights; Weights: number of 
nonzero weights.}
\label{tab:nns}
\begin{tabular*}{\columnwidth}{@{\extracolsep{\fill}}llcr@{}}
\toprule
Model & Architecture & Bits & Weights \\
\midrule
\multicolumn{4}{@{}l}{\emph{MNIST}, $1 \times 28 \times 28$} \\
MNIST-16  & $\mathsf{C}^{5}_{5,2}{\to}\texttt{sq}{\to}\mathsf{D}_{16}{\to}\texttt{sq}{\to}\mathsf{D}_{10}$  & $2$ & $8\,630$ \\
MNIST-32  & $\mathsf{C}^{5}_{5,2}{\to}\texttt{sq}{\to}\mathsf{D}_{32}{\to}\texttt{sq}{\to}\mathsf{D}_{10}$  & $4$ & $23\,522$ \\
MNIST-100 & $\mathsf{C}^{5}_{5,2}{\to}\texttt{sq}{\to}\mathsf{D}_{100}{\to}\texttt{sq}{\to}\mathsf{D}_{10}$ & $4$ & $70\,727$ \\
\midrule
\multicolumn{4}{@{}l}{\emph{CIFAR-10}, $3 \times 32 \times 32$} \\
CIFAR-128 & $\mathsf{C}^{83}_{8,2}{\to}\texttt{sq}{\to}\mathsf{D}_{128}{\to}\texttt{sq}{\to}\mathsf{D}_{10}$ & $4$ & $1\,277\,378$ \\
CIFAR-256 & $\mathsf{C}^{83}_{8,2}{\to}\texttt{sq}{\to}\mathsf{D}_{256}{\to}\texttt{sq}{\to}\mathsf{D}_{10}$ & $4$ & $2\,498\,264$ \\
CIFAR-512 & $\mathsf{C}^{83}_{8,2}{\to}\texttt{sq}{\to}\mathsf{D}_{512}{\to}\texttt{sq}{\to}\mathsf{D}_{10}$ & $8/2/4$ & $1\,468\,747$ \\
\midrule
\multicolumn{4}{@{}l}{\emph{Breast cancer}, $30$ features} \\
BPP $(32,16)$  & $\mathsf{D}_{32}{\to}\texttt{sq}{\to}\mathsf{D}_{16}{\to}\texttt{sq}{\to}\mathsf{D}_{2}$  & $4$ & $1\,298$ \\
BPP $(64,16)$  & $\mathsf{D}_{64}{\to}\texttt{sq}{\to}\mathsf{D}_{16}{\to}\texttt{sq}{\to}\mathsf{D}_{2}$  & $4$ & $2\,529$ \\
BPP $(128,64)$ & $\mathsf{D}_{128}{\to}\texttt{sq}{\to}\mathsf{D}_{64}{\to}\texttt{sq}{\to}\mathsf{D}_{2}$ & $4$ & $9\,473$ \\
\bottomrule
\end{tabular*}
\end{table}

\paragraph{vFHE parameters.} For our main results, we use $N = 2^{12}$, so that 
each proof covers a batch of $2048$ images.
We select all primes in $[2^{40}, 2^{50})$: the lower bound gives exceptional sets of 
size $p_{\min}^d \geq 2^{160}$ with splitting degree $d = 4$, and the upper one 
keeps the \vfhelib on its AVX-512 IFMA arithmetic. The selected parameters 
give at least 
$138$ bits of security according to the lattice estimator~\cite{lattice-estimator} 
(ternary secret, Gaussian errors with $\sigma = 3.2$), and the scaling factors are 
chosen per 
network so that the encrypted accuracy stays within $0.2$ points of the plaintext one.
Key switching uses RNS gadgets, without special primes or radix decompositions, 
which, although supported, are not necessary for this use case.
Our SNARK is the PIOP for unpacked vCKKS of Section~\ref{sec:hq-piops}, with committed kernels and weights, compiled with Basefold~\cite{C:ZeiCheFis24} over each prime field,
each instantiated at $132$ bits so that the whole proof has soundness error below $2^{-128}$, and made non-interactive with Fiat-Shamir.
For the comparison with BPP and PRISM (Section~\ref{sec:comparison}), we also use 
$N = 2^{13}$, batching up to $4096$ inputs; there, nested rescaling needs $N 
= 2^{13}$ for $128$-bit security on BPP's networks, and we use rational rescaling to 
enable security with $N = 2^{12}$. Table~\ref{tab:results} shows our main results.

\begin{table}[ht]
\centering
\caption{MNIST and CIFAR-10 results; batch of $2048$ images, all single threaded 
unless specified otherwise (medians of three runs). Accuracy is measured for 
encrypted inference on the $10\,000$ test images, FHE is evaluation time without 
proof, and memory is the prover's peak.}
\label{tab:results}
\setlength{\tabcolsep}{3.5pt}
\begin{tabular*}{\columnwidth}{@{\extracolsep{\fill}}lrrrrrrr@{}}
\toprule
Model & Acc. & FHE & \multicolumn{2}{c}{Prover (s)} & Verifier & Proof & Memory \\
\cmidrule(lr){4-5}
 & (\%) & (s) & 1 thr. & 4 thr. & (s) & (MiB) & (GiB) \\
\midrule
MNIST-16  & $97.48$ & $0.46$  & $4.3$   & $2.6$   & $0.25$ & $10.0$ & $2.4$  \\
MNIST-32  & $99.14$ & $0.76$  & $8.3$   & $4.6$   & $0.26$ & $11.4$ & $4.2$  \\
MNIST-100 & $99.32$ & $1.32$  & $37.7$  & $19.6$  & $0.28$ & $14.1$ & $15.1$ \\
\midrule
CIFAR-128 & $73.60$ & $19.31$ & $55.6$  & $27.1$  & $0.72$ & $16.5$ & $29.0$ \\
CIFAR-256 & $76.24$ & $22.39$ & $106.0$ & $51.5$  & $0.75$ & $18.1$ & $51.8$ \\
CIFAR-512 & $77.10$ & $22.73$ & $219.0$ & $105.6$ & $0.76$ & $19.9$ & $97.3$ \\
\bottomrule
\end{tabular*}
\end{table}

\subsection{Comparison}\label{sec:comparison}
No previous work presents verifiable end-to-end homomorphic evaluations of the 
inference we propose in the previous section. So we compare on the smaller 
models from BPP, with BPP itself and PRISM. Both 
works only implement their building blocks, requiring us to estimate 
their total performance. We run the PRISM and BPP building blocks on the same 
machine and estimate their costs following the metrics provided by the authors. 
We note that this is likely an underestimate, since compilation costs (\emph{e.g.}, 
Fiat-Shamir and Merkle commitments) are often omitted. 
In contrast, our implementation is an end-to-end SNARK and our timings are the 
wall-clock of the \emph{full} execution. Table~\ref{tab:comparison} shows the 
complete comparison.

\begin{table}[t]
\centering
\caption{Comparison with PRISM and BPP, one thread. Superscript $^{\mathrm{RR}}$ 
indicates 
use of rational rescaling; $^\dagger$ indicates estimates; and $>$ indicates lower 
bounds.}
\label{tab:comparison}
\setlength{\tabcolsep}{2pt}
\begin{tabular}{llcrrrr}
\toprule
Network & System & $\log N$ & Prover & Verifier & Proof & Memory \\
\midrule
\multirow{4}{*}{\shortstack[l]{BPP\\$(32,16)$}} & PRISM$^\dagger$       & $13$ & $2.20$\,min & $1.53$\,s & $89.6$\,MiB & ${>}\,27.6$\,GiB \\
                                              & BPP$^\dagger$         & $13$ & $1.68$\,min & ${>}\,6.00$\,s & $159$\,MiB & ${>}\,14.0$\,GiB \\
                                              & Ours                  & $13$ & $10.6$\,s & $157$\,ms & $13.5$\,MiB & $4.90$\,GiB \\
                                              & Ours$^{\mathrm{RR}}$  & $12$ & $5.36$\,s & $140$\,ms & $12.7$\,MiB & $2.71$\,GiB \\
\midrule
\multirow{4}{*}{\shortstack[l]{BPP\\$(64,16)$}} & PRISM$^\dagger$       & $13$ & $3.85$\,min & $2.72$\,s & $162$\,MiB & ${>}\,27.6$\,GiB \\
                                              & BPP$^\dagger$         & $13$ & $3.12$\,min & ${>}\,6.50$\,s & $159$\,MiB & ${>}\,27.9$\,GiB \\
                                              & Ours                  & $13$ & $10.7$\,s & $161$\,ms & $13.9$\,MiB & $4.93$\,GiB \\
                                              & Ours$^{\mathrm{RR}}$  & $12$ & $5.35$\,s & $143$\,ms & $13.2$\,MiB & $2.70$\,GiB \\
\midrule
\multirow{4}{*}{\shortstack[l]{BPP\\$(128,64)$}} & PRISM$^\dagger$       & $13$ & $9.86$\,min & $7.03$\,s & $446$\,MiB & ${>}\,27.6$\,GiB \\
                                              & BPP$^\dagger$         & $13$ & $8.39$\,min & ${>}\,6.86$\,s & $163$\,MiB & ${>}\,55.7$\,GiB \\
                                              & Ours                  & $13$ & $53.4$\,s & $204$\,ms & $18.7$\,MiB & $19.2$\,GiB \\
                                              & Ours$^{\mathrm{RR}}$  & $12$ & $25.4$\,s & $181$\,ms & $16.9$\,MiB & $10.5$\,GiB \\
\midrule
\multirow{3}{*}{MNIST-16}                     & PRISM$^\dagger$       & $13$ & $42.0$\,min & $30.0$\,s & $1.70$\,GiB & ${>}\,27.6$\,GiB \\
                                              & Ours                  & $13$ & $9.11$\,s & $391$\,ms & $10.9$\,MiB & $4.70$\,GiB \\
                                              & Ours                  & $12$ & $4.30$\,s & $253$\,ms & $10.0$\,MiB & $2.43$\,GiB \\
\midrule
\multirow{3}{*}{MNIST-32}                     & PRISM$^\dagger$       & $13$ & $47.4$\,min & $34.6$\,s & $2.10$\,GiB & ${>}\,27.6$\,GiB \\
                                              & Ours                  & $13$ & $18.0$\,s & $402$\,ms & $12.3$\,MiB & $8.25$\,GiB \\
                                              & Ours                  & $12$ & $8.29$\,s & $263$\,ms & $11.4$\,MiB & $4.24$\,GiB \\
\midrule
\multirow{3}{*}{MNIST-100}                    & PRISM$^\dagger$       & $13$ & $1.02$\,h & $46.4$\,s & $3.10$\,GiB & ${>}\,41.0$\,GiB \\
                                              & Ours                  & $13$ & $1.36$\,min & $429$\,ms & $15.1$\,MiB & $29.5$\,GiB \\
                                              & Ours                  & $12$ & $37.7$\,s & $285$\,ms & $14.1$\,MiB & $15.1$\,GiB \\
\midrule
\multirow{2}{*}{CIFAR-128}                    & PRISM$^\dagger$       & $13$ & $22.7$\,h & $18.2$\,min & $81.5$\,GiB & ${>}\,1.21$\,TiB \\
                                              & Ours                  & $12$ & $55.6$\,s & $720$\,ms & $16.5$\,MiB & $29.0$\,GiB \\
\bottomrule
\end{tabular}
\end{table}

\paragraph{PRISM.} We note that while PRISM is in principle 
succinct, practical constructions on top of it are not. The first reason for that is that 
succinct verification requires either the circuit to be committed (as in 
BPP~\cite{AC:CCCFGS26}) or to have a succinct description with closed equations (as 
in Section~\ref{sec:cryptonets-wiring}). PRISM provides neither, which requires the 
verifier to know and evaluate a cleartext copy of the circuit. This leads to 
asymptotically linear verification, but has only small impact in practice. A second 
reason, with greater practical impact, is how their special polynomial commitment 
works. It builds upon Brakedown~\cite{C:GLSTW23}, which has square-root-time 
verification, but instantiates its code with Reed-Solomon codes, as 
Ligero~\cite{CCS:AHIV17}. Over the primes of their CKKS instantiation, the length of a 
Reed-Solomon codeword is limited by the available roots of unity, so each committed 
RNS component of a ring element becomes one row of the committed matrix, which cannot be balanced. In 
practice, such an instantiation is very close to linear: each committed component adds 
about $3$\,KB to the proof, and the proof size grows very fast as we increase the 
circuit size, as Table~\ref{tab:comparison} shows.

\ifAnonymous\else
\paragraph{Legacy code compatibility.} PRISM points out that the proof-friendly CKKS from~\cite{C:CCCFGS25} is not ``standard CKKS''. We must point out that existing standardization efforts for FHE fix security parameters, such as the ring dimension and the size of the modulus, but not the factorization of the modulus, and thus do not exclude proof-friendly rings (i.e., proof-friendly CKKS is a specific parameter choice within potentially standard instances of the scheme). We do agree, however, that existing libraries, such as SEAL~\cite{seal}, are not immediately compatible with such parameter choices. Making it fully compatible, however, is trivial and inexpensive. With $d = 1$, i.e., the usual NTT-friendly primes, our proof system is unchanged: the proof ring $\Hq$ only requires a polynomial of degree $4$ irreducible modulo every prime, which amounts to sampling challenges from an extension field (the same trick PRISM uses), and our committed polynomials already have coefficients in $\ZZ_q$. We measured this configuration: proof sizes and memory are identical, prover and FHE times are within measurement noise of those in Tables~\ref{tab:results} and~\ref{tab:comparison}, and verification is at most $13\%$ slower. We provide this number for completeness, but we must stress that we do not see any advantage in providing this compatibility. vFHE requires tools such as execution-trace recording, which are not available in these libraries. PRISM, in fact, re-executes SEAL's entire HE computation in their own implementation to be able to prove it, which essentially eliminates the benefits of backwards compatibility. Conversely, adapting SEAL to work on proof-friendly rings is trivial, as it supports HEXL~\cite{EPRINT:BKSSG21}, the same library~\cite{C:CCCFGS25} uses to implement the arithmetic of proof-friendly rings.
 \fi

\subsection{Discussion} Verifiable CryptoNets proves the inference of a batch of $2048$ images in $4.3$ to $219$ seconds on one thread, i.e., $2$ to $107$ milliseconds per image.
The overhead of proving is low: on CIFAR-10, the prover takes $3$ to $10$ times as long as the homomorphic evaluation itself, and on MNIST, whose evaluation takes about one second, $9$ to $29$ times. 
Verification and proof size, in contrast, barely depend on the network: from MNIST-16 to MNIST-100, the number of weights grows eightfold, while the verifier time grows by $12\%$ and the proof by $41\%$, and no CIFAR-10 proof exceeds $0.8$\,s of verification or $20$\,MiB.
In the comparison of Table~\ref{tab:comparison}, on BPP's networks, our prover is $9$ to $18$ times faster than BPP's estimates and $11$ to $22$ times faster than PRISM, with proofs $7$ to $24$ times smaller than both; on our MNIST networks, our prover is $45$ to $277$ times faster than PRISM, our verifier $77$ to $108$ times faster, and our proofs $160$ to $210$ times smaller; on CIFAR-128, the gap grows to about three orders of magnitude per image.

\paragraph{Impact of each contribution.} Our flexible arithmetization allows us to key-switch and rescale $3$ to $5$ times less often than BPP on its networks, and to use $N = 2^{12}$ with nested rescaling on our MNIST and CIFAR-10 networks, where PRISM and BPP require $N = 2^{13}$; our rescaling needs about $3\times$ fewer range proofs than BPP's, which are most of their estimated prover time ($84$ to $354$\,s). The use of regular wiring removes the need for sparse polynomial commitments, which alone account for $159$\,MiB of BPP's proofs and $14$ to $127$\,s of proving time, about ten times our entire proof. Homomorphic hashing keeps proofs small: on CIFAR-128 with rational rescaling, proving over $\Rq$ would give a $6.5\times$ larger proof, take $6.9\times$ more memory and $2.8\times$ more time. Finally, our support for rational rescaling lets BPP's networks run at $N = 2^{12}$ instead of $2^{13}$, roughly halving the prover's time and memory per proof.

The applications we consider are relatively small and our machine 
would be capable of executing larger circuits, including some deeper neural networks. 
Handling inference for larger datasets such as ImageNet~\cite{imagenet}, however,
requires convolutional depth that typically goes beyond the limits of leveled FHE schemes and requires bootstrapping. 
Our modular constraint system makes this a 
natural next step: bootstrapping is built from the same leveled operations that we 
already prove, together with slot rotations, which can be added as a new gate type 
with its own protocol. Similarly, a zero-knowledge variant of our proofs, which 
would also hide the model, follows the standard techniques for sumcheck-based 
arguments. We leave both extensions to future work.

\subsubsection*{Acknowledgements}
This work is partially funded by the grants PID2022-142290OB-I00, JDC2024-055789-I, and CEX2024-001471-M, funded by MCIN/AEI/10.13039/501100011033/ FEDER, UE and ESF+, and it is part of the PICOCRYPT project that has received funding from the European Research Council (ERC) under the European Union's Horizon 2020 research and innovation programme (Grant agreement No. 101001283), and of the VERIFHE project funded by the European Union (GA: 101287502). Views and opinions expressed are however those of the author(s) only and do not necessarily reflect those of the European Union or the European Research Council. Neither the European Union nor the granting authority can be held responsible for them.

\bibliographystyle{splncs04}

\appendix

\section{Proofs and Additional Details}\label{app:proofs}

\subsection{Round-by-Round Soundness and Knowledge}\label{app:rbr}
We recall the notions of round-by-round (RBR) soundness~\cite{STOC:CCHLRR19} and RBR knowledge~\cite{TCC:ChiManSpo19} for PIOPs, as stated in~\cite{AC:CCCFGS26}.
Below, $\tr$ denotes a transcript of the messages exchanged so far, and $\tr | \pi | c$ its extension by a prover message $\pi$ and a challenge $c$.

\begin{definition}[RBR soundness~\cite{STOC:CCHLRR19}]\label{def:rbr-soundness}
A PIOP $\iopPi$ for an indexed oracle relation $\rel$ has RBR soundness with error $\delta$ if there is a state function $\state(\ind, \stm, \tr) \in \bin$ such that:
(i) if $(\ind, \stm) \notin \lang(\rel)$ then $\state(\ind, \stm, \emptyset) = 0$;
(ii) for every complete transcript $\tr$, if $\state(\ind, \stm, \tr) = 0$ then $\iopV$ rejects;
(iii) for every partial transcript $\tr$ with $\state(\ind, \stm, \tr) = 0$ and every prover message $\pi$, $\Pr_{c}[\state(\ind, \stm, \tr | \pi | c) = 1] \leq \delta$, over the next challenge $c$ of $\iopV$.
\end{definition}

\begin{definition}[RBR knowledge~\cite{TCC:ChiManSpo19}]\label{def:rbr-knowledge}
A PIOP $\iopPi$ for an indexed oracle relation $\rel$ has RBR knowledge with error $\delta$ if there are a polynomial-time extractor $\ext$ and a state function $\state(\ind, \stm, \tr) \in \bin$ such that:
(i) $\state(\ind, \stm, \emptyset) = 0$;
(ii) for every complete transcript $\tr$, if $\state(\ind, \stm, \tr) = 0$ then $\iopV$ rejects;
(iii) for every partial transcript $\tr$ with $\state(\ind, \stm, \tr) = 0$ and every prover message $\pi$, if $\Pr_{c}[\state(\ind, \stm, \tr | \pi | c) = 1] > \delta$ then $(\ind; \stm; \ext(\ind, \stm, \tr | \pi)) \in \rel$.
\end{definition}

\begin{lemma}[\cite{EC:CBBZ23,AC:CCCFGS26}]\label{lemma:RBRsound2RBRksound}
Let $\rel$ be an indexed oracle relation whose witness consists only of the polynomials behind the oracles of the statement.
A PIOP for $\rel$ with RBR soundness error $\delta$ has RBR knowledge with error $\delta$, with an extractor that runs in time $\bigO{|\wit|}$.
\end{lemma}

\subsection{Additional Details on Proof-Friendly CKKS}\label{app:relaxed}
\headingb{Key switching keys.}
For a secret key $\sk = (1, s)$ and a level $l$, $\ksgen(\sk, l)$ samples $a_h \sample \Rq$ and $e'_h$ from the error distribution for every $h \in [\ndig{l}]$, and outputs $\evk_l = (\evk_{l,0}, \evk_{l,1})$ with
\[
	\evk_{l,0}[h] \defeq \lvl{l} \, (-a_h s + e'_h + \gad{l}[h] \, s^2) , \qquad \evk_{l,1}[h] \defeq \lvl{l} \, a_h ,
\]
one encryption of $\gad{l}[h] \, s^2$ per entry of the gadget vector of the level, so that $\evk_{l,0}[h] + \evk_{l,1}[h] \, s = \lvl{l} \, (e'_h + \gad{l}[h] \, s^2)$.
The secret key, encryption and decryption are those of~\cite{C:CCCFGS25}, adapted to the sets $S_l$.

\headingb{Relaxed operations.}
As in~\cite{C:CCCFGS25}, we also consider {\em relaxed} versions of $\keyswitch$ and $\hescale$, in which the digits and the remainders are replaced by {\em some} small representatives of the right residue classes, supplied as a {\em witness}:
\begin{align}
	& \relx{\keyswitch}_l(\evk_l, \vd; \vw) \defeq \big( d_b + \langle \evk_{l,b}, \vw \rangle \big)_{b} \nonumber \\
	& \qquad \text{for } \vw \in \Rq^{\ndig{l}} \text{ with } \normty{\vw + 2^{\wrad-1} \onepoly} < 2^{\wrad} \nonumber \\
	& \qquad \text{and } \langle \gad{l}, \vw \rangle = \lvl{l} \, d_2 , \label{eq:ks-relaxed}
\end{align}
\begin{align}
	& \relx{\hescale}_l(\vc; \vr) \defeq \big( \rsc{l} (\Pmul{l} c_b - r_b) \big)_{b} \quad \text{for } \vr = (r_0, r_1) \in \Rq^2 \nonumber \\
	& \qquad \text{with } \normty{r_b + 2^{\urs{l}-1} \onepoly} < 2^{\urs{l}} \nonumber \\
	& \qquad \text{and } p_i \mid r_b - \Pmul{l} c_b \text{ for } i \in S_l {\setminus} S_{l+1} , \label{eq:rescale-relaxed}
\end{align}
where $\urs{l} = \lceil \log_2 (\qdrop{l}) \rceil$, $\onepoly \defeq \sum_{j \in [N]} Y^j$ is the all-ones polynomial, added to every entry of $\vw$ (i.e., the coefficients of $\vw$ and $r_b$ are in $[-2^{\wrad-1}, 2^{\wrad-1})$ and $[-2^{\urs{l}-1}, 2^{\urs{l}-1})$ modulo $q$), and we call such $\vw$ and $\vr$ {\em admissible} witnesses.
The exact operations are the case $\vw = \gdec{l}{d_2}$, $r_b = [\Pmul{l} c_b]^{\pm}_{\qdrop{l}}$, and the relaxation keeps the worst-case noise bounds of the exact operations.
For key switching, every admissible $\vw$ gives
\begin{equation}\label{eq:ks-correct}
	c_{\ks,0} + c_{\ks,1} s = d_0 + d_1 s + \lvl{l} \, d_2 s^2 + \lvl{l} \langle \ve'_l, \vw \rangle ,
\end{equation}
with $\ve'_l \defeq (e'_h)_h$, by the form of the keys and $\langle \gad{l}, \vw \rangle = \lvl{l} \, d_2$: the key-switched ciphertext decrypts as the tensored one modulo $q_l$, up to the error $\lvl{l} \langle \ve'_l, \vw \rangle$, whose worst-case bound depends on $\vw$ only through its range and therefore also holds for the exact digits $\gdec{l}{d_2}$.
For rescaling, any admissible $\vr$ changes each coefficient of the rescaled ciphertext by at most $1$~(\extref{app:proofs-sec3}{App.~B.1}).

\subsection{Details on the vCKKS Constraint System}
\subsubsection{Layout, Wiring Predicates and Wired Relations}\label{app:predicates}
The definitions behind the summary of Section~\ref{sec:wired}.

\headingb{Layout.}
The vectors $\vV$ and $\vw$ are padded with zeros to power-of-two lengths and indexed by $(\sfT,l,s)$, $l \in [2^{\delta}]$, $s \in [2^{\mu}]$: $\vV[(\sfT,l,s)] \in \Rq^{\beta_\sfT}$ is the output of the gate $(\sfT,l,s)$ if it exists and $\0$ otherwise, and $\vw[(\sfT,l,s)]$ its witness, i.e., the two remainders or the digit vector, zero-padded to $\ndig{\max}$ entries.
The {\em padding positions} $\padpos$ are the entries that the padding sets to $\0$, including the unused digit positions; tuples are stored component by component, and the inputs keep their indices.

\headingb{Wiring predicates and constant vectors.}
We represent the selectors of Definition~\ref{def:leveled-circuit} by the equivalent {\em wiring predicates} of GKR~\cite{STOC:GolKalRot08}, $\{0,1\}$-valued functions, identified with their MLEs, that say which wires feed which gates: $\wiring_{\premult}(z,x,y) \defeq 1$ iff the gate $z$ exists and reads the wires $x$ and $y$ as its first and second inputs; likewise $\wiring_{\rs}(z,x)$, $\wiring_{out}(j,x)$ for the $j$-th output and, for $\sfT \in \lintypes$, $\wiring_\sfT(z,j,k) \defeq 1$ iff the gate $z = (l,s)$ reads the plaintext wire $(\sfpt,k)$ as its $j$-th plaintext input ($M_{\sfT,l}[s,j]$, or $b_{\sfT,l}[s]$ in the last column); key switching has no predicate (rule (d)).
The {\em selected inputs} $\inof_\sfT(\vvv)$ of a type (the vector holding at the entry $(l,i)$ the input values of the gate $(\sfT,l,i)$, or the row $(M_{\sfT,l}[i,\cdot], b_{\sfT,l}[i])$ of its plaintexts, and $\0$ at the padding positions) are sums over the predicate with at most one nonzero term, as in the layer equations of GKR, and the predicates are the only part of the constraint system that depends on the topology of the circuit.
In particular, $\inof_{\ks}(\vvv)$ holds the triple of the $\linthree$ gate with the same index (rule (d)) at the entries of level $l < L-1$ and $\0$ at level $L-1$, whose $\linthree$ gates are not key-switched.
Likewise, the constants of Table~\ref{tab:gates} are laid out as {\em constant vectors} of $\Rq^{\Gsz}$ holding at the entries of level $l$ the constant of level $l$ ($\vzl$ for $\lvl{l}$; $\veks[h]$, $\vevk[b,h]$ for $\gad{l}[h]$, $\evk_{l,b}[h]$, $0$ for $h \ge \ndig{l}$; $\vers$, $\vrsc$, $\vPmul$ for $\zdrop{l}$, $\rsc{l}$, $\Pmul{l}$); they depend only on $L$, $(S_l)_l$, $\wrad$ and $\evk$, and their MLEs have closed forms, so they are never committed.

\headingb{Wired checks.}
The maps $F^{\wdec}_\sfT$ and $H^{\wdec}_\sfT$ are polynomial in the wiring predicate and the constant vectors of $\sfT$, in a vector $\vin$ indexed by $\coord(\pool_\sfT)$ (in a circuit, $\vV[\pool_\sfT]$), in a witness $\vw$ and, for the side checks, in an output $\vout$; for $\sfT \in \lintypes$ they also read a vector $\vvv_{\sfpt}$ of plaintexts, and their entries of level $l$ are the linear operation $\lingate_{\beta_\sfT,l}(M_{\sfT,l}, b_{\sfT,l}, \vx)$ of the block on the tuples $\vx = \vin[\pool_{\sfT,l}]$, a matrix-vector product (explicit forms in \extref{app:proofs-sec4}{App.~B.2}).
They have degree at most $2$ in $(\vin, \vout, \vw)$ ($2$ for $\premult$, $1$ otherwise; the selected plaintexts act as coefficients), and they vanish at the padding positions of $\sfT$ whenever $\vout$ and $\vw$ do.

\headingb{Wired relations.}
The {\em wired relations} $\relF{\sfT}$ and, for key switching and rescaling, $\relH{\sfT}$ are the indexed oracle relations with index $\ind_\sfT$, statement the oracles to the MLEs of the vectors that the maps read and output, witness these vectors, and condition $\vout = F^{\wdec}_\sfT(\ind_\sfT, \ldots)$, resp.\ $H^{\wdec}_\sfT(\ind_\sfT, \ldots) = \0$; we also write membership on the vectors, $(\ind_\sfT; (\vin, \vout, \vw)) \in \relF{\sfT}$.
The oracles to the constant vectors are public; those to the wiring predicates are committed by the indexer with a sparse polynomial commitment, unless they have a closed form (Sections~\ref{sec:proving-cs} and~\ref{sec:cryptonets-wiring}).

\subsubsection{The Relations of the Gate Types}\label{app:gate-table}
Table~\ref{tab:gates} lists, for every gate type, the inputs, constants, witness and checks of the relation $\rel_{\sfT,l}$ of Section~\ref{sec:relations-procedures}.
\begin{table*}[t]
	\centering
	\caption{Relations for each type of gate indexed by $(\sfT, l, i)$: what it reads at level $l$, constants of the level, witness, gate check $F_{\sfT,l}$, side check $H_{\sfT,l}$ and range check of \eqref{eq:gate-check}; $b \in \bin$. For $\lingate$ gates, $M_i$ and $b_i$ are plaintexts (a matrix's row and vector's entry) and $\vx$ the tuples of its level-$l$ pool, given component-wise. The last row is the output selection.}
	\label{tab:gates}
	\footnotesize
	\renewcommand{\arraystretch}{1.2}
	\setlength{\tabcolsep}{5pt}
	\begin{adjustbox}{max width=\textwidth}
	\begin{tabular}{@{}l l l l l l l@{}}
		\toprule
		Type $\sfT$ & Reads at level $l$ & Constants & Witness & Gate check $F_{\sfT,l}$ & Side check $H_{\sfT,l}$ & Range \\
		\midrule
		$\linct$ & $M_i, b_i$;\ $\vV_{\sfct}$ if $l = 0$, else $\vV_{\rs,l-1}$ & $\lvl{l}$ & -- & $\big( \langle M_i, \vx_0 \rangle + \lvl{l} \, b_i,\ \langle M_i, \vx_1 \rangle \big)$ & -- & -- \\
		$\premult$ & $\vc, \vc'$ in $\vV_{\linct,l}$ & -- & -- & $(c_0 c'_0,\ c_0 c'_1 + c_1 c'_0,\ c_1 c'_1)$ & -- & -- \\
		$\linthree$ & $M_i, b_i$;\ $\vV_{\premult,l}$ & $\lvl{l}$ & -- & $\big( \langle M_i, \vx_0 \rangle + \lvl{l} \, b_i,\ \langle M_i, \vx_1 \rangle,\ \langle M_i, \vx_2 \rangle \big)$ & -- & -- \\
		$\keyswitch$ & $\vd = \vV[(\linthree,l,i)]$ & $\gad{l}$, $\evk_l$ & $\vw \in \Rq^{\ndig{l}}$ & $\big( d_b + \langle \evk_{l,b}, \vw \rangle \big)_b$ & $d_2 - \langle \gad{l}, \vw \rangle$ & $(\wrad; w_h) \in \relrange$ \\
		$\links$ & $M_i, b_i$;\ $\vV_{\ks,l}$ & $\lvl{l}$ & -- & $\big( \langle M_i, \vx_0 \rangle + \lvl{l} \, b_i,\ \langle M_i, \vx_1 \rangle \big)$ & -- & -- \\
		$\hescale$ & $\vc$ in $\vV_{\linct,l}$ or $\vV_{\links,l}$ & $\zdrop{l}$, $\rsc{l}$, $\Pmul{l}$ & $r_0, r_1$ & $\big( \rsc{l} \, (\Pmul{l} c_b - r_b) \big)_b$ & $\big( \zdrop{l} \, (\Pmul{l} c_b - r_b) \big)_b$ & $(\urs{l}; r_b) \in \relrange$ \\
		\midrule
		output & $\vV_{\linct}$, $\vV_{\rs}$, $\vV_{\linthree}$ (all levels) & -- & -- & $\outof(\vV)$ & -- & -- \\
		\bottomrule
	\end{tabular}
	\end{adjustbox}
\end{table*}

\subsection{Additional Details on Homomorphic Hashing}
\subsubsection{Proof of Theorem~\ref{thm:hash}}\label{app:proof-thm-hash}
\begin{proof}[Proof of Theorem~\ref{thm:hash}]
We first bound the size of the key set, showing that $|\Esetd \setminus \Esetd^{*}| \leq \nprimes(N-1)$.
Recall that $\Hq \cong \prod_{i \in [\nprimes]} \ZZ_{p_i}[\hY]/\varphi_i(\hY)$, where each component is a field $\mathbb{F}_{p_i^{d}}$, and that an element of $\Hq$ is a unit if and only if all its components are nonzero.
Hence $\alpha \notin \Esetd^{*}$ if and only if, for some $i \in [\nprimes]$, its $i$-th component $\alpha_i$ satisfies $\alpha_i^{2^j} = -1$ for some $j \in [\nu]$, i.e., is a root of $\prod_{j \in [\nu]} (1 + Y^{2^j}) = 1 + Y + \cdots + Y^{N-1}$, which has at most $N-1$ roots in the field $\mathbb{F}_{p_i^{d}}$.
Since distinct elements of $\Esetd$ have a unit difference, they differ in every component, so for each $i$ at most $N-1$ elements of $\Esetd$ have their $i$-th component among these roots; $\Esetd \setminus \Esetd^{*}$ is the union of these $\nprimes$ sets, hence it has at most $\nprimes(N-1)$ elements.

We now prove the three properties of the theorem.
\begin{enumerate}
\item For every $\alpha \in \Hq$, $\hh_{\alpha}$, i.e., the evaluation at $\alpha$, is the unique ring homomorphism from $\Hq[Y]$ to $\Hq$ that is the identity on $\Hq$ and maps $Y$ to $\alpha$.

\item Sampling $\hh_\alpha \sample \H$, i.e.,  $\alpha \sample \Esetd^{*}$, can be done with public coins by rejection sampling: sample $\alpha \sample \Esetd$, compute $\alpha^{2^j}$ for $j \in [\nu]$, and accept if every $1 + \alpha^{2^j}$ is a unit, otherwise resample. The output is uniform over $\Esetd^{*}$, each trial costs $\bigO{\nu}$ operations in $\Hq$ and, by the bound above, is rejected with probability at most $\nprimes(N-1)/|\Esetd|$, i.e., the expected number of trials is $1 + \mathsf{negl}$. Alternatively, this means one can also sample $\alpha \sample \Esetd$, which is within negligible statistical distance $\nprimes(N-1)/|\Esetd|$ from uniform over $\Esetd^{*}$.

\item Since $\Esetd^{*} \subseteq \Esetd$, it is itself an exceptional set. For any $u \neq u' \in \Hq[Y]$ of degree $\leq n$, $u - u'$ is a nonzero polynomial of degree $\leq n$ over $\Hq$, so by generalized Schwartz-Zippel over $\Esetd^{*}$
\[
\Pr_{\alpha \sample \Esetd^{*}}[\hh_{\alpha}(u) = \hh_{\alpha}(u')] \leq \frac{n}{|\Esetd^{*}|} . \qedhere
\]
\end{enumerate}
\end{proof}

\subsubsection{Proof of Lemma~\ref{lemma:hash-prove}}\label{app:proof-hash-prove}
\begin{proof}[Proof of Lemma~\ref{lemma:hash-prove}]
Let $\vec y, \vec q \in \Hq[Y]^{m}$ be the remainder and the quotient such that $\circuit^{\Hq[Y]}(\vec x) = \vec y + \vec q \cdot (Y^N + 1)$ with $\deg_{Y}(\vec y) < N$ and $\deg_{Y}(\vec q) \leq \Delta - N$ (i.e., $\vec q = \0$ if $\Delta = N-1$), and notice that
\[
\hh_\alpha(\vec y + \vec q \cdot (Y^N + 1)) = \circuit^{\Hq}(\hh_\alpha(\vec x)) = \hh_\alpha( \vec y^* +\vec q^*\cdot (Y^N + 1) )
\]
where the first equality holds by the homomorphic property of $\hh_\alpha$ (Theorem~\ref{thm:hash}) and the second one is the event whose probability we want to bound.
Also, by assumption $\circuit^{\Rqp}(\vec x) = \vec y \neq \vec y^*$ and thus
$\vec y + \vec q \cdot (Y^N + 1) \neq \vec y^* + \vec q^* \cdot (Y^N + 1)$.
Therefore, since both polynomials have degree $\leq \Delta$, by the $\varepsilon$-universality of $\H$ (Theorem~\ref{thm:hash})
\[
\Pr_{\alpha \sample \Esetd^{*}}\big[ \hh_\alpha(\vec y + \vec q (Y^N + 1)) = \hh_\alpha(\vec y^* + \vec q^* (Y^N + 1)) \big] \leq \frac{\Delta}{|\Esetd^{*}|} ,
\]
which concludes the proof.
\end{proof}

\subsubsection{Proof of Lemma~\ref{lemma:virtual-hashed-oracle}}\label{app:proof-virtual-hashed}
\begin{proof}[Proof of Lemma~\ref{lemma:virtual-hashed-oracle}]
(i) By the definition of $\pack$ (Section~\ref{sec:pack-unpack}), $\tilde v'(\vec X) = \sum_{\vec k} \upk{v}(\vec X, \vec k) \, Y^{\toint(\vec k)}$ as polynomials in $\vec X$ with coefficients in $\Hq[Y]$, so that $\tilde v'(\vec x) = \sum_{\vec k} \upk{v}(\vec x, \vec k) \, Y^{\toint(\vec k)}$, of degree $< N$ in $Y$, with coefficients $\upk{v}(\vec x, \vec k) \in \Hq$. Since $\hh_{\alpha}$ is the identity on $\Hq$ and maps $Y$ to $\alpha$, $\hh_{\alpha}(\tilde v'(\vec x)) = \sum_{\vec k} \upk{v}(\vec x, \vec k) \, \alpha^{\toint(\vec k)} = \hsh{\upk{v}}(\vec x)$ by \eqref{eq:hash-ml}. The MLE statement follows with $\vec x = \vec b \in \bin^{\ell}$, since $\hsh{\upk{v}}$ is multilinear.

(ii) Write $a_j \defeq \alpha^{2^j}$, so that $\alpha^{\toint(\vec k)} = \prod_{j} a_j^{k_j}$ for $\vec k = (k_0, \ldots, k_{\nu-1}) \in \bin^{\nu}$ (with $\toint(\vec k) = \sum_j k_j 2^j$). Let $m_\alpha(\vec Z) \defeq \prod_{j} (1 + Z_j (a_j - 1))$ be the multilinear polynomial such that  $m_\alpha(\vec k) = \alpha^{\toint(\vec k)}$.
Since $\alpha_j \defeq a_j / (1 + a_j)$, we have that $1 - \alpha_j = 1/(1+a_j)$ and $2 \alpha_j - 1 = (a_j - 1)/(1 + a_j)$ and hence $\eq(\vec Z, \vec\alpha) = \prod_j \big( (1 - \alpha_j) + Z_j (2 \alpha_j - 1) \big) = \prod_j (1 + Z_j(a_j - 1))/(1 + a_j)$. 
By substitution, we obtain:
\[
m_\alpha(\vec Z) = \prod_{j \in [\nu]} (1 + a_j) \cdot \eq(\vec Z, \vec\alpha) = c_\alpha \cdot \eq(\vec Z, \vec\alpha) .
\]
By \eqref{eq:hash-ml} and since $\upk{v}(\vec x, \cdot)$ is multilinear,
$\hsh{\upk{v}}(\vec x) = \sum_{\vec k} \upk{v}(\vec x, \vec k) \, m_\alpha(\vec k) = c_\alpha \sum_{\vec k} \upk{v}(\vec x, \vec k) \, \eq(\vec k, \vec\alpha) = c_\alpha \cdot \upk{v}(\vec x, \vec\alpha)$.
This shows the virtual oracle evaluation.
Note that the point $\vec\alpha$ and the scalar $c_\alpha$ do not depend on $\vec x$ and can be precomputed after sampling $\alpha$.
\end{proof}

\subsubsection{Equivalence of $\relckt$ and $\relhash_{\mathsf{vCKKS}}$}\label{app:proof-packed-vckks}
\begin{lemma}[Equivalence of $\relckt$ and $\relhash_{\mathsf{vCKKS}}$]\label{lemma:packed-vckks}
Let $(\ind^{\Hq}, \stm)$ be as in Definition~\ref{def:packed-vckks}, with packed vectors $\vmpt', \vcin', \vcout', \vV'_{\rs}, \vw'$, and let $\vw''$ be $\vw'$ with the entries not checked by the range conditions set to $0$.
If $\upkmpt$ and $\upkcin$ have coefficients in $\ZZ_q$ (i.e., they pack to vectors over $\Rq$), then $(\ind^{\Hq}, \stm) \in \relhash_{\mathsf{vCKKS}}$ if and only if $(\ind; (\vmpt', \vcin', \vcout', \vV'_{\rs}, \vw'')) \in \relckt$; in particular, $\vcout'$, $\vV'_{\rs}$ and $\vw''$ are then over $\Rq$.
\end{lemma}
\begin{proof}
($\Leftarrow$) Consider vectors $\vmpt', \vcin', \vcout', \vV'_{\rs}, \vw''$ over $\Rq$ for which $\relckt$ holds, i.e., $\cscirc^{\Rq}(\ind; \cdot)$ vanishes on them (and does not depend on the entries of $\vw'$ not covered by range checks) and the range checks $\relrange$ hold. In this case $\cscirc^{\Rqp}(\ind; \cdot)$ computes the same as $\cscirc^{\Rq}(\ind; \cdot)$, and the unpacked MLE of $\vw''$ satisfies the $\relrange^{\Hq}$ checks of Definition \ref{def:packed-vckks}, and thus $\relhash_{\mathsf{vCKKS}}$ is satisfied.

($\Rightarrow$) Let $(\ind^{\Hq}, \stm) \in \relhash_{\mathsf{vCKKS}}$ and consider the vectors obtained by packing the polynomials in the statement. By the range conditions, every checked entry of $\vw'$ is in $\Rq$, and the uncovered entries do not affect $\cscirc(\ind; \cdot)$, so we may replace $\vw'$ by $\vw''$.
We show by induction on the level $l$ that $\vV'_{\rs}$ is over $\Rq$.
First, the check $\vV'_{\rs} - F^{\wdec}_{\rs}(\ldots) = \0$ of \eqref{eq:circuit-C} determines each entry $\vV'_{\rs}[(l,s)]$ as the value $F^{\wdec}_{\rs}(\ldots)[(l,s)]$, computed by steps (i)--(ii) of Definition~\ref{def:constraint-system} from $\vmpt'$, $\vw''$, $\vcin'$ (at level $0$) and the entries of $\vV'_{\rs}$ at level $l-1$ (if $l \geq 1$), all over $\Rq$ by inductive hypothesis, with constants in $\ZZ_q$ and the key-switching keys over $\Rq$; the equation holds in $\Rqp$, but its right-hand side is in $\Rq$ (it is $0$ at the levels $l \geq L-1$, where $\vrsc$ vanishes).
Likewise, the residual $\outof(\bar\vV) - \vcout' = \0$ determines $\vcout'$ as entries of $\bar\vV$, over $\Rq$ (and $0$ beyond the $n_o$ outputs).
So all the vectors are over $\Rq$, hence $\cscirc^{\Rq}(\ind; \cdot)$ vanishes on them, and the range conditions of $\relckt$ hold as observed above.
\end{proof}

\subsubsection{Proof of Theorem~\ref{thm:piop-hash}}\label{app:proof-piop-hash}
\begin{proof}[Proof of Theorem~\ref{thm:piop-hash}]
{\em Completeness.} Let $(\ind^{\Hq}, \stm) \in \relhash_{\mathsf{vCKKS}}$.
By Lemma~\ref{lemma:packed-vckks}, the packed vectors are over $\Rq$, up to entries of $\vw$ that $\cscirc$ ignores, and thus $\cscirc^{\Rq}(\ind; \vmpt, \vcin, \vcout, \vV_{\rs}, \vw) = \0$, i.e., there is $\vq$ such that $\cscirc^{\ZZ_q[Y]}(\ind; \vmpt, \vcin, \vcout, \vV_{\rs}, \vw) = \vq \cdot (Y^N + 1)$ with $\deg_Y(\vq) \leq N - 2$, as computed by $\iopP$.
By definition of $\relhash_{\mathsf{vCKKS}}$, $\upk{w}$ satisfies the range checks, and thus the instances of $\pioprange^{\Hq}$ accept.
By the homomorphic property of $\hh_\alpha$, $\cscirc^{\Hq}(\hh_\alpha(\ind); \vmpt, \hh_\alpha(\vcin), \hh_\alpha(\vcout), \hh_\alpha(\vV_{\rs}), \hh_\alpha(\vw)) = (\alpha^N + 1) \cdot \hh_\alpha(\vq)$, i.e., the hashed oracles are in $\hrelhash$ and, combined with the correctness of the virtual hashed oracles evaluation, $\hpiopckks$ accepts.

{\em RBR soundness.} Let $\stm_\Gamma$ denote the instance of $\hrelhash$ on which $\hpiopckks$ is run and $\stm_1, \dots, \stm_{L}$ the instances of $\relrange^{\Hq}$ on which $\pioprange^{\Hq}$ is run, in parallel (the argument is the same if they are run one after the other), and let $\state_\Gamma$, $\state_{i}$ be the state functions of $\hpiopckks$ and of the $i$-th run of $\pioprange^{\Hq}$.
Before $\iopV$ samples the hash key $\alpha$, we define $\state(\ind^{\Hq}, \stm, \tr) \defeq 1$ if and only if $(\ind^{\Hq}, \stm) \in \relhash_{\mathsf{vCKKS}}$; once $\alpha$ is sampled, and is thus part of the index of $\stm_\Gamma$, $\state \defeq 1$ if and only if every sub-instance is either in its relation or has state $1$ on its part of $\tr$, i.e., $\state = 0$ if and only if some sub-instance is false and has state $0$.
The first condition of RBR soundness~\cite{STOC:CCHLRR19} holds by definition, and the second holds since a false sub-instance with state $0$ on a complete transcript makes its verifier, hence $\iopV$, reject.
For (iii), let $\state(\ind^{\Hq}, \stm, \tr) = 0$.
If $\tr = (\ora{\upk{q}})$ and the challenge is $\alpha$, then $(\ind^{\Hq}, \stm) \notin \relhash_{\mathsf{vCKKS}}$: if a range condition of Definition~\ref{def:packed-vckks} fails, the corresponding $\stm_i$ is false, independently of $\alpha$, and $\state_i(\emptyset) = 0$, so $\state$ stays $0$; otherwise $\cscirc^{\Rqp}(\ind; \vmpt', \vcin', \vcout', \vV'_{\rs}, \vw') \neq \0$ for the packed vectors, and the vector $\vq$ encoded by $\pack(\upk{q})$, over $\Rqp$, is fixed before $\alpha$ is sampled.
The entries of $\vq$ have degree at most $N-1$, and those of $\cscirc^{\Hq[Y]}(\ind; \cdot)$ on the packed vectors have degree at most $2(N-1)$, since the plaintexts are over $\ZZ_q$. By the Hash\&Prove Lemma~\ref{lemma:hash-prove}, applied with $\vec y^* = \0$ and $\vec q^* = \vq$, so that $\Delta \leq 2N-1$, the instance $\stm_\Gamma$, whose oracles are the MLEs of the hashes of the packed vectors by Lemma~\ref{lemma:virtual-hashed-oracle}(i), is in $\hrelhash$ with probability at most $(2N-1)/|\Esetd^{*}| \leq 2N/|\Esetd^{*}|$ over the choice of $\alpha$; otherwise it is false, $\state_\Gamma(\emptyset) = 0$ and $\state$ stays $0$.
In every later round, some sub-instance is false with state $0$, and $\state$ becomes $1$ only if the state of that sub-protocol does, which happens with probability at most $\hat\delta$ or $\delta_{\mathsf{range}}$ by its RBR soundness.
Hence $\piophash$ is $\delta_{\mathsf{vCKKS}}$-RBR-sound and, since the witness of $\relhash_{\mathsf{vCKKS}}$ consists of the polynomials behind the oracles of the statement, it has RBR knowledge with the same error (Lemma~\ref{lemma:RBRsound2RBRksound}).
\end{proof}

\subsection{Details on Verifiable CryptoNets}\label{app:conv}
\begin{proof}[Proof of Lemma~\ref{lemma:conv-mle}]
Recall that the gates of the layer are numbered by $(t, i, j)$ and its input ciphertexts by the pixels $(p, q)$ of the zero-padded image, both in binary, so that $\mC$ is the matrix of the block in the layout of Section~\ref{sec:layout}; the gates with $i \ge m$ or $j \ge m$ have a zero row and output $0$.

(i) On the hypercube, $\widetilde{\mathsf{add}}_{d}(i, p_{hi}) = [p_{hi} = i + d] \cdot [i < m]$, so a term of \eqref{eq:conv-mle} vanishes unless $i, j < m$ and $(d, d') = (p_{hi} - i, q_{hi} - j)$, and at most one term survives.
If it does, $p - s \cdot i = p_{lo} + s \cdot d \in [2^{\eta}]$ has low bits $p_{lo}$ and high bits $d$, likewise for $q$, and the term is $\mK[t, p - s \cdot i, q - s \cdot j]$, the entry of $\mC$.
If none does, then $i \ge m$, or $j \ge m$, or $p - s \cdot i \notin [2^{\eta}]$ (i.e., $p_{hi} - i \notin [2^{\eta - \sigma}]$), or likewise for $q$, and the entry of $\mC$ is $0$.
The right-hand side is multilinear: in every term, $\vec T, \vec P_{lo}, \vec Q_{lo}$ appear only in $\tilde K$, $\vec I, \vec P_{hi}$ only in $\widetilde{\mathsf{add}}_{d}$ and $\vec J, \vec Q_{hi}$ only in $\widetilde{\mathsf{add}}_{d'}$, each multilinear in its own variables.
Agreeing with $\mC$ on the hypercube, it is the MLE of $\mC$.
If $s \cdot d \ge f$, every offset with high bits $d$ is at least $f$, so $\tilde K(\vec T, (\vec P_{lo}, \tobin(d)), \vec V)$ is the MLE of a zero subvector of $\mK$, and the term is zero.

(ii) The query map and the evaluation function are read off (i).
For the cost, $[p_{hi} \testeq i + d]$ holds when the schoolbook addition of $i$ and $d$, from the least significant bit, produces the bits of $p_{hi}$ with no final carry.
Since the carry is one bit, the MLE of $[p_{hi} \testeq i + d]$ is the product $e_0^{\top} \big( \prod_{r} A_{d_r}(I_r, P_{hi,r}) \big) e_0$ of one $2 \times 2$ matrix per bit $r$, indexed by the carries into and out of that bit, where $e_0 = (1, 0)^{\top}$ selects the initial and final carry $0$ and
\begin{align*}
	A_b(I_r, P_r)[c, c'] &\defeq \sum_{i \in \bin} \eq(I_r, i) \, \eq\big( P_r, \varsigma \bmod 2 \big) \\
	& \qquad \cdot \big[ c' \testeq \lfloor \varsigma / 2 \rfloor \big] , \qquad \varsigma \defeq i + b + c :
\end{align*}
each entry of $A_b$ is multilinear in $(I_r, P_r)$ and involves only the bit $r$.
It costs $\bigO{\theta}$ ring operations.
For the factor $[i < m]$, the set $[m]$ is the disjoint union of at most $\theta - \sigma$ sub-cubes, one per set bit $r$ of $m$, on which the bits $r' \ge r$ of $i$ are fixed (to those of $m$ above $r$, and to $0$ at $r$).
On a sub-cube, replacing the factor of each fixed bit $r'$ by $\eq(I_{r'}, i_{r'}) \cdot A_{d_{r'}}(i_{r'}, P_{hi,r'})$, with the fixed value $i_{r'}$ in place of $I_{r'}$, restricts the chain to the sub-cube; the sum over the sub-cubes is multilinear and agrees with $[p_{hi} = i + d] \cdot [i < m]$ on the hypercube, so it is $\widetilde{\mathsf{add}}_{d}$ (\extref{app:conv-more}{App.~B.4.1}).
Hence $\widetilde{\mathsf{add}}_{d}$ costs $\bigO{\theta^{2}}$ ring operations, and the evaluation function, which computes $2 \ceil{f/s}$ of them and $\ceil{f/s}^{2}$ products, costs $\bigO{\ceil{f/s} \, \theta^{2} + \ceil{f/s}^{2}}$.
\end{proof}
 \ifdefined\SUPPHEAD \SUPPHEAD \fi   \section{Additional Details and Proofs}\label{app:leftover}

\subsection{Additional details for Section~\ref{sec:gen-pfckks}}\label{app:proofs-sec3}
\headingb{Levels.}
The next lemma records how the operations of Section~\ref{sec:pfckks-recap} interact with levels; in particular, it shows that $\hescale_l$ realizes the multiplication by $\Pmul{l}$ followed by the division by $\qdrop{l}$ with rounding of rational rescaling.
Below, $R \defeq \ZZ[Y]/(Y^N+1)$.

\begin{lemma}[Levels]\label{lemma:levels}
Let $l \in [L]$, $\vc, \vc' \in \ctl{l}$, $M \in \Rq^{n \times \nin}$, $b \in \Rq^{n}$, $\vx \in ((\Rlev{l})^{\nin})^{\kappa}$ and $\vd = (d_0, d_1, d_2) \in (\Rlev{l})^3$. Then:
\begin{enumerate}[label=(\roman*), leftmargin=*]
	\item $\lingate_{\kappa,l}(M, b, \vx) \in ((\Rlev{l})^{n})^{\kappa}$, $\premult(\vc, \vc') \in (\Rlev{l})^3$ and $\keyswitch_l(\evk_l, \vd) \in \ctl{l}$.
	\item If $l < L-1$, then $\hescale_l(\vc) = (c_{\rs,0}, c_{\rs,1}) \in \ctl{l+1}$. Moreover, for $b \in \bin$ and any $\hat c_b \in R$ such that $\hat c_b \equiv c_b \pmod{p_i}$ for all $i \in S_l$, it holds $c_{\rs,b} \equiv \lfloor \Pmul{l} \hat c_b / (\qdrop{l}) \rceil \pmod{p_i}$ for all $i \in S_{l+1}$, where $\lfloor \cdot \rceil$ is the coefficient-wise rounding to the nearest integer (there are no ties, since $\qdrop{l}$ is odd); that is, $c_{\rs,b}$ reduced modulo $q_{l+1}$ is $\lfloor \Pmul{l} \hat c_b / (\qdrop{l}) \rceil \bmod q_{l+1}$.
\end{enumerate}
\end{lemma}
\begin{proof}
(i) follows from $\Rlev{l}$ being an ideal of $\Rq$, which absorbs the entries of $M$ whatever their representation, from $\lvl{l} \, b \in (\Rlev{l})^{n}$ and, for key switching, from $\evk_{l,b}[h] \in \Rlev{l}$ for all $h \in [\ndig{l}]$.

For (ii), $c_{\rs,b} \in \Rlev{l+1}$ since $\rsc{l} \in \Rlev{l+1}$. Let $\hat c_b \in R$ be as in the statement and let $\hat s \in R$ be the centered residue $[\Pmul{l} c_b]^{\pm}_{\qdrop{l}}$ seen as an integer polynomial with coefficients of absolute value at most $(\qdrop{l} - 1)/2$. Since $\hat c_b \equiv c_b \pmod{p_i}$ for all $i \in S_l$, we have $\Pmul{l} \hat c_b \equiv \hat s \pmod{\qdrop{l}}$, hence $\Pmul{l} \hat c_b - \hat s = (\qdrop{l}) \cdot t$ for $t = \lfloor \Pmul{l} \hat c_b / (\qdrop{l}) \rceil \in R$, as the coefficients of $\hat s / (\qdrop{l})$ have absolute value below $1/2$. Then, for every $i \in S_{l+1}$, we have $\Pmul{l} c_b \equiv \Pmul{l} \hat c_b \pmod{p_i}$: if $i \in S_l$, because $c_b \equiv \hat c_b \pmod{p_i}$, and if $i \in S_{l+1} \setminus S_l$, because $p_i$ divides $\Pmul{l}$, so that both sides are $\equiv 0$. Hence, by \eqref{eq:rescale-def} and \eqref{eq:pinv}, $c_{\rs,b} \equiv (\qdrop{l})^{-1} (\Pmul{l} c_b - [\Pmul{l} c_b]^{\pm}_{\qdrop{l}}) \equiv (\qdrop{l})^{-1} (\Pmul{l} \hat c_b - \hat s) \equiv t \pmod{p_i}$. Different choices of $\hat c_b$ differ by elements of $q_l R$, which change $\Pmul{l} \hat c_b$ by elements of $\Pmul{l} q_l R = (\qdrop{l}) q_{l+1} R$, hence $t$ by elements of $q_{l+1} R$, so the result modulo $q_{l+1}$ does not depend on this choice.
\end{proof}

\headingb{The gadget identity and the key switching keys.}
The gadget identity $\langle \gad{l}, \gdec{l}{a} \rangle = \lvl{l} a$ of Section~\ref{sec:pfckks-recap} holds since $\langle \gad{l}, \gdec{l}{a} \rangle = \sum_{i \in S_l} \idem{i} \sum_{h} 2^{\wrad h} \rdig{a}{i}{h} = \sum_{i \in S_l} \idem{i} a = \lvl{l} a$, where $\idem{i} \sum_{h} 2^{\wrad h} \rdig{a}{i}{h} = \idem{i} a$ because the digits at $p_i$ recompose a value congruent to $a$ modulo $p_i$ and $\idem{i}$ vanishes modulo the other primes; every entry of $\gad{l}$ lies in $\Rlev{l}$, so $\langle \gad{l}, \vw \rangle \in \Rlev{l}$ for every $\vw$.
The digits exist and are unique. Coefficient-wise, the sums $\sum_{h \in [\udig{i}]} 2^{\wrad h} x_h$ with $x_h \in [-2^{\wrad-1}, 2^{\wrad-1})$ are, each exactly once, the integers of the interval $I_i \defeq [-W_i, 2^{\wrad \udig{i}} - W_i)$, with $W_i \defeq 2^{\wrad-1} (2^{\wrad \udig{i}} - 1)/(2^{\wrad} - 1)$: they are the base-$2^{\wrad}$ expansions of the integers of $[0, 2^{\wrad \udig{i}})$, shifted by $W_i$. Let $c \in [-\frac{p_i-1}{2}, \frac{p_i-1}{2}]$ be a coefficient of the centered residue $[a]^{\pm}_{p_i}$. Since $W_i \ge 2^{\wrad \udig{i} - 1} \ge p_i/2$, we have $c \ge -W_i$. If $c \in I_i$, it is the representative of its class modulo $p_i$ of smallest absolute value. Otherwise $c \ge 2^{\wrad \udig{i}} - W_i$, and $c - p_i$ is in $I_i$ (it is negative, and $c - p_i \ge 2^{\wrad \udig{i}} - W_i - p_i \ge -W_i$ as $p_i \le 2^{\wrad \udig{i}}$) and is the representative of smallest absolute value in $I_i$. In both cases the digits are the expansion of that integer, so they exist, are unique and depend only on $a \bmod p_i$. With one digit per prime, $I_i = [-2^{\wrad-1}, 2^{\wrad-1})$ contains every $c$, so the digit is $[a]^{\pm}_{p_i}$.
The key switching keys $\evk_l = \ksgen(\sk, l)$ are defined in Appendix~\ref{app:relaxed}, with one encryption of $\gad{l}[h] \, s^2$ per entry of the gadget vector of the level.
By the gadget identity, $\langle \evk_{l,b}, \gdec{l}{d_2} \rangle$, $b \in \bin$, encrypts $\lvl{l} \, d_2 s^2$ with error $\lvl{l} \langle \ve'_l, \gdec{l}{d_2} \rangle$, where $\ve'_l \defeq (e'_h)_h$.

\headingb{Relaxed operations.}
The relaxed operations \eqref{eq:ks-relaxed}--\eqref{eq:rescale-relaxed} deviate from the exact ones only within the noise analysis of~\cite{C:CCCFGS25}.
For key switching, every $\vc_{\ks} = \relx{\keyswitch}_l(\evk_l, \vd; \vw)$ with an admissible $\vw$ satisfies \eqref{eq:ks-correct},
since $\evk_{l,0}[h] + \evk_{l,1}[h] \, s = \lvl{l} (e'_h + \gad{l}[h] \, s^2)$ and $\lvl{l} \langle \gad{l}, \vw \rangle = \lvl{l} \, d_2$; hence its noise has the form and the bound (digits of absolute value at most $2^{\wrad-1}$) of that of the exact key switching, the case $\vw = \gdec{l}{d_2}$.
For rescaling, $\relx{\hescale}_l(\vc; \vr)$ is $\hescale_l(\vc)$ minus $\lvl{l+1} \eta_b$, for polynomials $\eta_b$ with coefficients in $\{-1,0,1\}$, i.e., the relaxation changes each coefficient by at most $1$, whatever the number of dropped primes.
Let $S \subseteq [\nprimes]$, $m \defeq \prod_{i \in S} p_i$ (odd, as all the $p_i$ are) and $u \ge 1$ with $2^{u-1} \le m$. If $w \in \Rq$ has $\normty{w + 2^{u-1} \onepoly} < 2^u$, with $\onepoly = \sum_{j \in [N]} Y^j$, and $w \equiv a \pmod{p_i}$ for all $i \in S$, then $w = [a]^{\pm}_m + m \eta$ for a unique $\eta$ with coefficients in $\{-1,0,1\}$: the lifts of $w$ and $[a]^{\pm}_m$ with coefficients in $[-2^{u-1}, 2^{u-1})$ and of absolute value at most $(m-1)/2$ differ by a multiple of $m$ (as $m \mid q$) whose coefficients have absolute value at most $2^{u-1} + (m-1)/2 < 3m/2$, so each coefficient of $\eta$ lies in $\{-1, 0, 1\}$.
Applied with $S = S_l \setminus S_{l+1}$, $u = \urs{l}$ and $a = \Pmul{l} c_b$ to the remainders of \eqref{eq:rescale-relaxed}, it gives $r_b = [\Pmul{l} c_b]^{\pm}_{\qdrop{l}} + (\qdrop{l}) \eta_b$ and $\rsc{l}(\Pmul{l} c_b - r_b) = \hescale_l(\vc)_b - \lvl{l+1} \eta_b$ by \eqref{eq:pinv}.
The level claims follow from $\evk_{l,b}[h] \in \Rlev{l}$ and $\rsc{l} \in \Rlev{l+1}$ as above.

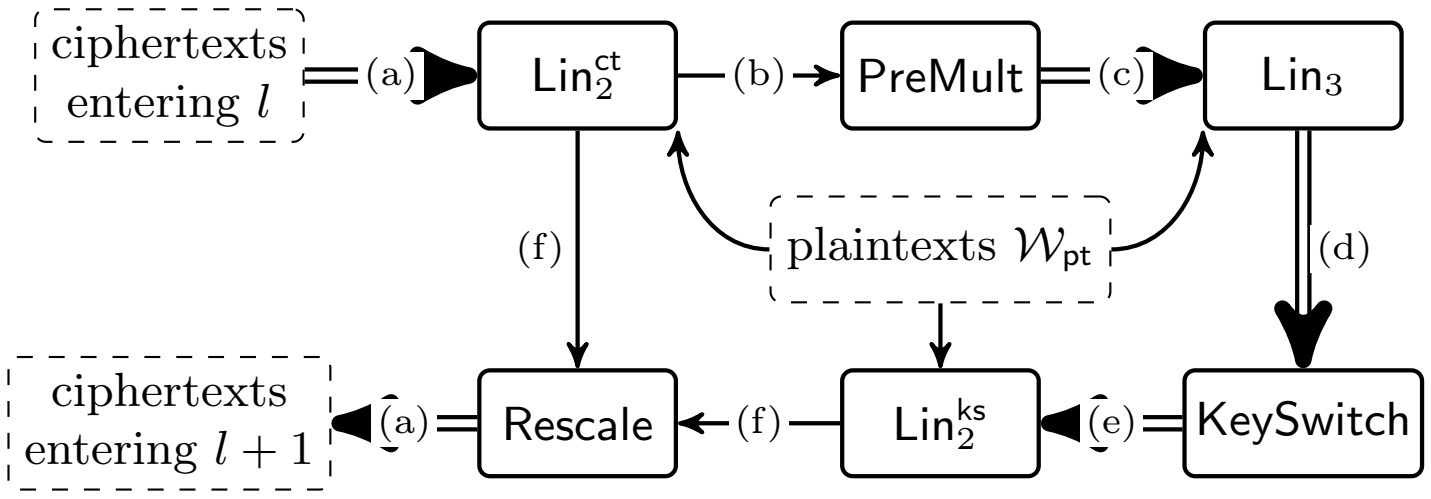
\begin{figure}[H]
\centering
\begin{adjustbox}{max width=\columnwidth}
\begin{tikzpicture}[
	>=stealth',
	font=\footnotesize,
	gate/.style={draw, thick, rounded corners=2pt, minimum height=7mm, minimum width=13mm, inner sep=2pt, align=center, fill=white},
	ext/.style={draw, dashed, rounded corners=2pt, minimum height=7mm, inner sep=3pt, align=center},
	free/.style={->, thick},
	all/.style={->, thick, double, double distance=1.5pt},
	lab/.style={font=\scriptsize, fill=white, inner sep=1pt}
]
	\node[ext]  (in)   at (0,0)       {ciphertexts\\ entering $l$};
	\node[gate] (ip2)  at (2.7,0)     {$\linct$};
	\node[gate] (pm)   at (5.1,0)     {$\premult$};
	\node[gate] (ip3)  at (7.5,0)     {$\linthree$};
	\node[gate] (ks)   at (7.5,-2.3)  {$\keyswitch$};
	\node[gate] (ip2p) at (5.1,-2.3)  {$\links$};
	\node[gate] (rs)   at (2.7,-2.3)  {$\hescale$};
	\node[ext]  (next) at (0,-2.3)    {ciphertexts\\ entering $l+1$};
	\node[ext]  (pt)   at (5.1,-1.15) {plaintexts $\wires_{\sfpt}$};
	\draw[all]  (in) -- node[lab] {(a)} (ip2);
	\draw[free] (ip2) -- node[lab] {(b)} (pm);
	\draw[all]  (pm) -- node[lab] {(c)} (ip3);
	\draw[all]  (ip3) -- node[lab, right=1pt] {(d)} (ks);
	\draw[all]  (ks) -- node[lab] {(e)} (ip2p);
	\draw[free] (ip2p) -- node[lab] {(f)} (rs);
	\draw[free] (ip2) -- node[lab, left=1pt] {(f)} (rs);
	\draw[all]  (rs) -- node[lab] {(a)} (next);
	\draw[free] (pt.west) to[out=180, in=-90] (ip2.south east);
	\draw[free] (pt.east) to[out=0, in=-90] (ip3.south west);
	\draw[free] (pt.south) -- (ip2p.north);
\end{tikzpicture}
\end{adjustbox}
\caption{The dataflow rules of Definition~\ref{def:leveled-circuit} at level $l$: double arrows are whole-pool and fixed reads, plain arrows reads through selectors; the outputs (rule (g)) are not shown.}
\label{fig:dataflow}
\end{figure}

\headingb{The dataflow rules of Definition~\ref{def:leveled-circuit}.}\label{app:dataflow-figure}
Figure~\ref{fig:dataflow} illustrates the dataflow rules of Definition~\ref{def:leveled-circuit}.

\subsection{Additional details and proofs for Section~\ref{sec:constraint-system}}\label{app:proofs-sec4}
\headingb{The relations of the operations (Section~\ref{sec:relations-procedures}).}
For the $\lingate$ types we define the relation of a whole operation \eqref{eq:lin-def}; a gate is the case of a one-row matrix $M_i$ and the vector $(b_i)$, which is how Definition~\ref{def:execution} reads it.
For $\kappa \in \{2,3\}$, $l \in [L]$, $M \in \Rq^{n \times \nin}$, $b \in \Rq^{n}$, $\vx \in (\Rq^{\nin})^{\kappa}$ and $\vc' \in (\Rq^{n})^{\kappa}$ given component-wise, and for $\vc, \vc' \in \Rq^2$, $\vd \in \Rq^3$, let
\begin{align}
	\rel_{\lingate_{\kappa},l} & \defeq \big\{ ((M, b, \vx), \vc') ~:~ \vc'_0 = M \vx_0 + \lvl{l} \, b \ \wedge \nonumber \\
	& \qquad\qquad\quad \vc'_c = M \vx_c \ \ \forall c \in [\kappa] \setminus \{0\} \big\} , \label{eq:rel-ip} \\
	\rel_{\premult} & \defeq \big\{ ((\vc, \vc'), \vd) ~:~ \vd = \premult(\vc, \vc') \big\} , \label{eq:rel-premult}
\end{align}
with the three equations defining $\premult$ in Section~\ref{sec:pfckks-recap}; both are systems of equations of degree $2$ in their inputs, so that \eqref{eq:rel-ip} serves public and committed plaintexts alike.
For key switching at level $l \in [L]$, $\rel_{\ks,l}$ is the set of pairs $((\vd, \vc_{\ks}); \vw)$ with statement $\vd \in \Rq^3$, $\vc_{\ks} \in \Rq^2$ and witness the digit vector $\vw = (w_h)_{h \in [\ndig{l}]} \in \Rq^{\ndig{l}}$ such that
\begin{equation}\label{eq:rel-ks}
\begin{gathered}
	\underbrace{ d_2 = \textstyle\sum_{h} \gad{l}[h] \, w_h \ \wedge\ c_{\ks,b} = d_b + \textstyle\sum_{h} \evk_{l,b}[h] \, w_h \ \ \forall b }_{\text{arithmetic checks}} \\
	\wedge\ \underbrace{ \normty{\vw + 2^{\wrad-1} \onepoly} < 2^{\wrad} }_{(\wrad; w_h) \in \relrange \ \forall h} .
\end{gathered}
\end{equation}
For rescaling at level $l \in [L-1]$, $\rel_{\rs,l}$ is the set of pairs $((\vc, \vc_{\rs}); \vr)$ with statement $\vc, \vc_{\rs} \in \Rq^2$ and witness $\vr = (r_0, r_1) \in \Rq^2$ such that, for $b \in \bin$,
\begin{equation}\label{eq:rel-rescale}
\begin{gathered}
	\underbrace{ \zdrop{l} \, (\Pmul{l} c_b - r_b) = 0 \ \wedge\ c_{\rs,b} = \rsc{l} \, (\Pmul{l} c_b - r_b) }_{\text{arithmetic checks}} \\
	\wedge\ \underbrace{ \normty{r_b + 2^{\urs{l}-1} \onepoly} < 2^{\urs{l}} }_{(\urs{l}; r_b) \in \relrange} .
\end{gathered}
\end{equation}
The output equations are those that give $\vc'$, $\vd$, $\vc_{\ks}$ and $\vc_{\rs}$: their right-hand sides form the gate check $F_{\sfT,l}$ of \eqref{eq:gate-check}; the other equations are the side conditions, written as $\cdot = 0$ in Table~\ref{tab:gates}, which form the side check $H_{\sfT,l}$; the bounds are the range checks.
The following lemma states that these relations capture exactly the relaxed operations of Definition~\ref{def:execution}, and in particular the exact ones.
\begin{lemma}[Relations of the operations]\label{lemma:rel-ops}
For every $\sfT \in \gtypes$ and level $l$, $((\vin, \vout); \vw) \in \rel_{\sfT,l}$ if and only if $\vw$ is admissible and $\vout = \relx{\sfT}_l(\vin; \vw)$ (as in Definition~\ref{def:execution}; for key switching, also $d_2 \in \Rlev{l}$). In particular the exact operations are members, with the digit vector $\gdec{l}{d_2}$ and the remainders $[\Pmul{l} c_b]^{\pm}_{\qdrop{l}}$.
\end{lemma}
\begin{proof}
The claims on $\lingate_{\kappa,l}$ and $\premult$ hold by definition.
For key switching, the second equation of \eqref{eq:rel-ks} is $\vc_{\ks} = \relx{\keyswitch}_l(\evk_l, \vd; \vw)$ and the range condition is that of \eqref{eq:ks-relaxed}, so it suffices to show that $d_2 = \langle \gad{l}, \vw \rangle$ if and only if $d_2 \in \Rlev{l}$ and $\langle \gad{l}, \vw \rangle = \lvl{l} d_2$ (the remaining condition of admissibility), recalling that $a \in \Rlev{l}$ if and only if $\lvl{l} a = a$ (Section~\ref{sec:pfckks-recap}).
If $d_2 = \langle \gad{l}, \vw \rangle$, then $d_2 \in \Rlev{l}$, since every entry of $\gad{l}$ lies in the ideal $\Rlev{l}$, hence $\lvl{l} d_2 = d_2 = \langle \gad{l}, \vw \rangle$; conversely, $d_2 \in \Rlev{l}$ gives $\lvl{l} d_2 = d_2$, hence $d_2 = \langle \gad{l}, \vw \rangle$.
The exact operation is the case $\vw = \gdec{l}{d_2}$, admissible by the gadget identity, with digits in $[-2^{\wrad-1}, 2^{\wrad-1})$.
For rescaling, we use that $\idem{j} a = \idem{j} a'$ if and only if $p_j \mid a - a'$ (as $\idem{j}$ is $1$ modulo $p_j$ and $0$ modulo the other primes): the second equation of \eqref{eq:rel-rescale} is $\vc_{\rs} = \relx{\hescale}_l(\vc; \vr)$, the range condition is that of \eqref{eq:rescale-relaxed}, and the first equation is its congruences $p_i \mid r_b - \Pmul{l} c_b$, $i \in S_l \setminus S_{l+1}$, written as $\zdrop{l} (\Pmul{l} c_b - r_b) = 0$, which is equivalent since $\zdrop{l} = \lvl{l}(1 - \lvl{l+1}) = \sum_{i \in S_l \setminus S_{l+1}} \idem{i}$; the exact operation is the case $r_b = [\Pmul{l} c_b]^{\pm}_{\qdrop{l}}$, whose coefficients have absolute value at most $(\qdrop{l} - 1)/2 \le 2^{\urs{l}-1} - 1$.
\end{proof}

\headingb{Degree of the checks.}
Section~\ref{sec:checks} uses that $F_{\sfT,l}$ has degree at most $2$ in $(\vin, \vw)$ ($1$ for key switching and rescaling), that $H_{\sfT,l}$ is linear, and that both have the constants of level $l$ as coefficients (for rescaling, the products $\rsc{l} \Pmul{l}$ and $\zdrop{l} \Pmul{l}$) and no constant term, so that the output of every gate is a polynomial function of its inputs and witness: the constraint system exploits this by recomputing the outputs of all the gates but the rescalings instead of committing to them.

\headingb{Explicit forms of the wired checks (Section~\ref{sec:wired}).}
For $\sfT \in \lintypes$, with $\kappa \defeq \beta_\sfT$, $\vx \defeq \vin[\pool_{\sfT,l}]$ the $\nin_{\sfT,l}$ tuples of the level-$l$ pool and $M_l \in \Rq^{2^{\mu} \times \nin_{\sfT,l}}$, $b_l \in \Rq^{2^{\mu}}$ the matrix and the vector whose row $s$ is the selected plaintexts of the entry $(l,s)$, the entries of level $l$ of the wired check are the matrix-vector products
\begin{equation}\label{eq:wired-lin}
	F^{\wdec}_\sfT(\wiring_\sfT, \vzl, \vvv_{\sfpt}, \vin)[(l,\cdot)] \defeq \big( M_l \vx_0 + \lvl{l} \, b_l,\ M_l \vx_1,\ \dots \big) ,
\end{equation}
with $\lvl{l} \defeq 0$ for $l \ge L$: the linear operation $\lingate_{\kappa,l}(M_{\sfT,l}, b_{\sfT,l}, \vx)$ of the block, padded with zero rows.
For $\premult$, $F^{\wdec}_{\premult}$ is $F_{\premult}$ applied entry-wise to $\inof_{\premult}(\vin)$; for key switching and rescaling, with $\hadam$ the entry-wise product and $(\vvv)_b$ the $b$-th vector of a tuple,
\begin{equation}\label{eq:wired-check}
\begin{aligned}
	F^{\wdec}_{\ks} & \defeq \Big( (\inof_{\ks}(\vin))_b + \textstyle\sum_{h \in [\ndig{\max}]} \vevk[b,h] \hadam (\vw)_h \Big)_{b} , \\
	H^{\wdec}_{\ks} & \defeq (\inof_{\ks}(\vin))_2 - \textstyle\sum_{h \in [\ndig{\max}]} \veks[h] \hadam (\vw)_h , \\
	F^{\wdec}_{\rs} & \defeq \Big( \vrsc \hadam \big( \vPmul \hadam (\inof_{\rs}(\vin))_b - (\vw)_b \big) \Big)_{b} , \\
	H^{\wdec}_{\rs} & \defeq \Big( \vers \hadam \big( \vPmul \hadam (\inof_{\rs}(\vin))_b - (\vw)_b \big) \Big)_{b} ,
\end{aligned}
\end{equation}
neither side check reading $\vout$.
The selected inputs $\inof_{\ks}(\vin)$ are $\0$ at the level $L-1$, so that the side check does not constrain the $\linthree$ triples of the last level, which are not key-switched.
The constant vectors supply the constants of level $l$ at the entries of level $l$, with zeros at the positions $h \ge \ndig{l}$, so that the sums over $h \in [\ndig{\max}]$ are the inner products of Table~\ref{tab:gates}.

\headingb{Execution traces as wired relations (Section~\ref{sec:wired}).}
\begin{lemma}[Execution traces as wired relations]\label{lemma:wired}
Let $\fhecirc$ be a leveled pf-CKKS circuit, $\ind_\sfT$ the indices formed by the oracles to its wiring predicates and to the constant vectors, and $(\vV, \vw)$ a laid-out pair with $(\vV, \vw)[\padpos] = \0$. Then $(\vV, \vw)$ is an execution trace of $\fhecirc$ on $(\vmpt, \vcin)$ if and only if $\vV_{\sfpt} = \vmpt$, $\vV_{\sfct} = \vcin$, \eqref{eq:exec-range} holds and
\begin{equation}\label{eq:exec-wired}
\begin{gathered}
	\big( \ind_\sfT;\ (\vV_{\sfpt}, \vV[\pool_\sfT], \vV_\sfT) \big) \in \relF{\sfT} \ \ \forall \sfT \in \lintypes , \\
	\big( \ind_\sfT;\ (\vV[\pool_\sfT], \vV_\sfT, \vw_\sfT) \big) \in \relF{\sfT} \ \ \forall \sfT \in \{ \premult, \ks, \rs \} , \\
	\big( \ind_\sfT;\ (\vV[\pool_\sfT], \vV_\sfT, \vw_\sfT) \big) \in \relH{\sfT} \ \ \forall \sfT \in \{ \ks, \rs \} .
\end{gathered}
\end{equation}
\end{lemma}
\begin{proof}
By Definition~\ref{def:execution}, Lemma~\ref{lemma:rel-ops} and the level invariant (which gives $d_2 \in \Rlev{l}$ at every key switching gate of an execution trace), $(\vV, \vw)$ is an execution trace if and only if it carries the inputs and every gate $g = (\sfT,l,i)$ satisfies $((\inof_g(\vV), \vV[g]); \vw_g) \in \rel_{\sfT,l}$, i.e., the two arithmetic checks of \eqref{eq:gate-check} and its range checks, which involve only $\vw_g$; the range checks of all the gates are \eqref{eq:exec-range}, as observed in Section~\ref{sec:wired}.
The conditions \eqref{eq:exec-wired} are conjunctions of conditions on the entries $(l,s)$.
At the entry of a gate $g$, the constant vectors hold the constants of level $l$ (with zeros at the positions $h \ge \ndig{l}$, which the gate does not use, so that the sums over $h \in [\ndig{\max}]$ of \eqref{eq:wired-check} are the inner products of Table~\ref{tab:gates}), the selected inputs are $\inof_g(\vV)$ (for the $\lingate$ types, the row of plaintexts and the level-$l$ pool, by \eqref{eq:wired-lin}), so that the conditions read $\vV[g] = F_{\sfT,l}(\inof_g(\vV), \vw_g)$ and $H_{\sfT,l}(\inof_g(\vV), \vV[g], \vw_g) = \0$, i.e., the two arithmetic checks of \eqref{eq:gate-check}.
At a padding position of $\sfT$, both sides vanish: $\vV_\sfT$ and $\vw_\sfT$ by hypothesis, and the wired checks because $\vV_\sfT$ and $\vw_\sfT$ vanish there (Section~\ref{sec:wired}).
\end{proof}

\headingb{Proof of Theorem~\ref{thm:constraint-system}.}\label{app:proof-thm-cs}
The proof uses Lemma~\ref{lemma:wired}, which characterizes the execution traces of a circuit as the laid-out pairs satisfying its wired relations and the range conditions.
\begin{proof}
($\Rightarrow$) Let $(\ind_\fhecirc; \stm; \wit) \in \relckt$, $\bar\vV$ the wire values of step (ii) and $(\vV', \vw')$ the pair obtained from $(\bar\vV, \vw)$ by setting its padding positions to zero; it carries the inputs by step (i).
The wired relations of all the types (the conditions of that lemma) hold for $(\vV', \vw')$: at the entry of a gate they read only existing wires and the digits of that gate, on which $(\vV', \vw')$ agrees with $(\bar\vV, \vw)$, and for $(\bar\vV, \vw)$ they hold by step (ii) for the types other than rescaling and by the vanishing of the first three components of \eqref{eq:circuit-C} for the rest; at the padding positions both sides vanish.
\eqref{eq:exec-range} holds for $\vw'$ since it holds for $\vw$ and a zero entry satisfies it.
Hence $(\vV', \vw')$ is an execution trace by the lemma, with output $\outof(\vV') = \outof(\bar\vV) = \vcout$ by the last component of \eqref{eq:circuit-C}.
($\Leftarrow$) Let $(\vV, \vw)$ be an execution trace with $\outof(\vV) = \vcout$, laid out with zeros at the padding positions, and let $\vV_{\rs}$ be its subvector on the rescaling gates.
By the lemma it satisfies the wired relations of all the types and \eqref{eq:exec-range}.
The wire values $\bar\vV$ of step (ii) equal $\vV$: they agree on $\vV_{\sfpt}$, $\vV_{\sfct}$, $\vV_{\rs}$ by step (i) and, by induction along $\prec$, on every $\vV_\sfT$, since $F^{\wdec}_\sfT$ applied to the parts of $\vV$ that it reads gives $\vV_\sfT$ by the wired relations.
Hence every condition of \eqref{eq:rel-circuit} holds.
\end{proof}
{\em Remarks.}
No condition forces the padding positions of $\vV_{\rs}$ and $\vw$ to be zero: they are never selected and the unused digit positions have zero coefficients.
As the proof shows, the pair $(\bar\vV, \vw)$ of step (ii), with its padding positions set to zero, is an execution trace: an extractor that recovers $\vV_{\rs}$ and $\vw$ thus recovers the whole trace, and the fact that every wire carries elements of the ideal of its level is a consequence of the constraints, not a constraint.
All the vectors of a statement are committed for generality (e.g., weights that the client does not hold); public inputs or outputs are the case in which the verifier evaluates the oracle itself.

\subsection{Additional Details and Proofs for Section \ref{sec:homhash}}

\subsubsection{The PIOP $\piophash$ as a figure}\label{app:piop-hash-figure}
We give a compact description of the PIOP $\piophash$ in Figure \ref{fig:piop-hash}.

\begin{Boxfig}[H]{The PIOP $\piophash$ for the unpacked vCKKS relation $\relhash_{\mathsf{vCKKS}}$.}{piop-hash}{\underline{PIOP $\piophash$ for $\relhash_{\mathsf{vCKKS}}$}}
\textbf{Index:} $\ind^{\Hq}$, the unpacked index of $\relckt$.\\
\textbf{Statement:} unpacked oracles $\ora{\upkmpt}, \ora{\upkcin}, \ora{\upkcout}, \ora{\upk{V}_{\rs}}, \ora{\upk{w}}$.
\begin{enumerate}[leftmargin=*]
\item $\iopP$ applies $\pack$ on the statement's polynomials, defines $\vmpt, \vcin, \vcout, \vV_{\rs}, \vw$ as the corresponding vectors over $\Rq$, and computes $\vq$ such that $\cscirc^{\ZZ_q[Y]}(\ind; \vmpt, \vcin, \vcout, \vV_{\rs}, \vw)=\vq \cdot (Y^N + 1)$; then sends the unpacked oracle $\ora{\upk{q}} = \ora{\unpack(\tilde q)}$.
\item $\iopV$ samples a hash key $\alpha \sample \Esetd^{*}$ and sends it to $\iopP$.
\item $\iopP$ and $\iopV$ run $\hpiopckks$ for $\hrelhash$ with index $(\alpha, \hh_\alpha(\ind))$ and statement
$(\ora{\hsh{\upkmpt}}, \ora{\hsh{\upkcin}}, \ora{\hsh{\upkcout}}, \ora{\hsh{\upk{V}_{\rs}}}, \ora{\hsh{\upk{w}}}, \ora{\hsh{\upk{q}}})$ consisting of virtual hashed oracles, each being $\ora{\hsh{\upk{v}}} = \ora{\hhmle_\alpha(\upk{v})}$: each query of $\iopV$ to one of them is turned into one query of the corresponding oracle by Lemma~\ref{lemma:virtual-hashed-oracle}.
\item $\iopP$ and $\iopV$ run $\pioprange^{\Hq}$ on $(\wrad, \ora{\upk{w}_{\ks}})$ and $(\urs{l}, \ora{\upk{w}_{\rs,l}})$, $l \in [L-1]$.
\end{enumerate}
$\iopV$ accepts if and only if all the sub-protocols accept.
\end{Boxfig}

\subsubsection{The Equations and PIOPs of Section~\ref{sec:proving-cs}}\label{app:equations}
This appendix completes Section~\ref{sec:proving-cs}: the conventions on the oracles, the constant and wiring predicates in their hypercube form, the PIOP of a single equation (Lemma~\ref{lemma:layer-piop}), the equations and PIOPs of every relation of $\relckt$ (Lemma~\ref{lemma:layer-eqs}) and the proof of Proposition~\ref{prop:piop-vckks}.
We state the equations for the relations of $\relckt$, over $\Rq$; $\hpiopckks$ runs the same PIOPs over $\Hq$ on the hashed vectors, with the two changes described at the end of this appendix.

\headingb{Conventions.}
As in Section~\ref{sec:layout}, the entry $(l,s)$ of a vector of $\Rq^{\Gsz}$ is the point $(\tobin(l), \tobin(s))$ of the hypercube and the component is the suffix of the index: $\tilde V_\sfT(\vec Z, \vec C)$ with $\vec Z = (\vec Z_{lvl}, \vec Z_{pos})$ and $\vec C$ one bit, written $B$, for pairs and two bits for triples (whose fourth value is a zero entry).
The witness is one oracle $\ora{\tilde w}$ with the parts $\tilde w_{\ks}(\vec Z, \vec H)$, $\vec H$ the $\ceil{\log_2 \ndig{\max}}$ digit bits, and $\tilde w_{\rs}(\vec Z, B)$; the plaintexts have the MLE $\tvmpt(\vec K)$, $\vec K$ the $\ceil{\log_2 n_p}$ bits of a plaintext wire, the inputs $\tvcin(\vec X_{pos}, B)$ and the outputs, laid out as $n_o$ triples, $\tvcout(\vec J, \vec C)$.
When a sum runs over more bits than an oracle has, the oracle is extended by zeros (a factor $\eq(\cdot, 0)$ on the extra, most significant bits), which we omit.

{\em Level copy and constant predicates.}
In every equation, the free level variables $\vec Z_{lvl}$ appear only in closed-form {\em level predicates} of $(\vec Z_{lvl}, \vec x_{lvl})$, where $\vec x_{lvl}$ is the summed copy of the level, or in a single oracle read at $\vec Z$ (key switching); every other factor reads the level from $\vec x_{lvl}$, so that the right-hand side is multilinear in the free variables.
The level predicates are $\eq(\vec Z_{lvl}, \vec x_{lvl})$ and the constant predicates $\tilde c^{*}(\vec Z_{lvl}, \vec X_{lvl}) = \sum_{l} c_l \, \eq(\vec Z_{lvl}, \tobin(l)) \, \eq(\vec X_{lvl}, \tobin(l))$, over the levels where $c_l$ is defined: $\tvers$, $\tvrsc$ for $\zdrop{l}$, $\rsc{l}$, and $\tvrscP$, $\tversP$ for the products $\rsc{l} \Pmul{l}$, $\zdrop{l} \Pmul{l}$ (a product of two constants of a level is one constant, which keeps the equations multilinear); for key switching, $\tveks(\vec Z_{lvl}, \vec X_{lvl}, \vec H)$ and $\tvevk[b](\vec Z_{lvl}, \vec X_{lvl}, \vec H)$ take the digit position as a variable: they sum over the levels $l \le L-2$ and the positions $h < \ndig{l}$ the coefficients $\gad{l}[h]$, resp.\ $\evk_{l,b}[h]$, with the additional factor $\eq(\vec H, \tobin(h))$; and $\tvzl(\vec X_{lvl}) \defeq \sum_{l < L} \lvl{l} \, \eq(\vec X_{lvl}, \tobin(l))$, read from the level copy alone.
The MLE of a constant vector is $\sum_{\vec x_{lvl}} \tilde c^{*}(\vec Z_{lvl}, \vec x_{lvl})$, so the oracles of the indices to the constant vectors are public; the level copy costs $\delta$ rounds per sumcheck.

{\em Pools.}
A pool with several pieces is one virtual oracle, joined by {\em part bits}, one query to which is one query per piece:
\begin{equation}\label{eq:pool-parts}
\begin{gathered}
	\tilde V_{\pool_{\rs}}(G, \vec Z, B) \defeq (1-G) \, \tilde V_{\linct}(\vec Z, B) + G \, \tilde V_{\links}(\vec Z, B) , \\
	\tilde V_{\pool_{out}}(\vec G, \vec Z, \vec C) \defeq {\textstyle\sum_{t \in [3]}} \eq(\vec G, \tobin(t)) \, \tilde V_{\sfT_t}(\vec Z, \vec C) ,
\end{gathered}
\end{equation}
with $(\sfT_0, \sfT_1, \sfT_2) = (\linct, \hescale, \linthree)$ and the pairs zero-extended to triples.
For $\linct$, whose pool at level $l$ is read as the $\nin_{\linct,l}$ tuples of $\vcin$ ($l = 0$) or of $\vV_{\rs,l-1}$, the pieces are joined by the level, through the layout predicate $\mathsf{next}(\vec X_{lvl}, \vec X'_{lvl}) \defeq \sum_{l=1}^{L-1} \eq(\vec X_{lvl}, \tobin(l)) \, \eq(\vec X'_{lvl}, \tobin(l-1))$:
\begin{multline}\label{eq:pool-linct}
	\tilde V_{\sfct|\rs}(\vec X_{lvl}, \vec X_{pos}, B) \defeq \eq(\vec X_{lvl}, 0) \, \tvcin(\vec X_{pos}, B) \\
	+ \textstyle\sum_{\vec x\,'_{lvl}} \mathsf{next}(\vec X_{lvl}, \vec x\,'_{lvl}) \, \tilde V_{\rs}(\vec x\,'_{lvl}, \vec X_{pos}, B) ,
\end{multline}
whose inner sum joins the sumcheck in which $\tilde V_{\sfct|\rs}$ appears.

{\em Level-local predicates.}
By rules (b) and (f), the inputs of a $\premult$ or $\hescale$ gate lie in the level of the gate, so their wiring is encoded with positions only: $\lwiring_{\premult}(\vec Z, \vec X_{pos}, \vec Y_{pos})$ (value $1$ at $(\vec z, \vec x_{pos}, \vec y_{pos})$ iff the gate $\vec z$ has the wires $(\vec z_{lvl}, \vec x_{pos})$, $(\vec z_{lvl}, \vec y_{pos})$ of $\vV_{\linct}$ as inputs) and $\lwiring_{\rs}(\vec Z, G, \vec X_{pos})$ (the wire $(\vec z_{lvl}, \vec x_{pos})$ of the piece $g$), with $\delta + 3\mu$ and $\delta + 2\mu + 1$ variables and one nonzero per gate, so that $\wiring_{\premult}(\vec z, \vec x, \vec y) = [\vec x_{lvl} = \vec y_{lvl} = \vec z_{lvl}] \cdot \lwiring_{\premult}(\vec z, \vec x_{pos}, \vec y_{pos})$.
The index oracles of $\premult$ and $\hescale$ are these polynomials; identity wiring gives them closed forms, e.g., $\prod_{r \in [\mu]} (Z_{pos,r} X_{pos,r} Y_{pos,r} + (1 - Z_{pos,r})(1 - X_{pos,r})(1 - Y_{pos,r}))$, the MLE of $[\vec z_{pos} = \vec x_{pos} = \vec y_{pos}]$, for a block of squares (restricted to its positions), under which the sum over $\vec y_{pos}$ of the equation of $\premult$ collapses.

\headingb{Identity test and sumcheck.}
Each equation has the form $\tilde v_\ell(\vec Z) = \sum_{\vec x \in \bin^{m}} G(\vec Z, \vec x)$, with $n$ free variables, the {\em left-hand side} $\tilde v_\ell$ an oracle of the statement (or $0$, for a side check) and $G$ a virtual oracle over the oracles of the index and of the statement and closed-form predicates, of degree at most $d$ in each summed variable. It is proven by an identity test at a random point followed by a sumcheck: $\iopV$ samples $\vec\rho \sample \Esetd^{n}$ and queries $y \defeq \tilde v_\ell(\vec\rho)$ (or the protocol starts from a claim $(\vec\rho, y)$ on $\tilde v_\ell$), the parties run $\piopsum$ on $y = \sum_{\vec x} G(\vec\rho, \vec x)$, and $\iopV$ checks its last message by evaluating $G$ at $(\vec\rho, \vec r)$, $\vec r$ the point of the sumcheck, with one query to each oracle that $G$ reads (the {\em final claims}).
Two identities with the same free variables, $\tilde v_\ell = \sum_{\vec x} G$ and $0 = \sum_{\vec x} G'$, are proven by one sumcheck on $\theta_1 \, y = \sum_{\vec x} (\theta_1 \, G + \theta_2 \, G')(\vec\rho, \vec x)$ for $\theta_1, \theta_2 \sample \Esetd$.
\begin{lemma}[Identity test and sumcheck]\label{lemma:layer-piop}
The protocol is a PIOP for the relation defined by the identity, with perfect completeness and RBR-soundness error $\max\{n, d\}/|\Esetd|$ ($\max\{n+1, d\}/|\Esetd|$ for two identities combined), and it is RBR-knowledge-sound with the same error when the witness consists of the polynomials of the oracles of its statement. It reads $\tilde v_\ell$ once, at $\vec\rho$, and never again.
\end{lemma}
\begin{proof}
Completeness is that of the sumcheck.
Let the state be $1$ if and only if the identity holds (before $\vec\rho$ is sampled) and, afterwards, the current claim is true: $y = \sum_{\vec x} G(\vec\rho, \vec x)$ after the first round, the reduced claim of the sumcheck after each of its rounds.
If the identity does not hold, $\tilde v_\ell(\vec Z) - \sum_{\vec x} G(\vec Z, \vec x)$ is a nonzero multilinear polynomial in $n$ variables, which vanishes at $\vec\rho$ with probability at most $n/|\Esetd|$ (Lemma~\ref{lemma:generalizedSZ}); for two identities, $\theta_1$ times the first residual plus $\theta_2$ times the second is a nonzero polynomial of total degree $\le n+1$ in $(\vec Z, \theta_1, \theta_2)$.
A false sum claim becomes true in one round of the sumcheck with probability at most $d/|\Esetd|$, and a false claim on a complete transcript is rejected by the final check unless a final claim is false, which its query catches.
RBR knowledge follows by Lemma~\ref{lemma:RBRsound2RBRksound}.
\end{proof}
The prover costs, with the sparse-dense sumcheck of~\cite{AC:CCCFGS26}, a number of ring operations linear in the nonzeros of the wiring predicate plus the sizes of the dense oracles read by $G$; the verifier $\bigO{d m}$ operations plus the closed forms.

\headingb{Linear operations.}
For $\sfT \in \lintypes$, the plaintext matrix $\vM_\sfT \in \Rq^{\Gsz \cdot 2^{J_\sfT}}$, with $J_\sfT \defeq \max\{ \mu, \ceil{\log_2(\nin_{\sfT,\max} + 1)} \}$, is the vector of the selected plaintexts $\inof_\sfT(\vV_{\sfpt})$ indexed by the entries $(l,s)$ (the rows) and the columns $j \in [2^{J_\sfT}]$: $M_{\sfT,l}[s,j]$ for $j < \nin_{\sfT,l}$, $b_{\sfT,l}[s]$ for $j = \nin_{\sfT,\max}$ and $0$ otherwise; its MLE $\tilde M_\sfT(\vec Z, \vec X_{pos})$, with $\vec Z = (\vec Z_{lvl}, \vec Z_{row})$ and the column $\vec X_{pos}$ a position in the pool, satisfies the matrix sum~\eqref{eq:matrix-sum}.
A linear operation embeds its vector by $\lvl{l}$ \eqref{eq:lin-def}; we absorb the vector into the matrix-vector product by appending to the tuples of each level the {\em constant tuple} $(\lvl{l}, 0, \dots)$, at the position $\nin_{\sfT,\max}$ of the column of the vector: with $\tilde V_{\pool}$ the pool oracle of $\sfT$ ($\tilde V_{\sfct|\rs}$, $\tilde V_{\premult}$ or $\tilde V_{\ks}$), the augmented pool of \eqref{eq:layer-lin} is the virtual oracle
\begin{multline}\label{eq:pool-aug}
	\tilde V^{+}_{\pool}(\vec X_{lvl}, \vec X_{pos}, \vec C) \defeq \mathsf{last}(\vec X_{pos}) \, \eq(\vec C, 0) \, \tvzl(\vec X_{lvl}) \\
	+ \big( 1 - \mathsf{last}(\vec X_{pos}) \big) \, \tilde V_{\pool}(\vec X_{lvl}, \vec X_{pos}, \vec C) ,
\end{multline}
with $\mathsf{last}(\vec X_{pos}) \defeq \eq(\vec X_{pos}, \tobin(\nin_{\sfT,\max}))$, on $J_\sfT$ position bits (the first factor is needed since the padding of a committed or implicit pool is not forced to zero; $J_\sfT \ge \mu$ keeps the final claim on the pool at a fully random point).
The equation of the type is the matrix-vector product
\begin{multline}\label{eq:layer-lin}
	\tilde V_\sfT(\vec Z, \vec C) = \sum_{\vec x_{lvl}, \vec x_{pos}} \eq(\vec Z_{lvl}, \vec x_{lvl}) \\
	\cdot \tilde M_\sfT\big( (\vec x_{lvl}, \vec Z_{pos}), \vec x_{pos} \big) \cdot \tilde V^{+}_{\pool}(\vec x_{lvl}, \vec x_{pos}, \vec C) ,
\end{multline}
where
\begin{equation}\label{eq:matrix-sum}
	\tilde M_\sfT(\vec Z, \vec X_{pos}) = \sum_{\vec k} \wiring_\sfT(\vec Z, \vec X_{pos}, \vec k) \cdot \tvmpt(\vec k)
\end{equation}
is the MLE of the plaintext matrix (the {\em matrix sum}).
In \eqref{eq:layer-lin} the sum runs over $\vec x_{lvl} \in \bin^{\delta}$ and $\vec x_{pos} \in \bin^{J_\sfT}$ (and $\vec x\,'_{lvl}$ inside $\tilde V_{\sfct|\rs}$): on the hypercube, at the entry $(l,s)$ and the component $c$, it is the inner product of the row $s$ of $(M_{\sfT,l} \mid b_{\sfT,l})$ with the component $c$ of the augmented pool of level $l$, i.e., \eqref{eq:wired-lin}.
The PIOP $\piopF{\sfT}$ (Figure~\ref{fig:piop-lin}) proves it in two steps: the matrix-vector sumcheck of~\cite{C:Thaler13} on the implicit oracle $\tilde M_\sfT$, ending with the prover's claim $y_M = \tilde M_\sfT(\vec r_{lvl}, \vec\rho_{row}, \vec r_{pos})$; then the sumcheck of the matrix sum~\eqref{eq:matrix-sum}, which reduces $y_M$ to one claim on $\tvmpt$ and one evaluation of $\wiring_\sfT$.
The prover costs $\bigO{\mathrm{nnz}(\wiring_\sfT) + |\tilde V_{\pool}| + n_p}$ ring operations, linear in the nonzeros of the matrices.
For a block in matrix form, $\wiring_\sfT$ has the closed form $\eq(\vec K, (\mathit{off}_{\sfT,l}, \vec Z_{row}, \vec X_{pos}))$ on its entries (restricted to its rows and columns; $\mathit{off}_{\sfT,l}$ the leading bits of the sub-cube of $\vV_{\sfpt}$ holding its plaintexts), the sum over $\vec k$ collapses, $\tilde M_\sfT$ is a partial evaluation of $\tvmpt$, and steps 4--5 disappear: $y_M$ is checked by one claim on $\tvmpt$ per block, with no commitment to $\wiring_\sfT$.

\begin{Boxfig}[t]{The PIOP of the wired relation of a type $\sfT \in \lintypes$: the matrix-vector sumcheck (steps 2--3) and the matrix sumcheck (steps 4--5).}{piop-lin}{\underline{PIOP $\piopF{\sfT}$ for $\relF{\sfT}$, $\sfT \in \{\linct, \linthree, \links\}$}}
\textit{Index:} $\ora{\widetilde{\wiring}_\sfT}$ (committed or closed form); $\tvzl$ (closed form). \\
\textit{Statement:} $\ora{\tvmpt}$, $\ora{\tilde V_\sfT}$ and the pool ($\ora{\tvcin}$, $\ora{\tilde V_{\rs}}$ joined as $\tilde V_{\sfct|\rs}$ for $\linct$; $\ora{\tilde V_{\premult}}$ for $\linthree$; $\ora{\tilde V_{\ks}}$ for $\links$). \textit{Implicit:} $\tilde M_\sfT$, computed by $\iopP$.
\begin{enumerate}[leftmargin=*, label=\arabic*.]
	\item On input a claim $(\vec\rho, y)$ on $\ora{\tilde V_\sfT}$, or else $\iopV$ samples $\vec\rho \sample \Esetd^{\delta + \mu + \ceil{\log_2 \beta_\sfT}}$ and queries $y \defeq \tilde V_\sfT(\vec\rho)$; $\vec\rho = (\vec\rho_{lvl}, \vec\rho_{row}, \vec\rho_c)$.
	\item $\iopP$ and $\iopV$ run $\piopsum$ on \eqref{eq:layer-lin} at $(\vec Z, \vec C) = \vec\rho$, over $\vec x_{lvl}$, $\vec x_{pos}$ (and $\vec x\,'_{lvl}$ for $\linct$); let $\vec r = (\vec r_{lvl}, \vec r_{pos}, \vec r\,'_{lvl})$ be its point.
	\item $\iopP$ sends $y_M \defeq \tilde M_\sfT(\vec r_{lvl}, \vec\rho_{row}, \vec r_{pos})$. $\iopV$ computes $\eq(\vec\rho_{lvl}, \vec r_{lvl})$ and the closed forms of \eqref{eq:pool-aug} (and of \eqref{eq:pool-linct}) at $(\vec r_{lvl}, \vec r_{pos}, \vec\rho_c)$, queries the pool there ($\ora{\tvcin}$ at $(\vec r_{pos}, \vec\rho_c)$ and $\ora{\tilde V_{\rs}}$ at $(\vec r\,'_{lvl}, \vec r_{pos}, \vec\rho_c)$ for $\linct$), and checks the last message of $\piopsum$ against the summand computed from these values and $y_M$.
	\item $\iopP$ and $\iopV$ run $\piopsum$ on $y_M = \sum_{\vec k} \wiring_\sfT((\vec r_{lvl}, \vec\rho_{row}), \vec r_{pos}, \vec k) \cdot \tvmpt(\vec k)$, the matrix sum~\eqref{eq:matrix-sum}; let $\vec r_k$ be its point.
	\item $\iopV$ queries $\ora{\widetilde{\wiring}_\sfT}$ at $(\vec r_{lvl}, \vec\rho_{row}, \vec r_{pos}, \vec r_k)$ and $\ora{\tvmpt}$ at $\vec r_k$, and checks the last message of $\piopsum$ against their product.
\end{enumerate}
\end{Boxfig}

\headingb{Rescaling.}
The wired relations of rescaling, on $(\vV[\pool_{\rs}], \vV_{\rs}, \vw_{\rs})$ with $\vV[\pool_{\rs}] = (\vV_{\linct}, \vV_{\links})$, say that every entry of $\vV_{\rs}$ is the rescaling, with the remainders at that entry, of the pair selected by $\lwiring_{\rs}$ at the same level, and that the remainders satisfy the congruences of the dropped primes; here the left-hand side $\vV_{\rs}$ is committed.
With the pool $\tilde V_{\pool_{\rs}}$ and the product predicates, the two equations are
\begin{equation}\label{eq:layer-rs}
\begin{aligned}
	\tilde V_{\rs}(\vec Z, B) & = \textstyle\sum_{\vec x_{lvl}} \Big( \tvrscP(\vec Z_{lvl}, \vec x_{lvl}) \, \mathsf{sel}(\vec x_{lvl}, \vec Z_{pos}, B) \\
	& \hspace{4em} - \tvrsc(\vec Z_{lvl}, \vec x_{lvl}) \, \tilde w_{\rs}(\vec x_{lvl}, \vec Z_{pos}, B) \Big) , \\
	0 & = \textstyle\sum_{\vec x_{lvl}} \Big( \tversP(\vec Z_{lvl}, \vec x_{lvl}) \, \mathsf{sel}(\vec x_{lvl}, \vec Z_{pos}, B) \\
	& \hspace{4em} - \tvers(\vec Z_{lvl}, \vec x_{lvl}) \, \tilde w_{\rs}(\vec x_{lvl}, \vec Z_{pos}, B) \Big) ,
\end{aligned}
\end{equation}
where $\mathsf{sel}$ is the selected pair,
\[
\begin{split}
	\mathsf{sel}(\vec x_{lvl}, \vec Z_{pos}, B) \defeq \textstyle\sum_{g, \vec x_{pos}} & \lwiring_{\rs}\big( (\vec x_{lvl}, \vec Z_{pos}), g, \vec x_{pos} \big) \\
	& \cdot \tilde V_{\pool_{\rs}}(g, \vec x_{lvl}, \vec x_{pos}, B) ,
\end{split}
\]
over $\vec x_{lvl} \in \bin^{\delta}$, $g \in \bin$ and $\vec x_{pos} \in \bin^{\mu}$: at an entry of level $l \le L-2$, $\mathsf{sel}$ is the component $b$ of the selected pair $c_b$, and the equations read $\rsc{l} (\Pmul{l} c_b - r_b)$ and $\zdrop{l} (\Pmul{l} c_b - r_b)$, i.e., $F^{\wdec}_{\rs}$ and $H^{\wdec}_{\rs}$ \eqref{eq:wired-check}; at the level $L-1$ both sides vanish.
The two equations share their sums, so $\piopF{\rs}$ with $\piopH{\rs}$ proves them by one sumcheck on their random linear combination: $\iopV$ samples $\vec\rho \sample \Esetd^{\delta + \mu + 1}$ and $\theta_1, \theta_2 \sample \Esetd$, queries $y \defeq \tilde V_{\rs}(\vec\rho)$, and the sumcheck over $(\vec x_{lvl}, g, \vec x_{pos})$, of $\delta + 1 + \mu$ rounds and degree $3$, ends with one claim on each of $\tilde V_{\linct}$, $\tilde V_{\links}$ and $\tilde w$ and one evaluation of $\lwiring_{\rs}$, the constant predicates being computed by $\iopV$ at $(\vec\rho_{lvl}, \vec r_{lvl})$.
The committed $\tilde V_{\rs}$ is read once, and no range check is run on it.

\headingb{Pre-multiplication.}
The wired relation of $\premult$ on $(\vV_{\linct}, \vV_{\premult})$ says that every entry of $\vV_{\premult}$ is the pre-multiplication of the two inputs that $\lwiring_{\premult}$ selects in $\vV_{\linct}$ at the same level: the coordinate $c$ of the gate is the sum of the products of the coordinates $b, b'$ of its inputs with $b + b' = c$.
With the closed-form {\em product predicate}
\begin{multline}\label{eq:prod-predicate}
	\mathsf{prod}(\vec C, B, B') \defeq \eq(\vec C, \tobin(0)) \, (1-B)(1-B') \\
	+ \eq(\vec C, \tobin(1)) \, (B + B' - 2 B B') \\
	+ \eq(\vec C, \tobin(2)) \, B B' ,
\end{multline}
the MLE of $[c = b + b']$, the equation of $\premult$ is the layer equation of GKR,
\begin{multline}\label{eq:layer-premult}
	\tilde V_{\premult}(\vec Z, \vec C) = \sum_{\vec x_{lvl}, \vec x_{pos}, b, \vec y_{pos}, b'} \eq(\vec Z_{lvl}, \vec x_{lvl}) \\
	\cdot \lwiring_{\premult}\big( (\vec x_{lvl}, \vec Z_{pos}), \vec x_{pos}, \vec y_{pos} \big) \cdot \mathsf{prod}(\vec C, b, b') \\
	\cdot \tilde V_{\linct}(\vec x_{lvl}, \vec x_{pos}, b) \cdot \tilde V_{\linct}(\vec x_{lvl}, \vec y_{pos}, b') ,
\end{multline}
over $\vec x_{lvl} \in \bin^{\delta}$, $\vec x_{pos}, \vec y_{pos} \in \bin^{\mu}$ and $b, b' \in \bin$.
$\piopF{\premult}$: on a claim $(\vec\rho, y)$ on $\tilde V_{\premult}$ (or $\iopV$ samples $\vec\rho \sample \Esetd^{\delta + \mu + 2}$ and queries it), $\iopP$ and $\iopV$ run $\piopsum$ on \eqref{eq:layer-premult} at $\vec\rho$, with $\delta + 2\mu + 2$ rounds and degree at most $4$; at its point $\vec r = (\vec r_{lvl}, \vec r_x, r_b, \vec r_y, r_{b'})$, $\iopV$ computes $\eq(\vec\rho_{lvl}, \vec r_{lvl})$ and $\mathsf{prod}(\vec\rho_c, r_b, r_{b'})$, queries $\ora{\widetilde{\lwiring}_{\premult}}$ at $(\vec r_{lvl}, \vec\rho_{pos}, \vec r_x, \vec r_y)$ and $\ora{\tilde V_{\linct}}$ at $(\vec r_{lvl}, \vec r_x, r_b)$ and $(\vec r_{lvl}, \vec r_y, r_{b'})$, and checks the last message.
The prover costs $\bigO{\sum_l n_{\premult,l} + |\vV_{\linct}|}$ ring operations~\cite{C:XZZPS19}; for a block of squares the closed form above removes the sum over $\vec y_{pos}$ ($\delta + \mu + 2$ rounds, two claims on $\tilde V_{\linct}$ at the same entry).

\headingb{Key switching.}
The wired relations of key switching on $(\vV_{\linthree}, \vV_{\ks}, \vw_{\ks})$ (rule (d)) say that every entry of $\vV_{\ks}$ is the key switching of the triple of $\vV_{\linthree}$ at the same entry with the digits at that entry, which recompose its third component.
The triples of $\vV_{\linthree}$ at the level $L-1$ are not key-switched, and the layout predicate $\mathsf{ks}(\vec Z_{lvl}, \vec X_{lvl}) \defeq \sum_{l=0}^{L-2} \eq(\vec Z_{lvl}, \tobin(l)) \, \eq(\vec X_{lvl}, \tobin(l))$ excludes them, keeping the equations multilinear in $\vec Z$.
With $\tvevk(\vec Z_{lvl}, \vec X_{lvl}, \vec H, B) \defeq (1-B) \, \tvevk[0](\vec Z_{lvl}, \vec X_{lvl}, \vec H) + B \, \tvevk[1](\vec Z_{lvl}, \vec X_{lvl}, \vec H)$,
\begin{align}
	\tilde V_{\ks}(\vec Z, B) & = \sum_{\vec x_{lvl}} \mathsf{ks}(\vec Z_{lvl}, \vec x_{lvl}) \, \tilde V_{\linthree}(\vec x_{lvl}, \vec Z_{pos}, B) \nonumber \\
	& \ + \sum_{\vec x_{lvl}, \vec h} \tvevk(\vec Z_{lvl}, \vec x_{lvl}, \vec h, B) \nonumber \\
	& \hspace{4em} \cdot \tilde w_{\ks}(\vec x_{lvl}, \vec Z_{pos}, \vec h) , \label{eq:layer-ks} \\
	0 & = \sum_{\vec x_{lvl}} \mathsf{ks}(\vec Z_{lvl}, \vec x_{lvl}) \, \tilde V_{\linthree}(\vec x_{lvl}, \vec Z_{pos}, \tobin(2)) \nonumber \\
	& \ - \sum_{\vec x_{lvl}, \vec h} \tveks(\vec Z_{lvl}, \vec x_{lvl}, \vec h) \, \tilde w_{\ks}(\vec x_{lvl}, \vec Z_{pos}, \vec h) , \label{eq:layer-ks-side}
\end{align}
over $\vec x_{lvl} \in \bin^{\delta}$ and the digit bits $\vec h$: at an entry of level $l \le L-2$ the sums are $\langle \evk_{l,b}, \vw \rangle$ and $\langle \gad{l}, \vw \rangle$, since the constant predicates vanish at the positions $h \ge \ndig{l}$, i.e., \eqref{eq:wired-check}; at the level $L-1$ both sides vanish, since $\mathsf{ks}$ and the constant predicates vanish there.
$\piopF{\ks}$ with $\piopH{\ks}$: on a claim $(\vec\rho, y)$ on $\tilde V_{\ks}$, $\iopV$ samples $\theta_1, \theta_2 \sample \Esetd$; $\iopP$ and $\iopV$ run $\piopsum$ on $\theta_1 y = \sum_{\vec x_{lvl}, \vec h} \big[ \eq(\vec h, \vec 0) \, \mathsf{ks}(\vec\rho_{lvl}, \vec x_{lvl}) \, ( \theta_1 \, \tilde V_{\linthree}(\vec x_{lvl}, \vec\rho_{pos}, \rho_b) + \theta_2 \, \tilde V_{\linthree}(\vec x_{lvl}, \vec\rho_{pos}, \tobin(2)) ) + ( \theta_1 \, \tvevk(\vec\rho_{lvl}, \vec x_{lvl}, \vec h, \rho_b) - \theta_2 \, \tveks(\vec\rho_{lvl}, \vec x_{lvl}, \vec h) ) \, \tilde w_{\ks}(\vec x_{lvl}, \vec\rho_{pos}, \vec h) \big]$, with $\delta + \ceil{\log_2 \ndig{\max}}$ rounds and degree $2$; at its point $\vec r = (\vec r_{lvl}, \vec r_h)$, $\iopV$ computes $\mathsf{ks}$ and the constant predicates, queries $\ora{\tilde w_{\ks}}$ at $(\vec r_{lvl}, \vec\rho_{pos}, \vec r_h)$ and $\ora{\tilde V_{\linthree}}$ at $(\vec r_{lvl}, \vec\rho_{pos}, \rho_b)$ and $(\vec r_{lvl}, \vec\rho_{pos}, \tobin(2))$, and checks the last message.
The prover costs $\bigO{|\vV_{\linthree}| + |\vw_{\ks}|}$ ring operations, and the $3 n_\times$ ring elements feeding the key switching gates of a circuit with $n_\times$ multiplications never appear in a wiring predicate.

\headingb{Output selection.}
The output selection $\outof(\vV) = \vcout$ says that every output is the pair selected by $\wiring_{out}$ in $\vV_{\linct}$ or $\vV_{\rs}$, or the triple selected in $\vV_{\linthree}$ (rule (g)); with the three-piece pool of \eqref{eq:pool-parts},
\begin{multline}\label{eq:layer-out}
	\tvcout(\vec J, \vec C) = \sum_{\vec g, \vec x_{lvl}, \vec x_{pos}} \wiring_{out}(\vec J, \vec g, \vec x_{lvl}, \vec x_{pos}) \\
	\cdot \tilde V_{\pool_{out}}(\vec g, \vec x_{lvl}, \vec x_{pos}, \vec C) ,
\end{multline}
with $\vec J$ over the $\ceil{\log_2 n_o}$ bits of an output and no level copy (the outputs have no level; the predicate carries all the variables of a wire).
$\piopout$: $\iopV$ samples $\vec\rho = (\vec\rho_j, \vec\rho_c) \sample \Esetd^{\ceil{\log_2 n_o} + 2}$ and reads $y \defeq \tvcout(\vec\rho)$; the sumcheck over $(\vec g, \vec x_{lvl}, \vec x_{pos})$ has $2 + \delta + \mu$ rounds and degree $2$, and ends with one evaluation of $\wiring_{out}$ and one claim on each piece.
$\wiring_{out}$ has $n_o$ nonzeros and a closed form when, e.g., the outputs are the rescalings of level $L-2$ in order, $[\vec J < n_o] \cdot \eq(\vec G, \tobin(1)) \cdot \eq(\vec X_{lvl}, \tobin(L-2)) \cdot \eq(\vec J, \vec X_{pos})$, or the $\linthree$ triples of level $L-1$ in order, $[\vec J < n_o] \cdot \eq(\vec G, \tobin(2)) \cdot \eq(\vec X_{lvl}, \tobin(L-1)) \cdot \eq(\vec J, \vec X_{pos})$.

\begin{lemma}[Equations of the sub-relations]\label{lemma:layer-eqs}
Let $\ind_\sfT$ be the index of the wired relations of a type $\sfT$ for a circuit and let the vectors of the statements be laid out as in Section~\ref{sec:layout}, with the names of Lemma~\ref{lemma:wired}. Then (i) $(\ind_\sfT; (\vV_{\sfpt}, \vV[\pool_\sfT], \vV_\sfT)) \in \relF{\sfT}$, for $\sfT \in \lintypes$, if and only if \eqref{eq:layer-lin} holds as an identity of polynomials with $\tilde M_\sfT$ the MLE of $\inof_\sfT(\vV_{\sfpt})$, and, for every polynomial $\tilde M$ in $(\vec Z, \vec X_{pos})$, $\tilde M = \tilde M_\sfT$ if and only if the matrix sum~\eqref{eq:matrix-sum} holds for $\tilde M$; (ii) membership in $\relF{\premult}$, $\relF{\ks}$, $\relH{\ks}$, $\relF{\rs}$ and $\relH{\rs}$ is equivalent to \eqref{eq:layer-premult}, \eqref{eq:layer-ks}, \eqref{eq:layer-ks-side}, the first and the second equation of \eqref{eq:layer-rs}, respectively, as identities of polynomials; (iii) $\outof(\vV) = \vcout$ (padded to $2^{\ceil{\log_2 n_o}}$ entries) if and only if \eqref{eq:layer-out} holds.
\end{lemma}
\begin{proof}
Both sides of each equation are multilinear in the free variables (the left-hand side is an MLE, the right-hand side by the level copy; the matrix sum~\eqref{eq:matrix-sum} is the definition of the selected plaintexts entry by entry), so the identity holds if and only if it holds on the hypercube.
At a point $(\tobin(l), \tobin(s), \vec c)$, the level predicates force $\vec x_{lvl} = \tobin(l)$ and give the constants of level $l$ (zero at the levels where the constant is not defined); the level-local predicates are the predicates of Appendix~\ref{app:predicates} by the identity relating $\wiring_{\premult}$ and $\lwiring_{\premult}$ above; and the remaining sums have at most one nonzero term, of coefficient $1$, except that $\mathsf{prod}(\tobin(c), b, b') = [c = b + b']$ selects the products of coordinates that form the coordinate $c$ of $\premult$.
For the $\lingate$ types, the columns $j \ge \nin_{\sfT,l}$ other than $\nin_{\sfT,\max}$ have a zero entry in $\vM_\sfT$, and at the column $\nin_{\sfT,\max}$ the augmented pool \eqref{eq:pool-aug} is the constant tuple $(\lvl{l}, 0, \dots)$ whatever the pool holds there; for $\linct$, $\tilde V_{\sfct|\rs}$ at $(\tobin(l), \tobin(j), b)$ is the $j$-th tuple entering level $l$ by \eqref{eq:pool-linct}; for key switching, $\vV_{\linthree}[(l,s)]$ is the selected input by rule (d).
Hence at every point of the hypercube the right-hand side is the entry of $F^{\wdec}_\sfT$, resp.\ $H^{\wdec}_\sfT$ or $\outof(\vV)$, and the left-hand side the entry of $\vV_\sfT$, resp.\ $0$ or $\vcout$, which is the condition of the relation entry by entry.
\end{proof}

\headingb{The composed PIOP.}
We compose the PIOPs above in the composition framework of the \vfhelib, which we first recall.

{\em The PIOP framework of the \vfhelib.}
The goal of the framework is to provide an automated way to build a PIOP for a relation, defined from the composition of simpler relations, by composing the PIOPs of these relations. The framework handles both parallel and sequential composition; the latter follows the same principle of the GKR protocol and does not need committing to the intermediate values.
In the framework, a relation's oracle is {\em public} (evaluated by the verifier), {\em committed} (opened through a polynomial commitment) or {\em implicit}. An implicit oracle has no commitment, and the table of its hypercube evaluations is determined by the other oracles in the relation. When defining a relation as the composition of other subrelations, the definition of an implicit oracle (i.e., how it is computed from other oracles) is given in only one of these subrelations, and we say that such implicit oracle is the {\em head} of that subrelation. While in the composition an implicit oracle can appear in several subrelations, it can be the head of only one of them. A relation without a head is {\em headless}.

In a PIOP of a relation with an implicit oracle, the verifier can query the implicit oracle if it is not its head. Since such an oracle has no commitment, the query is answered by the prover, and the answer $y$ at the queried point $\vec\rho$ becomes an evaluation claim $(\vec\rho, y)$ on that oracle. The claim is then proven by the PIOP of the statement of which the implicit oracle is the head, which reduces it to claims on the other oracles of that statement.
The PIOP of a headed statement, instead, never queries its head: it rather starts from the claims on the head oracle. This blueprint is in the same spirit of modular sumcheck proofs~\cite{CCS:BFGRS23}: such a PIOP draws a point $\vec\rho$, reads its left-hand side (the head, for a headed statement) at $\vec\rho$ and never queries it again, so that the rest of the protocol, its {\em tail}, can be run from any claim $(\vec\rho, y)$ on the left-hand side. By Lemma~\ref{lemma:layer-piop}, every PIOP of this appendix follow this blueprint.

To define a relation out of other relations's statements, these are arranged in layers $\mathsf{L}_0, \dots, \mathsf{L}_{h}$ such that every statement reads, besides its head, only public or committed oracles and heads of deeper layers. This structure works as in the layered circuits of the GKR protocol. The layers are run from $\mathsf{L}_0$ to $\mathsf{L}_{h}$, each headless statement by its PIOP and each headed statement by the tail of its PIOP, started from the evaluation claims collected on its head. Hence all the claims on a head are collected before its layer is reached, and each head is proven once, even when several statements read it.

{\em Defining $\hpiopckks$ through layered composition.}
The vCKKS constraint system fits this framework: the output of one wired relation is an input of the next, and thus the intermediate values are never committed.
The committed oracles are those of the statement, i.e., $\tvmpt$, $\tvcin$, $\tvcout$, $\tilde V_{\rs}$, $\tilde w$ and the quotient $\tilde q$. The implicit oracles are the MLEs of the five subvectors $\bar\vV_{\linct}$, $\bar\vV_{\premult}$, $\bar\vV_{\linthree}$, $\bar\vV_{\ks}$, $\bar\vV_{\links}$ of the types other than rescaling (step (ii) of Definition~\ref{def:constraint-system}).
For such a type $\sfT$, the statement of $\relF{\sfT}$ is headed by $\bar\vV_\sfT$: it says that $\bar\vV_\sfT$ is the vector determined by the vectors that it reads.
The other statements, i.e., $\relF{\rs}$, $\relH{\ks}$, $\relH{\rs}$ and the output selection (the four groups of equation \eqref{eq:circuit-C}), are headless: their left-hand side is committed or zero.
We arrange the statements in the layers
\begin{gather*}
	\mathsf{L}_0 = \{ \relF{\rs},\ \relH{\rs},\ \text{output} \}, \qquad
	\mathsf{L}_1 = \{ \relF{\links} \}, \\
	\mathsf{L}_2 = \{ \relF{\ks},\ \relH{\ks} \}, \qquad
	\mathsf{L}_3 = \{ \relF{\linthree} \}, \\
	\mathsf{L}_4 = \{ \relF{\premult} \}, \qquad
	\mathsf{L}_5 = \{ \relF{\linct} \},
\end{gather*}
i.e., in the reverse of $\prec$. By the ordering of the gate types, every statement reads only heads of deeper layers: $\relF{\rs}$ and $\relH{\rs}$ read $\bar\vV_{\linct}$ and $\bar\vV_{\links}$, the output selection reads $\bar\vV_{\linct}$ and $\bar\vV_{\linthree}$, $\relF{\links}$ reads $\bar\vV_{\ks}$, the relations of key switching read $\bar\vV_{\linthree}$, $\relF{\linthree}$ reads $\bar\vV_{\premult}$, $\relF{\premult}$ reads $\bar\vV_{\linct}$, and $\relF{\linct}$ reads committed oracles only.
The headless $\relH{\ks}$ is placed in $\mathsf{L}_2$ since it reads the same entries of $\bar\vV_{\linthree}$ and $\vw_{\ks}$ as $\relF{\ks}$, with which it shares its sumcheck.
The final claims on the committed oracles are answered by batched evaluation proofs over $\Hq$ (one query to the unpacked polynomial each, Lemma~\ref{lemma:virtual-hashed-oracle}) and those on the committed predicates by the sparse-evaluation PIOP $\piopspeval$ of~\cite{AC:CCCFGS26}.
Compared to the same PIOP over $\Rq$, only two things change: all the polynomials are over $\Hq$, with challenges in $\Esetd$ and the hashed key-switching keys in the constant predicates, and the equations of the four headless groups of \eqref{eq:circuit-C} carry the term $(\alpha^N + 1) \, \tilde q_{\cdot}$, with $\tilde q_{\cdot}$ the partial evaluation of $\ora{\hsh{\upk q}}$ on the group, on their left-hand sides.
$\hpiopckks$ consists of a constant number of sumchecks, independently of $L$ (two for the headless layer, five for the types other than rescaling, at most three for the plaintext matrices and two merges, of $\bigO{\delta + \mu + \log(n_p \ndig{\max})}$ rounds each), besides the $L$ runs of $\pioprange^{\Hq}$, and leaves $\bigO{1}$ claims on each committed oracle and one evaluation of each committed predicate.
The wiring predicates without a closed form are at most six: $\wiring_{\linct}$, $\lwiring_{\premult}$, $\wiring_{\linthree}$, $\wiring_{\links}$, $\lwiring_{\rs}$ and $\wiring_{out}$.
Besides the heads, $\iopP$ computes the plaintext matrices $\vM_\sfT$.
The $t \ge 1$ claims $(\vec\rho_i, y_i)$ collected on a head $\bar\vV_\sfT$ are merged into one claim at a common point by the sumcheck $\sum_i \lambda_i \, y_i = \sum_{\vec z, \vec c} \tilde V_\sfT(\vec z, \vec c) \sum_i \lambda_i \, \eq(\vec\rho_i, (\vec z, \vec c))$ for $\lambda_i \sample \Esetd$~\cite[App.~D.4]{AC:CCCFGS26}, whose prover is linear in $t \, |\vV_\sfT|$ (alternatively, the layer sumcheck is run on the random linear combination of the $t$ instances, with $t$ evaluations of the predicate); the tail of $\piopF{\sfT}$ is then run from the merged claim, for key switching together with $\piopH{\ks}$, the side check being tested at the point of the claim, which is uniformly random and sampled after the oracles it reads are fixed (since $J_{\links} \ge \mu$).
Merges occur only in $\mathsf{L}_3$ and $\mathsf{L}_5$ ($\bar\vV_{\linthree}$ is read by $\piopF{\ks}$ and $\piopout$, $\bar\vV_{\linct}$ by $\piopF{\rs}$, $\piopout$ and $\piopF{\premult}$).
Altogether the proof leaves $3$ claims on $\tvmpt$, $1$ on $\tvcin$, $1$ on $\tvcout$, $3$ on $\tilde V_{\rs}$ and $2$ on $\tilde w$, answered by batched evaluation proofs, and one evaluation of each committed predicate, answered by $\piopspeval$; the verifier does $\bigO{1}$ ring operations per round and $\bigO{\sum_l \ndig{l}}$ for the constant predicates.

\begin{proposition}\label{prop:piop-vckks}
$\hpiopckks$ is a PIOP for $\hrelhash$ with perfect completeness and $\hat\delta$-RBR-knowledge, for
\[
	\hat\delta = \max\Big\{ \frac{\delta + \mu + 2}{|\Esetd|},\ \frac{\ceil{\log_2 n_o} + 2}{|\Esetd|},\ \frac{4}{|\Esetd|},\ \delta_{\mathsf{speval}} \Big\}
\]
where $\delta = \ceil{\log_2 L}$ and $\mu = \ceil{\log_2 n_{\max}}$ are the level and position bits of the layout and $\delta_{\mathsf{speval}}$ is the RBR-soundness error of $\piopspeval$.
\end{proposition}
\begin{proof}[Proof of Proposition~\ref{prop:piop-vckks} (sketch)]
Completeness: the honest prover computes the heads as in step (ii) of Definition~\ref{def:constraint-system}, so that, by Lemma~\ref{lemma:layer-eqs}, every equation holds, every claim is true and every subprotocol accepts.
RBR soundness: for every type $\sfT \neq \hescale$, deepest layer first, the right-hand side of its equation on the oracles of the statement and on the heads of deeper layers defines the head, which by Lemma~\ref{lemma:layer-eqs} is the MLE of the vector $\bar\vV_\sfT$ of step (ii) (the lemma applies although the padding of the committed vectors is not forced to zero: the heads vanish at the levels $l \ge L$ and at the positions that the predicates do not reach, since the gate checks vanish at $\0$, except $\bar\vV_{\ks}$, which picks up the padding of $\vw_{\ks}$ as the wired check does and is read by \eqref{eq:layer-lin} only where the matrix is nonzero or through the constant tuple); by Lemma~\ref{lemma:layer-eqs} again, the instance is in $\lang(\hrelhash)$ if and only if the headless statements, with their quotient terms, hold.
Let the state be $1$ if and only if every outstanding claim is true: the headless statements, the claims collected on the heads (with respect to these polynomials), the claim of the running sumcheck, the prover's values $y_M$, the final claims on the committed oracles, and the state of the running instance of $\piopspeval$ on its claims.
The first condition of RBR soundness~\cite{STOC:CCHLRR19} holds by the above, and the second since a false outstanding claim on a complete transcript is caught by a query, by the final check of a sumcheck (unless it is passed on to a false final claim) or by the sub-protocol whose state is $0$.
For (iii), a challenge turns a false outstanding claim into true ones only in the rounds of Lemma~\ref{lemma:layer-piop}: an identity test at $\vec\rho$ (with $\theta_1, \theta_2$), with probability at most $(n+1)/|\Esetd| \le (\delta + \mu + 2)/|\Esetd|$, resp.\ $(\ceil{\log_2 n_o} + 2)/|\Esetd|$ for the output; a sumcheck round, of degree at most $4$ ($\premult$ in $\vec x_{lvl}$), with probability at most $4/|\Esetd|$; the merge, in which a false claim among the $(\vec\rho_i, y_i)$ makes $\sum_i \lambda_i (y_i - \tilde V_\sfT(\vec\rho_i))$ a nonzero linear polynomial in the $\lambda_i$, which vanishes with probability at most $1/|\Esetd|$, followed by a sumcheck of degree $2$; or a round of $\piopspeval$, with probability at most $\delta_{\mathsf{speval}}$.
A prover's message ($y_M$, the merged value, the final claims) that makes a check pass with a false sum claim introduces a false outstanding claim, so the state stays $0$; by the layering, every claim on a head is produced before its layer is run, and each head is proven once.
RBR knowledge follows since the statement consists of oracles to the whole witness (Lemma~\ref{lemma:RBRsound2RBRksound}).
\end{proof}

\subsection{Additional Details on Section \ref{sec:cryptonets}}

\subsubsection{More on the convolution closed form}\label{app:conv-more}
We complement Lemma~\ref{lemma:conv-mle} and its proof (Appendix~\ref{app:conv}).

\headingb{The restricted shift predicate.}
For the networks of Section~\ref{sec:evaluation}, $m = 13 = 8 + 4 + 1$ gives the three sub-cubes $\{ i < 8 \}$, $\{ 8 \le i < 12 \}$ and $\{ i = 12 \}$ of the proof of Lemma~\ref{lemma:conv-mle}.
On a sub-cube, every variable $I_r$ still appears in exactly one factor of the chain, either in $A_{d_r}(I_r, P_{hi,r})$ (free bit) or in $\eq(I_r, i_r)$ (fixed bit), so each summand is multilinear; on the hypercube it equals $[p_{hi} = i + d]$ times the indicator of the sub-cube, and the sub-cubes are disjoint.
The sum costs $\bigO{\theta^{2}}$ ring operations, or $\bigO{\theta}$ with a product automaton that also compares $i$ with $m$ bit by bit.
Promoting the constant bits $d_r$ to variables $D_r$, with $A_{D_r} \defeq (1 - D_r) A_0 + D_r A_1$, gives a polynomial $\widetilde{\mathsf{add}}_{\vec D}$ multilinear in $\vec D$ as well (only the $\eta - \sigma$ low bits of $d$ are promoted; the bits above them remain the constant $0$).

\headingb{Why the split is forced.}
Putting the restriction $[u < f]$ in a separate factor of $\vec P_{lo}$ would make the term quadratic in $\vec P_{lo}$, which is why the kernel boundary is handled by the zero padding of $\mK$ inside $\tilde K$; likewise the restriction $[i < m]$ cannot be a separate factor of $\vec I$, and is folded into $\widetilde{\mathsf{add}}_{d}$.

\headingb{The border and the columns outside the image.}
The image is stored with its zero border, which the size $n$ includes ($n = 29$ for MNIST, whose $13 \times 13$ outputs read one row and one column beyond the $28 \times 28$ pixels).
The border pixels are thus read by $\mC$ with nonzero entries. They are positions of the input vector $\vcin$, which is public, so their values are known to the verifier.
For $i < m$ and $u < f$, $s \cdot i + u \le s(m-1) + f - 1 \le n - 1$, so the columns $(p, q)$ outside the $n \times n$ image with its border are zero in $\mC$, hence in $\tilde C$, and $\mC$ is the matrix of Section~\ref{sec:cryptonets-inference} extended by zero rows and columns.
The remaining positions of the $2^{\theta} \times 2^{\theta}$ layout are thus multiplied by zero entries, and no restriction on $\vec P, \vec Q$ is needed.

\headingb{Several input channels.}
With $c$ input channels, the image is stored channel by channel, the columns of $\mC$ are indexed by $(h, p, q)$ with $h \in [c]$, and the kernel vector by $(t, h, u, v)$, both padded to a power of two in $h$, with variables $\vec H$.
Then $\mC[(t, i, j), (h, p, q)] = \mK[t, h, p - s \cdot i, q - s \cdot j]$ under the same conditions, and $\tilde C$ is \eqref{eq:conv-mle} with the column variables $\vec H$ and with $\tilde K(\vec T, \vec H, (\vec P_{lo}, \tobin(d)), (\vec Q_{lo}, \tobin(d')))$: the variables $\vec H$ appear only in $\tilde K$, so the proof of Lemma~\ref{lemma:conv-mle} is unchanged, as are the number of queries and the cost.
For the CIFAR-10 networks ($c = 3$), this adds two variables to $\tilde C$ and to $\tilde K$.

\headingb{One claim instead of $\ceil{f/s}^{2}$.}
The sum over $(d, d')$ in \eqref{eq:conv-mle} is a sum over the hypercube $\bin^{2(\eta - \sigma)}$ of the product of $\tilde K(\vec\rho_T, (\vec\rho_{P,lo}, \vec D), (\vec\rho_{Q,lo}, \vec D'))$ and of the closed-form polynomial $\widetilde{\mathsf{add}}_{\vec D}(\vec\rho_I, \vec\rho_{P,hi}) \cdot \widetilde{\mathsf{add}}_{\vec D'}(\vec\rho_J, \vec\rho_{Q,hi})$, each multilinear in $(\vec D, \vec D')$, so a sumcheck over $(\vec D, \vec D')$ with $2(\eta - \sigma)$ rounds of degree $2$ ($4$ rounds for our networks) reduces $\tilde C(\vec\rho)$ to the single evaluation $\tilde K(\vec\rho_T, (\vec\rho_{P,lo}, \vec r_d), (\vec\rho_{Q,lo}, \vec r_{d'}))$ at the sumcheck's random point.
For our networks the gain is small, and we use the direct evaluation.

\headingb{Special cases.}
For non-overlapping windows ($f \le s$, e.g., mean pooling with stride equal to the kernel size) we have $\eta = \sigma$ and a single term, $\tilde{C} = \widetilde{\mathsf{add}}_{0}(\vec I, \vec P_{hi}) \cdot \widetilde{\mathsf{add}}_{0}(\vec J, \vec Q_{hi}) \cdot \tilde K(\vec T, \vec P_{lo}, \vec Q_{lo})$, with $\widetilde{\mathsf{add}}_{0}$ the equality of $\vec I$ and $\vec P_{hi}$ restricted to $i < m$: one evaluation of $\tilde K$ at a point read off $\vec\rho$.
For stride $1$ the low bits are empty and \eqref{eq:conv-mle} sums the $f^{2}$ weights $\tilde K(\vec T, \tobin(d), \tobin(d'))$ times their shift predicates (the direct decomposition into shifted copies): a virtual oracle with $f^{2}$ queries, which the sumcheck above reduces to one evaluation of $\tilde K$ in $2\eta$ rounds.
 
\end{document}